\documentclass[12pt,a4paper]{article}

\usepackage[T1]{fontenc}
\usepackage[latin1]{inputenc}
\usepackage[nosort]{cite}
\usepackage{color}
\usepackage[bulletsep]{collref}
\usepackage{graphicx}
\usepackage{bbm}
\usepackage{amsmath}
\usepackage{amssymb}
\usepackage{physics}
\usepackage{mathtools}
\usepackage{mathrsfs}
\usepackage{subfig}
\usepackage{verbatim}
\usepackage{multirow}
\usepackage{tikz}
\usepackage{circuitikz}
\usepackage{amsthm}
\usepackage{fancyhdr}
\usepackage{wrapfig}
\usepackage{hyperref}
\usepackage{dsfont}
\usepackage{delimset} 
\usepackage{shuffle} 
\usepackage{mathtools}
\usepackage{nicefrac}

\makeatletter \@addtoreset{equation}{section} \makeatother

\makeatletter
\let\old@startsection=\@startsection
\let\oldl@section=\l@section
\renewcommand{\@startsection}[6]{\old@startsection{#1}{#2}{#3}{#4}{#5}{#6\mathversion{bold}}}
\renewcommand{\l@section}[2]{\oldl@section{\mathversion{bold}#1}{#2}}
\makeatother

\makeatletter
\let\old@makecaption=\@makecaption
\def\@makecaption{\small\old@makecaption}
\makeatother

\let\oldPhi=\Phi
\let\oldPsi=\Psi
\let\oldGamma=\Gamma
\let\oldDelta=\Delta
\let\oldSigma=\Sigma
\let\oldTheta=\Theta
\let\oldPi=\Pi
\let\oldUpsilon=\Upsilon
\renewcommand{\Phi}{\mathnormal{\oldPhi}}
\renewcommand{\Psi}{\mathnormal{\oldPsi}}
\renewcommand{\Gamma}{\mathnormal{\oldGamma}}
\renewcommand{\Sigma}{\mathnormal{\oldSigma}}
\renewcommand{\Delta}{\mathnormal{\oldDelta}}
\renewcommand{\Theta}{\mathnormal{\oldTheta}}
\renewcommand{\Pi}{\mathnormal{\oldPi}}
\renewcommand{\Upsilon}{\mathnormal{\oldUpsilon}}

\newcommand{\superN}{\mathcal{N}}

\renewcommand{\Re}{\mathop{\mathrm{Re}}}

\newcommand{\gen}[1]{\mathrm{#1}}
\newcommand{\levo}[1]{ \gen{\widehat #1}}
\newcommand{\levz}[1]{ \gen{ #1}}
\newcommand{\levoq}[1]{\underline{\gen{\widehat #1}}}

\newcommand{\Li}{\mathrm{Li}}

\newcommand{\prop}{f}

\newcommand{\Eval}{s} 
\makeatletter
\newlength{\apb@width}
\newcommand{\autoparbox}[2][c]{\settowidth{\apb@width}{#2}\parbox[#1]{\apb@width}{#2}}
\newcommand{\includegraphicsbox}[2][]{\autoparbox{\includegraphics[#1]{#2}}}
\makeatother

\ifx\genfrac\sdflkaj

\else

\fi
\newcommand{\sfrac}[2]{{\textstyle\frac{#1}{#2}}}
\newcommand{\half}{\sfrac{1}{2}}

\newcommand{\alg}[1]{\mathfrak{#1}}

\newcommand{\Order}[1]{\mathcal{O}(#1)}

\makeatletter
\def\mr@ignsp#1 {\ifx\:#1\@empty\else #1\expandafter\mr@ignsp\fi}%
\newcommand{\multiref}[1]{\begingroup
\xdef\mr@no@sparg{\expandafter\mr@ignsp#1 \: }%
\def\mr@comma{}%
\@for\mr@refs:=\mr@no@sparg\do{\mr@comma\def\mr@comma{,}\ref{\mr@refs}}%
\endgroup}
\makeatother

\newcommand{\hypref}[2]{\ifx\href\asklfhas #2\else\href{#1}{#2}\fi}
\newcommand{\Secref}[1]{Section~\multiref{#1}}

\newcommand{\Appref}[1]{Appendix~\multiref{#1}}

\newcommand{\tabref}[1]{table~\multiref{#1}}

\ifx\href\asklfhas\newcommand{\href}[2]{#2}\fi

\newcommand{\be}{\begin{eqnarray}}
\newcommand{\ee}{\end{eqnarray}}

\newcommand*\GG[5]{\,{}_{#1}F_{#2}\left[\genfrac{}{}{0pt}{1}{#3}{#4};#5\right]}
\newcommand*\cGG[5]{\,{}_{#1}\mathcal{F}_{#2}\left[\genfrac{}{}{0pt}{1}{#3}{#4};#5\right]}

\newcommand{\qgen}[1]{\underline{\gen{#1}}}
\newcommand{\qd}{\mathrm{D}_q}
\newcommand{\qdmt}{\mathrm{D}_{q^{-2}}}

\DeclareMathOperator{\idop}{\mathds{1}}

\usepackage{color}

\newcommand{\ii}{\mathrm{i}}

\newcommand{\p}{\partial}

\begin{document}

\thispagestyle{empty}

\begin{flushright}\footnotesize
\end{flushright}


\begin{center}%
%

{\LARGE\textbf{\mathversion{bold}%
Quantum Deformation of Feynman Integrals: The One-Dimensional Case }\par}

\vspace{1cm}

 \textsc{
 Gwena\"el Ferrando, 
 Florian Loebbert, 
Yubing Wang
 }
\vspace{8mm} \\
\textit{%
Bethe Center for Theoretical Physics \\
Universit\"at Bonn, 53115, Germany
}
\vspace{.5cm}

\texttt{ \{gferrand, loebbert, s56ywang\}@uni-bonn.de}

\par\vspace{15mm}

\textbf{Abstract} \vspace{5mm}

\begin{minipage}{13.1cm}
Starting from the observation that ordinary Feynman integrals can be defined via their Yangian-type symmetries, we introduce a notion of quantum deformed Feynman integrals. In the language of integrable systems, this represents the Feynman-graph analogue of generalising the Yangian-symmetric XXX Heisenberg spin chain to its XXZ counterpart with quantum affine symmetry. In order to define q-deformed Feynman integration, we focus on the setup of Feynman integrals in one dimension. Examples at one-, two- and three-loop order are bootstrapped using their quantum deformed symmetries. We distinguish conformal and non-conformal integrals and derive a new quantum variant of the star-triangle relation. As geometric examples, we obtain quantum deformations of a dilogarithmic integral as well as the elliptic box and the K3 two-loop ladder integrals, which represent the first in a sequence of fishnet graphs evaluating to q-deformed Calabi--Yau periods.
We emphasise that the resulting quantum deformation of Feynman integrals applies to generic position space graphs. Since the employed nonlocal symmetries are present for classical Feynman integrals in any spacetime dimension, this provides a natural starting point for extensions to higher dimensions.
\end{minipage}
\end{center}

\newpage

\tableofcontents

\section{Introduction}

While originally motivated by phenomenological predictions in quantum field theory, the art of computing Feynman integrals has evolved into an independent research area. It provides a rich laboratory for developing new ideas and connections to mathematics, which are required to progress the precision frontier at particle colliders or gravitational wave observatories. Interestingly, on this journey to describe Nature efficiently, an important source of inspiration is string theory, where many of the required concepts and methods have played a major role for a long time, e.g.\ Calabi--Yau geometries or double copy structures. 
 The richness and beauty of ideas emerging on this way is impressive which raises the question:\ \emph{How rigid are the mathematical structures underlying Feynman integration?} It is the goal of the present paper to approach this question by introducing a quantum deformation of Feynman integrals.

The concept of quantum deformation represents a well-known idea within mathematical physics. On general grounds, a quantum deformation is a way of replacing an ordinary algebraic or geometric structure by a family of deformed structures depending on a parameter, usually denoted by $q$, such that the original structure is recovered in the limit $q\to 1$. 
Attributing to its interpretation in physics, one often sets $q=\exp(-\hbar)$ and expands in the small parameter $\hbar$.
To stick with the example of string theory, a well-known case is the so-called Coon amplitude \cite{Coon:1969yw}. This object represents a quantum deformation of the celebrated Veneziano amplitude  \cite{Veneziano:1968yb} and was introduced to test the uniqueness of string theory's bootstrap assumptions on four-point scattering; its mathematical structure continues to be an important source of inspiration \cite{Figueroa:2022onw,Chakravarty:2022vrp,Bhardwaj:2022lbz,Jepsen:2023sia,Geiser:2023qqq,Wang:2024wcc,Cheung:2025tbr}.

A particularly systematic way of thinking about quantum deformations exists in the area of integrable systems. Here, traditionally models are divided into their quantum deformed and undeformed versions.
Most of the quantum integrable systems fall into one of three classes:
1)~rational, 
2)~trigonometric, or
3)~elliptic, which correspond to no deformation, one or two deformation parameters, respectively.
This trinity of integrable systems can be based on the Belavin--Drinfeld theorem \cite{Belavin:1982rtj} which, under reasonable assumptions on the mathematical structure, identifies these categories as the possible classical limits of quantum integrable systems defined by the Yang--Baxter equation. 
The algebraic structure underlying the simplest (rational) class of integrable models, which includes for instance the XXX Heisenberg spin chain, is the so-called Yangian algebra \cite{Drinfeld:1985rx}, see \cite{Loebbert:2016cdm} for an introduction.

Our starting point for the quantum deformation of Feynman integrals is the observation that standard (undeformed) Feynman integrals feature a Yangian symmetry \cite{Chicherin:2017cns, Chicherin:2017frs,Loebbert:2020hxk,Loebbert:2022nfu, Loebbert:2024qbw,Loebbert:2025abz}, and may thus be understood as integrable systems of rational type.%
\footnote{In particular, below we will focus on the enhanced set of Yangian-type symmetries identified for position space tree graphs  \cite{Loebbert:2024qbw}.}
As usual, integrability is highly constraining and in fact the Yangian can be used to define Feynman integrals via a bootstrap approach \cite{Loebbert:2019vcj, Loebbert:2020hxk,Loebbert:2020glj,Corcoran:2020epz,Ferrando:2025duw}. Due to the presence of Yangian symmetries for rather generic families of Feynman integrals, it is thus natural to approach Feynman graphs from the perspective of quantum integrability.

In this paper we consider Feynman integrals as being defined by a set of symmetries. These symmetries are generated by differential operators and include the Poincar\'e algebra (generated by $\gen{P}$ and $\gen{L}$) as well as scaling transformations generated by the dilatation operator $\gen{D}$. We will also distinguish situations with or without invariance under the special conformal generator $\gen{K}$, which is required for full conformal symmetry. Moreover, we take into account the Yangian-type differential annihilators $\levo{P}$ that have a nonlocal action on the external legs of a Feynman graph as will be explained below. In particular, the operator $\levo{P}$ represents a higher-level Yangian analogue of the ordinary momentum generator. Let us collectively denote the above generators by the symbol $\gen{J}$ which, in combination with suitable boundary conditions or discrete symmetries, can be used to define a standard (classical) Feynman integral $I_\text{classical}$ by requiring
\begin{equation}
\gen{J} I_\text{classical}=0\,.
\end{equation}
Since in the context of quantum algebra and integrability a natural quantum deformation $\qgen{J}=\gen{J}+\Order{\hbar}$ of these generators exists, we follow the guiding question: What is the deformation $I_\mathrm{q}$ in the defining equation 
\begin{equation}
[\gen{J}+\hbar \gen{J}^{(1)}+\dots ][I_q^{(0)}+ \hbar I_\mathrm{q}^{(1)}+\dots]=0 \quad ?
\end{equation}
Here $I_q^{(0)}=I_\text{classical}$ denotes the standard, undeformed integral.
As a first step towards answering this question, we will start with two external points and consider the ordinary massless position-space propagator. We remark that, up to an overall constant, this propagator is fixed by Poincar\'e invariance and dilatation covariance. Hence, it is suggestive to define a quantum deformed propagator as the (essentially) unique two-point invariant under quantum Poincar\'e and dilatation symmetry. In addition, these propagators happen to be invariant under the special conformal generator and thus under the full conformal algebra.%
\footnote{
Note that we do not need to impose q-deformed conformal symmetry for our (higher point) proposal of Feynman integrals. This is different from the approaches to q-deform  CFT correlators in the literature, which moreover need not possess a (Feynman) integral representation. 
}
To be concrete, we will focus on the setup of a single spacetime dimension, where the conformal symmetry is $\alg{sl}(2)\equiv \alg{sl}(2,\mathbb{R})$ and possesses a q-deformation $\mathrm{U}_q[ {\alg{sl}(2)}]$ that is well studied.

Next, we compose the resulting propagators into Feynman integrals by introducing a natural quantum integration given by the well-known Jackson measure $\dd_{q^2} x$ that results in infinite sums over quantum (integration) lattices. The straightforward generalisation of position space Feynman rules then allows to write down arbitrarily complicated Feynman graphs. We observe that defining quantum deformed Feynman integrals in this way leads to a natural deformation of the above nonlocal Yangian-type symmetries in $\mathrm{Y}[\alg{sl}(2)]$ to their q-deformed counterparts living in the quantum affine algebra $\mathrm{U}_q[\widehat {\alg{sl}(2)}]$. Let us understand this more closely in the context of integrable models, where the respective quantum algebras play a decisive role.

The flagship examples of quantum integrability are spin chain models. In particular, one distinguishes the rational XXX, the trigonometric XXZ or the elliptic XYZ spin chain, respectively.%
\footnote{These names originate in the choice of identical or differing couplings of the three Pauli-matrix terms in the Hamiltonians for these models.} 
Here quantum integrability is typically formulated in terms of an R-matrix which obeys the quantum Yang--Baxter equation and encodes the models' Hamiltonian in its logarithmic derivative. R-matrices for different models are distinguished via their symmetry properties and may alternatively be interpreted as $2\to 2$ scattering matrices of some two-dimensional model. In particular, the symmetry of rational integrable models, like the XXX spin chain, is given by the Yangian algebra $\mathrm{Y}[\alg{sl}(2)]$:%
\begin{equation}
\comm{\gen{J}}{R_\text{XXX}}=0\,,
\qquad
\gen{J}\in \mathrm{Y}[\alg{sl}(2)]\,.
\end{equation}
The first natural generalisation of this relation is obeyed by trigonometric models including the XXZ spin chain with the quantum affine algebra $\mathrm{U}_q[\widehat {\alg{sl}(2)}]$ representing a q-deformation of the above Yangian, cf.\ \tabref{tab:chains}:
\begin{equation}
\comm{\qgen{J}}{R_\text{XXZ}}=0\,,
\qquad
\qgen{J}\in \mathrm{U}_q[\widehat {\alg{sl}(2)}]\,.
\end{equation}
Similar symmetry properties hold for $n\to n$ generalisations of these $2\to 2$ R- or S-matrices and imply their factorization into the latter, cf.\ \cite{Loebbert:2018lxk}.

\begin{table}[t]
\begin{center}
\begin{tabular}{|c|c|c|}\hline
Spin chain & Hamiltonian symmetry & Integrable structure
\\\hline
XXX & $\alg{sl}(2)$ & $\mathrm{Y}[\alg{sl}(2)]$
\\
XXZ & $\mathrm{U}_q[\alg{sl}(2)]$ & $\mathrm{U}_q[\widehat{\alg{sl}(2)}]$
\\\hline
\end{tabular}
\caption{The quantum algebras underlying the XXX and XXZ quantum spin chains are the Yangian $\mathrm{Y}[\alg{sl}(2)]$ and quantum affine algebra $\mathrm{U}_q[\widehat{\alg{sl}(2)}]$, respectively. In analogy, ordinary Feynman integrals in one dimension can be defined by their Yangian-type symmetries living in $\mathrm{Y}[\alg{sl}(2)]$. Here we introduce quantum deformed Feynman integrals by imposing $\mathrm{U}_q[\widehat{\alg{sl}(2)}]$ symmetry.}
\label{tab:chains}
\end{center}
\end{table}

As indicated above, in this paper we will perform an XXX- to XXZ-type generalisation in the context of Feynman integrals. We start by reviewing ordinary Feynman integrals $I_\text{classical}$ that can be defined as invariants under Yangian-type symmetries. This statement holds in general dimensions, but in the present paper we focus on a single spacetime dimension, such that in the full conformal case we have: 
\begin{equation}
\gen{J} I_\text{classical}=0\,,
\qquad
\gen{J}\in \mathrm{Y}[\alg{sl}(2)]\,.
\end{equation}
If we do not demand conformal symmetry, it suffices to impose the subset of Poincar\'e, dilatation and level-one momentum symmetries.
We will then define quantum deformations of these Feynman integrals in such a way that they are compatible with the quantum deformation of the above Yangian-type symmetries:
\begin{equation}
\qgen{J} I_q=0\,,
\qquad
\qgen{J}\in \mathrm{U}_q[\widehat {\alg{sl}(2)}]\,.
\end{equation}
Interestingly, it turns out that the quantum deformed symmetries are equally restrictive as in the undeformed case and allow us to bootstrap various examples of q-deformed Feynman integrals up to three-loop order (i.e.\ three integration vertices in position space).%
\footnote{Throughout the paper we use the concept of integration loop or vertex interchangebly, which is motivated by the duality of undeformed graphs in position and (region-)momentum space.} 
Moreover, we will show that the nonlocal symmetries used to define higher loop integrals in the undeformed setup, indeed exist for q-deformed graphs of generic tree topology. This can be considered as a confirmation that the proposed Feynman rules indeed provide  a consistent deformation of ordinary Feynman integration. 

For the case of quantum conformal integrals, i.e.\ when also imposing invariance under the q-deformed special conformal generator $\qgen{K}$, we find that also the external kinematics is required to live on a quantum lattice, leading to beautiful simplifications of the derived formulae. In particular, for three external points, conformal symmetry results in a new quantum version of the well-known star-triangle relation which takes the form:%
\footnote{We are grateful to Vladimir Bazhanov and Sergey Derkachov for helpful comments on this equation.}
\begin{align}
	\includegraphicsbox{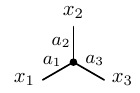}\!\!\!\! &=   \int_{-\infty}^{+\infty} \prod_{i=1}^3 f_{a_i}(x_0,x_i)\, \dd_{q^2}x_0\\
    &= \frac{2\, \Gamma_{q^4}(\sfrac{1}{2})}{1+q^2} \prod_{i=1}^3 \frac{\Gamma_{q^4}(\tilde{a}_i)}{\Gamma_{q^4}(a_i)} f_{\tilde{a}_3}(x_1,x_2)f_{\tilde{a}_1}(x_2,x_3)f_{\tilde{a}_2}(x_3,x_1)\, 
    \propto \!\!\!\!  \includegraphicsbox{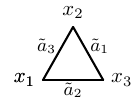} \!\!\! .
\end{align}
Here $\tilde{a}_i=1/2-a_i$ and the parameters satisfy $a_1+a_2+a_3=1$; the external points are all of the form $x_i = \sigma_i q^{2m_i}$ for $\sigma_i\in\{-1,1\}$ and integer $m_i$. The function $f_a$ denotes the quantum propagator with parameter $a$  that will be introduced later, like the q-gamma function~$\Gamma_{q^4}$. We elaborate on the relation of this star-triangle relation to statistical systems in the companion paper \cite{StarTriangleLetter}.

Similar q-deformations as those considered here have been studied in other areas of high energy physics like string theory or conformal field theory, see e.g.\  \cite{Nieri:2013yra, Almheiri:2024ayc,Belaey:2025kiu}. An important difference in our approach is that, in addition to the symmetry properties of the invariants $I_q$, we require them to have a Feynman graph representation. Moreover, in addition to the q-deformed conformal symmetry $\mathrm{U}_q[\alg{sl}(2)]$ we impose the q-deformed analogue of Yangian-type symmetries living in $\mathrm{U}_q[\widehat{\alg{sl}(2)}]$ in order to generalise the symmetries of undeformed Feynman integrals. 

Let us briefly compare our results to the paper \cite{Bernard:1989jq} by Bernard and LeClair that studies quantum deformations of conformal correlation functions in two dimensions. Here the obtained two- and three-point functions take a similar form as the corresponding objects discussed in the present paper (see in particular the below \Secref{sec:conformal}) but do not have a Feynman integral representation. At four points, the invariant of \cite{Bernard:1989jq} is not fixed completely by q-deformed conformal symmetry; the quantum conformal four-point invariant discussed in our \Secref{sec:123} on the other hand is fully fixed by the additional requirement of quantum affine symmetry (see also \Secref{sec:GenericStars} for the non-conformal version) and represents a quantum deformed four-point Feynman integral.

The paper is structured as follows: In \Secref{sec:classfeynint} we review some concepts of ordinary Feynman integrals and their symmetries, which are particularly relevant for the later discussions. The following \Secref{sec:IngQDef} is devoted to an introduction to important concepts of quantum calculus and one-dimensional quantum algebra. In \Secref{sec:rulesandints} we introduce our q-deformed Feynman rules consisting of the integration vertex and the deformed propagator together with their symmetries. Next, in \Secref{sec:OneLoop}, \Secref{sec:TwoLoops} and \Secref{sec:ThreeLoops}, we bootstrap examples of one-, two- and three-loop quantum integrals; in \Secref{sec:ThreeLoops} we moreover introduce a q-deformed bridge-vertex symmetry which appears at this loop order for the first time. We expand on this observation in \Secref{sec:generaltrees}, where we show that general, q-deformed tree integrals admit as many  nonlocal symmetries as their undeformed counterparts.
The specification to conformal Feynman integrals requires external kinematics on a quantum lattice and is the subject of \Secref{sec:conformal}, including a new quantum version of the star-triangle relation. Finally, in \Secref{sec:geometry} we present quantum deformations of geometric examples of Feynman integrals, which arise at certain values of the propagator powers; in particular, we present a quantum-dilogarithmic integral, as well as quantum deformations of integrals evaluating to linear combinations of periods of an elliptic curve and K3 surface. We conclude in \Secref{sec:outlook}.

\section{Classical Feynman Integrals}
\label{sec:classfeynint}

Our starting point are scalar Feynman integrals in Euclidean spacetime defined by the following Feynman rules. We use position-space propagators 
\begin{equation}
\frac{1}{(x_{jk}^{2})^a}\equiv\frac{1}{x_{jk}^{2a}}\,, \qquad \quad x_{jk}^\mu=x_j^\mu-x_k^\mu\,,
\end{equation}
which can be raised to some generic power $a$. Here $a=1$ corresponds to the standard position space propagator in $D=4$. These propagators are connected to integration vertices, which correspond to a $D$-dimensional spacetime integral over the respective variable, here $x_0$:
\begin{equation}
\int \dd^D x_0\,.
\end{equation}
An example are $n$-point star integrals with a single integration vertex given by
\begin{equation}
I_n(x_1,\dots,x_n)
=
\int_{\mathbb R^D}
\frac{\dd^D x_0}{
x_{01}^{2a_1}
x_{02}^{2a_2}
\dots
x_{0n}^{2a_n}}\,.
\end{equation}
Alternatively, we will refer to such integrals with a single vertex as one-loop integrals due to the following alternative momentum-space picture. Similarly, position-space Feynman graphs with multiple integration vertices correspond to multi-loop integrals in momentum space.

\paragraph{Dual Momentum Variables.}

The above position space integrals can be mapped into a momentum space via the following duality transformation (not a Fourier transform):
\begin{equation}
p_j^\mu=x_j^\mu-x_{j+1}^\mu\,.
\label{eq:xtop}
\end{equation}
Under this transformation, the position space Feynman graph is mapped to its dual graph such that integration vertices turn into loops. Hence, any of the position space integrals considered in the following can alternatively be interpreted as a momentum space integral with their relation given by the nonlocal transformation \eqref{eq:xtop}.

\subsection{Feynman Integrals as Symmetry Invariants}
\label{sec:feynintsandsym}

The above class of scalar Feynman integrals features a number of more or less obvious symmetries. In particular, translation and Lorentz symmetry are straightforwardly verified and imply that the result of integration $I_n=I_n(x_{jk}^2)$ can be written in terms of squares of spacetime differences $x_{jk}^2=x_{jk}^\mu x_{jk,\mu}$. To be explicit, these Poincar\'e symmetries are represented by the generators
\begin{align}
\gen{P}^\mu&=\sum_{j=1}^n \gen{P}_j^\mu\,,
\qquad
  \levz{P}^{\mu}_j = -\ii \partial^{\mu}_j\,, 
\\
 \levz{L}^{\mu \nu}&=\sum_{j=1}^n  \levz{L}^{\mu \nu}_j\,,
\qquad
\levz{L}^{\mu \nu}_j = \ii( x^{\mu}_j \partial^{\nu}_j - x^{\nu}_j \partial^{\mu}_j )\,.
\end{align}

Moreover, we can always split the integral into a scaling-invariant function $\phi$ of ratios of squares $x_{jk}^2$ and a prefactor $V_n$ which carries the scaling weight of the integral:
\begin{equation}
I_n=V_n \;\phi_n\brk*{\frac{x_{jk}^2}{x_{lm}^2}}\,.
\end{equation}
Scaling transformations are generated by the dilatation generator
\begin{equation}
\gen{D}=\sum_{j=1}^n \gen{D}_j\,,
\qquad
    \levz{D}_j = -\ii\brk*{ x_{j \mu} \partial^{\mu}_j + \Delta_j }\,.
\end{equation}
Here we have $\gen{D}\phi_n=0$ for $\Delta_j=0$ with $j=1,\dots,n$; alternatively  we can write $\gen{D}I_n=0$ with the $\Delta_j$ fixed to the local weights of the integral.
\paragraph{Conformal Symmetry.}
A special subset of integrals is distinguished by the requirement that propagator powers at integration vertices sum up to the spacetime dimension $D$. This results in an enhanced conformal symmetry. In particular, conformal symmetry allows us to reduce the number of nontrivial dependencies in a given bootstrap ansatz to the well-known conformal cross ratios. This complements the above symmetries by an invariance under the special conformal generator 
\begin{equation}
\gen{K}^\mu=\sum_{j=1}^n \gen{K}_j^\mu\,,
\qquad
\levz{K}^{\mu}_j = -\ii(2 x^{\mu}_j x^{\nu}_j \partial_{j \nu} - x^2_j \partial^{\mu}_j + 2 \Delta_j x^{\mu}_j)\,.
\end{equation}
The operators $\gen{J}^a\in\{\gen{P}^\mu, \gen{L}^{\mu\nu}, \gen{D}, \gen{K}^\mu\}$ generate the conformal Lie algebra
with commutation relations
\begin{equation}
\label{eq:Lie}
\comm{\gen{J}^a}{\gen{J}^b}=f^{ab}{}_c \gen{J}^c\,,
\end{equation}
and structure constants denoted by $f^{ab}{}_{c}$.


\paragraph{Nonlocal Symmetries.}
Position-space Feynman integrals in generic kinematics can be considered as being defined by their nonlocal symmetries, which we review in the following. Note that the corresponding annihilating differential operators can be directly read off from a given Feynman graph.

Using the densities of the momentum, dilatation and Lorentz generator, we define the following bilocal operator to which we will refer as the level-one momentum generator density:
\begin{equation}
    \levo{P}^{\mu}_{jk} := \frac{\ii}{2}\brk*{ \levz{P}^{\mu}_j \levz{D}_k + \levz{P}_{j \nu} \levz{L}^{\mu \nu}_k - \ii a_k \levz{P}^{\mu}_j - (j \leftrightarrow k) }\,.
    \label{eq:Phatdens}
\end{equation}
In particular, the operator $ \levo{P}^{\mu}_{jk}$ annihilates the product of two propagators with appropriate propagator powers $a_j$ and $a_k$ \cite{Loebbert:2020glj}:
\begin{equation}
    \levo{P}^{\mu}_{jk} \;\frac{1}{x_{j 0}^{2a_j} x_{k 0}^{2a_k}} = 0\,.
    \label{eq:2ptsym}
\end{equation}
As a consequene, a given position-space Feynman integral is annihilated by all $ \levo{P}^{\mu}_{jk}$ where $j$, $k$ denote two external legs that are connected to the same integration vertex. Following \cite{Loebbert:2024qbw}, we will refer to these operators as \emph{two-point symmetries} of the Feynman integral. Focussing on position-space tree graphs, there is a number of further nonlocal symmetries generalising these two-point symmetries. 

For instance, we can consider a three-vertex (or dual-space three-loop) Feynman graph, which is e.g.\ of the form:
\begin{equation}
\includegraphicsbox{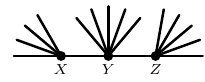}
\end{equation}
This graph features a nonlocal \emph{bridge-vertex} symmetry \cite{Loebbert:2024qbw}: it is annihilated by the bilocal operator $\levo{P}_{XZ}$ with the left leg of $\levo{P}_{XZ}$ acting on all external points connected to integration vertex $X$ and the right leg acting on external points connected to integration vertex $Z$. Here $X$ and $Z$ are distinguished by the fact that they are connected to the same bridge vertex $Y$:
\begin{equation}
\label{eq:figbridge}
\includegraphicsbox{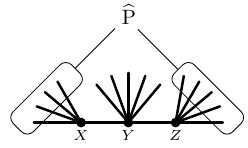}
\end{equation}
We will show in \Secref{sec:ThreeLoops} that the q-deformed three-loop integral also satisfies some bridge-vertex symmetry.

More generally, nonlocal symmetries exist for tree integrals of generic loop order \cite{Loebbert:2024qbw}. The purpose of this paper is to generalise these symmetries to their quantum deformation. We will use the rigidity of these structures to introduce the concept of quantum deformed Feynman integrals and we will prove that general, deformed tree integrals admit deformed version of all the nonlocal symmetries.

\paragraph{The Yangian.}

The form of the above nonlocal generator $\levo{P}$ can be motivated via the conformal Yangian algebra, which represents an infinite dimensional extension of the conformal Lie algebra with generators $\gen{J}^a$ obeying the commutation relations \eqref{eq:Lie}.
The Yangian is generated by these Lie algebra generators and the so-called level-one generators $\levo{J}^a$ obeying
\begin{equation}
\comm{\levz{J}^a}{\levo{J}^b}=f^{ab}{}_c\, \levo{J}^c\,.
\end{equation}
In particular, we work with the so-called evaluation representation of the Yangian on tensor products with level-zero generators acting via 
\begin{equation}
\levz{J}^a=\sum_{j=1}^n \levz{J}_j^a\,,
\label{eq:tensorlev0}
\end{equation}
and level-one generators given by
\begin{equation}
\levo{J}^a=\half f^a{}_{bc}\sum_{j=1}^n \sum_{k=j+1}^n \levz{J}_j^c \levz{J}_k^b +\sum_{j=1}^n \Eval_j \levz{J}_j^a\,.
\label{eq:evalrep}
\end{equation}
Below we will understand Feynman integrals as invariants of these generators. In particular, we can distinguish \emph{conformal} Feynman graphs invariant under all level-zero conformal generators $\levz{J}^a$ and \emph{non-conformal graphs} which merely feature a translation ($\levz{P}^\mu$), Lorentz ($\levz{L}^{\mu\nu}$) and dilatation symmetry ($\levz{D}$). All integrals considered in this paper, i.e.\ conformal or non-conformal, are annihilated by the above  nonlocal  symmetries generated by $\levo{P}^\mu$. We note that similar symmetries hold for integrals including massive propagators, cf.\  \cite{Loebbert:2020hxk, Loebbert:2020glj,Loebbert:2024qbw,Loebbert:2025abz}.

\subsection{Feynman Integrals in One Dimension and Symmetry Bootstrap}
\label{sec:SymBoot}

So far we have not specified the spacetime dimension in our considerations of Feynman integrals and their symmetries.
In order to simplify the setup with regard to the following discussions of quantum deformations, it is instructive to restrict to the class of Feynman integrals in a single spacetime dimension. Here, every integration vertex (alias momentum space loop) corresponds to a single integral. We can distinguish integrals with generic propagator powers which evalute to hypergeometric functions, and those with fixed propagator powers that are often related to certain geometries. As an example consider the following three-point integral%
\footnote{Alternatively we can view this as a conformal four-point integral with one point sent to infinity via a conformal transformation.}
\begin{equation}
\label{eq:threepointundeformed}
I_3=\int \frac{\dd x_0}{\abs{x_{01}}^{2a_1}\abs{x_{02}}^{2a_2}\abs{x_{03}}^{2a_3}}
=\includegraphicsbox{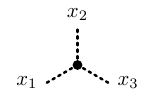}. 
\end{equation}
Here we denote ordinary propagators by dotted lines as opposed to solid lines used for quantum deformed propagators in the following sections.
 For generic propagator powers $a_j$, we have \cite{Ferrando:2025duw}
\begin{equation}
\label{eq:resultI32F1}
I_3=
\frac{\sqrt{\pi}A(a_1)A(a_2)}{\abs{x_{13}}^{2\sum_{j} a_j-1}} \brk*{
\cGG{2}{1}{2a_2,2\sum_j a_j-1}{2(a_2+a_3)}{z} 
+\abs{z}^{1-2a_2-2a_3} \cGG{2}{1}{2a_1,1-2a_3}{2(1-a_2-a_3)}{z} 
}\,,
\end{equation}
with $z=x_{23}/x_{13}$ and the rescaled Gauss hypergeometric function
\begin{equation}
\label{eq:calF}
\cGG{2}{1}{a,b}{c}{z}=\frac{A(\frac{c}{2})}{A(\frac{a}{2})A(\frac{b}{2})}\GG{2}{1}{a,b}{c}{z},
\qquad A(a)=\frac{\Gamma\brk*{\half-a}}{\Gamma\brk*{a}}\, .
\end{equation}
Fixing the propagator powers to $a_j=1/4$ for $j=1,2,3$ one finds
\begin{equation}
\label{eq:EllipticKUndef}
I_3^{1/4} =\int \frac{\dd x_0}{\sqrt{|x_{01}||x_{02}||x_{03}|}}=\frac{4}{\sqrt{|x_{13}|}}\brk[s]*{K(z)+K(1-z)}\,.
\end{equation}
Here  we assume $x_1<x_2<x_3$ which implies $0<z<1$. 
This corresponds to the conformal four-point integral in $D=1$ with isotropic choice of propagator powers. That the result is expressed in terms of the given elliptic $K$ functions follows from the double copy form of the 2D counterpart of this integral as considered in \cite{Derkachov:2018rot} and studied from the perspective of Yangian symmetry in \cite{Corcoran:2021gda}.
We will later rederive this result as a $q\to 1$ limit from the corresponding q-deformed integral, cf.\ \eqref{eq:qtooneellipticK}.
The above examples of the three-point integral can be bootstrapped using symmetry arguments as follows.

\paragraph{1D Conformal Algebra $\alg{sl}(2,\mathbb{R})$.}

Consider the 1D conformal Lie algebra alias $\mathfrak{sl}(2,\mathbb{R})$ with generators $\gen{J}^a\in \{\gen{P}, \gen{K}, \gen{D}\}$ and commutation relations
\begin{equation}
\comm*{\gen{D}}{\gen{P}}=\gen{P}\,,
\qquad \comm*{\gen{D}}{\gen{K}}=-\gen{K}\,,
\qquad \comm*{\gen{P}}{\gen{K}}=2\gen{D}\,.
\end{equation}
Its action on tensor products is dictated by the primitive coproduct
\begin{equation}
\Delta(\gen{J}^a)=\gen{J}^a \otimes 1 + 1\otimes \gen{J}^a\,,
\end{equation}
 which results in the above formula \eqref{eq:tensorlev0} on an $n$-fold tensor product space. Strictly speaking, here we have extended the Lie algebra to its universal enveloping algebra $\mathrm{U}[\alg{sl}(2,\mathbb{R})]$ which is a Hopf algebra that possesses a coproduct. This will be more profound for the quantum deformation discussed below, where the underlying symmetry will be $\mathrm{U}_q[\alg{sl}(2,\mathbb{R})]$ with a non-trivial coproduct.

For our application to Feynman integrals in one spacetime dimension we use the differential representation
\begin{equation}
\levz{P}_j=-\p_j\,,
\qquad
\levz{D}_j=-\brk*{x_j\p_j+\Delta_j}\,,
\qquad
\levz{K}_j = x_j^2 \p_{j } + 2 \Delta_j x_j\,,
\label{eq:levz1drep}
\end{equation}
where compared to the $D$-dimensional generators given in \Secref{sec:feynintsandsym} we have dropped some factors of $\pm \ii$ for convenience. Here $\partial_j=\partial/\partial x_j$.
\paragraph{1D Conformal Yangian $\mathrm{Y}[\alg{sl}(2,\mathbb{R})]$.}

Using the generic formula for the evaluation representation of the level-one generators given in \eqref{eq:evalrep}, we obtain the following explicit expressions in one dimension:
\begin{align}\label{Phat undef}
    \levo{P}
    &= \half\sum_{j=1}^n\sum_{k={j+1}}^n \brk*{ \levz{D}_j\levz{P}_k - \levz{P}_j \levz{D}_k }+\sum^n_{j=1} \Eval_j \levz{P}_j\, ,\\
    \levo{K}
    &= \half\sum_{j=1}^n\sum_{k={j+1}}^n  \brk*{\levz{K}_j\levz{D}_k -\levz{D}_j \levz{K}_k}+\sum^n_{j=1} \Eval_j \levz{K}_j\,, \label{Khat undef}\\
    \levo{D}
    &=
    \sfrac{1}{4} \sum_{j=1}^n\sum_{k={j+1}}^n  \brk*{ \levz{P}_j \levz{K}_k-\levz{K}_j\levz{P}_k}+\sum^n_{j=1} \Eval_j \levz{D}_j\,.
\end{align}
These obey the commutation relations
\begin{equation}
\comm*{\gen{D}}{\levo{P}}=\levo{P}\,,
\qquad \comm*{\levo{D}}{\gen{K}}=-\levo{K}\,,
\qquad \comm*{\levo{P}}{\gen{K}}=2\levo{D}\,.
\end{equation}
For the rest of the paper, the generator $\levo{P}$ and its density play a distinguished role, providing a symmetry for generic, i.e.\ non-conformal Feynman graphs. 

\paragraph{Symmetry Bootstrap.}

In order to illustrate what could be described as ``defining an integral via its spacetime symmetries'', let us bootstrap the above result for the three-point integral \eqref{eq:threepointundeformed} following \cite{Ferrando:2025duw}.
Using the integral's translation invariance and dilatation weight, we make the ansatz
\begin{equation}
	I_3 = \frac{\phi(z)}{\abs{x_{13}}^{2(a_1+a_2+a_3)-1}} \,, \qquad\quad z=\frac{x_{23}}{x_{13}}\,.
\end{equation}
Next, we evaluate the two-point symmetries \eqref{eq:2ptsym} for one of the pairs of external legs $j,k$.%
\footnote{Since this integral is symmetric under permutation of the external legs, the choice does not matter.} Requiring invariance under e.g.\ $\levo{P}_{12}$ implies the ordinary second order differential equation
\begin{equation}
	\brk[s]3{z(z-1)\frac{\dd^2}{\dd z^2}+2\brk[s]*{(a_1+2a_2+a_3)z-a_2-a_3}\frac{\dd}{\dd z}+2a_2(2\sum_{j=1}^3 a_j-1)}\phi(z)=0\, .
\end{equation}
This particular equation is solved by Gauss' hypergeometric functions ${}_2F_1$. In order to illustrate the procedure that generalises to the multi-variable case, we solve instead the equation by hand using the Frobenius method: we make the following series ansatz,
\begin{equation}
	f(z) = z^{\rho} \,\sum_{j=0}^\infty b_j \,z^j\, .
\end{equation}
Plugging it into the differential equation and requiring the leading order in $z$ to vanish yields two solutions for the indicials:
\begin{equation}
	\rho^{(1)}=0\, , \qquad\qquad \rho^{(2)}=1-2(a_2+a_3)\, ,
\end{equation}
corresponding to a solution basis of two functions $\{f^{(1)},f^{(2)}\}$. The differential equation translates into a recurrence equation for the series coefficients $b_j$ in the ansatz for $\rho^{(1)}=0$:
\begin{equation}
	(j+2a_2)[j-1+2(a_1+a_2+a_3)]b_j-(j+1)(j+2a_2+2a_3)b_{j+1}=0\,.
\end{equation}
This equation is solved by
\begin{equation}
	b_j= \frac{\brk*{2a_2}_{j}\brk*{2(a_1+a_2+a_3)-1}_{j}}{j! \brk*{2(a_2+a_3)}_{j}}\,,
\end{equation}
with the Pochhammer symbol $(a)_j=\Gamma(a+j)/\Gamma(a)$.
The solution for $b_j$ represents the summand of the Gauss hypergeometric function ${}_2F_1$. Hence, the function $\phi(z)$ can be written as a linear combination of
the resulting series with coefficients $b_{j+\rho^{(1)}}$ and $b_{j+\rho^{(2)}}$:
\begin{equation}
\label{eq:c1c2}
\phi(z)=
c_1\, \GG{2}{1}{2a_2,2\sum_j a_j-1}{2(a_2+a_3)}{z}
+
c_2 \,z^{1-2(a_2+a_3)}  \GG{2}{1}{2a_1,1-2a_3}{2(1-a_2-a_3)}{z} .
\end{equation}
Finally, the coefficients $c_1$ and $c_2$ are fixed by evaluating the integral in special kinematic limits and using the following chain relation:
\begin{equation}
		\int \frac{\dd x_0}{|x_{01}|^{2a_1}|x_{02}|^{2a_2}} =\frac{ \sqrt{\pi}\, A(a_1)A(a_2)A(1-a_1-a_2)}{|x_{12}|^{2(a_1+a_2)-1}}\, ,
\end{equation}
with $A(a)$ defined in \eqref{eq:calF}.
In particular,
\begin{align}
z\to0:\quad \left.I_3\right|_{x_3\to x_2}&=\int \frac{\dd x_0}{\abs{x_{01}}^{2a_1}\abs{x_{02}}^{2(a_2+a_3)}}=\frac{\sqrt{\pi}A(a_1)A(a_2+a_3)A(1-a_1-a_2-a_3)}{\abs{x_{12}}^{2(a_1+a_2+a_3)-1)}}\,,
\end{align}
which determines the first coefficient to be
\begin{equation}
c_1=\sqrt{\pi}A(a_1)A(a_2+a_3)A(1-a_1-a_2-a_3)\,,
\end{equation}
since the second term in \eqref{eq:c1c2} vanishes in the limit and the first Gauss hypergeometric function goes to 1.
Similarly, one can determine the second coefficient $c_2$ of the non-analytic term to end up with the complete solution \eqref{eq:resultI32F1}, see \cite{Ferrando:2025duw} for further details.


\section{Ingredients for Quantum Deformations}
\label{sec:IngQDef}

In this section we introduce some notions of quantum deformation that will be used to deform the above Feynman integrals.

\subsection{Quantum Deformed Calculus}
\label{sec:quantcalc}

To start with, let us discuss the idea of q-deformed calculus in general, as it appears in many different contexts.
In the following we will assume that $0<q<1$.

\paragraph{Integration and Differentiation.}

Jackson integration is the q-analogue of ordinary integration, replacing an integral by a weighted sum over a lattice. The Jackson integral from $0$ to $a$ is defined by 
\begin{equation}
	\int_0^a f(x)\,\dd_qx = (1-q)a\sum_{n=0}^{+\infty}q^n f(aq^n)\, .
\end{equation}
and the integral from $a$ to $b$ by subtraction:
\begin{equation}
\int_a^b f(x)\,\dd_q x
=
\int_0^b f(x)\, \dd_qx
-
\int_0^a f(x)\,\dd_qx\, .
\end{equation}
We also define
\begin{equation}
	\int_0^{a\infty} f(x)\,\dd_qx = \lim_{N\to+\infty} \int_0^{aq^{-N}} f(x)\,\dd_qx = (1-q)a\sum_{n=-\infty}^{+\infty}q^n f(aq^n)\, ,
	\label{eq:intinf}
\end{equation}
with $a\in\mathbb{R}^*\equiv \mathbb{R}\backslash \{0\}$ the base point of the lattice. The corresponding q-derivative is defined as
\begin{equation}
	\qd f(x) = \frac{f(x)-f(qx)}{(1-q)x}\, ,
\end{equation}
such that the combination of integration and differentiation satisfies the q-analogue of the fundamental theorem of calculus:
\begin{equation}
	\int_0^a \qd f(x)\,\dd_qx = f(a)-f(0)\, .
\end{equation}

Ordinary calculus is naturally adapted to translations with the derivative comparing nearby points separated additively, i.e.\ via $x \to x+\epsilon$. Similarly, the ordinary integral sums over a continuum with translation-invariant measure $\dd x$. Jackson calculus instead is adapted to scalings and the $q$-derivative compares points $x$ and $qx$,
while the Jackson integral sums over the multiplicative lattice $x_n=aq^n$.
The measure is not translation-invariant but scale-covariant, i.e.\ neighbouring points have constant ratio ${x_{n+1}}/{x_n}=q$ rather than constant difference.


\paragraph{Differential Equations vs q-Difference Equations.}

The quantum analogue of ordinary differential equations is given by q-difference equations. Consider for instance the q-difference equation
\begin{equation}
 f(qx)=a(x)f(x)\,,
\label{eq:sampqdiff}
\end{equation}
where sometimes it is useful introduce the q-shift operator $T_q$ for the left hand side as $T_qf(x):= f(qx)$.
Assume that the above equation has the particular solution $f_0(x)$. For a q-periodic function $g(x)$ with $g(qx)=g(x)$, any function of the form $g(x)f_0(x)$ will hence also solve the above q-difference equation. For this reason, in many q-function problems, solutions are only specified up to q-periodic functions. If we switch to logarithmic coordinates $y=\log(x)$, the q-periodicity turns into ordinary periodicity:
\begin{equation}
g(y+\log(q))=g(y).
\end{equation}

\paragraph{Quantum Orbit.}

It is useful to introduce the notion of a \emph{q-orbit} of a point $x_0$ as the lattice 
\begin{equation}
	\mathcal{O}_q(x_0)=\{q^N x_0: N\in \mathbb{Z}\}\, .
\end{equation}
At various places throughout the paper we will consider limits along a q-orbit, which is a weaker version of the ordinary limit. For instance, the limit $x\to 0$ of a function $f(x)$ on a q-orbit takes the fom
\begin{equation}
\lim_{\substack{x\to 0\\ x\in\mathcal O_q(x_0)}} f(x):= \lim_{N\to \infty} f(q^N x_0)\ .
\end{equation}


\paragraph{Classical Limit.}

In the limit $q\to 1$, the multiplicative step $x\to qx$ becomes infinitesimal. We write $q=e^{-\hbar}$
such that
\begin{equation}
	qx = e^{-\hbar}x = x-\hbar x+\mathcal{O}(\hbar^2)\, .
\end{equation}
Then, in the limit the q-derivative turns into ordinary differentiation:
\begin{equation}
	\qd f(x) = \frac{f(x)-f(qx)}{(1-q)x} \quad \stackrel{q\to1}{\longrightarrow} \quad\frac{\dd}{\dd x}f(x)\, .
\end{equation}
For the Jackson integral, we first rewrite
\begin{equation}
	\int_0^a f(x)\,\dd_qx = \sum_{n=0}^\infty (x_n-x_{n+1})f(x_n)\, ,
\end{equation}
where $x_n=aq^n$.
This shows that for $q\to 1$ we have
\begin{equation}
	\int_0^a f(x)\,\dd_qx \quad \longrightarrow \quad \int_0^a f(x)\,\dd x\, .
\end{equation}
Thus, finite multiplicative q-steps become infinitesimal additive steps in the undeformed limit.

Finally, let us take a classical limit of the above sample q-difference equation \eqref{eq:sampqdiff} given by
\begin{equation}
	f(qx)=a(x)f(x).
\end{equation}
In order to obtain a reasonable classical limit, we assume $a(x)$ to be $\hbar$-dependent and close to 1, writing
\begin{equation}
	q=e^{-\hbar}, \qquad a(x)=e^{-\hbar A(x)+\mathcal{O}(\hbar^2)}=1-\hbar A(x)+\mathcal{O}(\hbar^2)\, .
\end{equation}
Hence, we have
\begin{equation}
	f(qx) = f(x)-\hbar x f'(x)+\mathcal{O}(\hbar^2)\, ,
\end{equation}
such that the above $q$-difference equation becomes
\begin{equation}
	f(x)-\hbar x f'(x) = \bigl(1-\hbar A(x)\bigr)f(x) + \mathcal{O}(\hbar^2)\, .
\end{equation}
At order $\hbar$, this results in the differential equation
\begin{equation}
	x f'(x)=A(x)f(x)\, .
\end{equation}


\subsection{Quantum Hypergeometric Functions and Quantum Logarithms}

In order to compute q-deformed Feynman integrals, we have to introduce the space of functions we are working on.
Consider the ordinary Gau{\ss} hypergeometric function
\begin{equation}
\GG{2}{1}{a,b}{c}{z}
=
\sum_{n=0}^{+\infty}
\frac{(a)_n (b)_n}{(c)_n}
\frac{z^n}{n!}\, ,
\end{equation}
with the Pochhammer symbol defined as
\begin{equation}
	(a)_n = \frac{\Gamma(a+n)}{\Gamma(a)}\, .
\end{equation}
Similarly, we introduce the q-deformed hypergeometric function
\begin{equation}
	{}_2\phi_1\big[\genfrac{}{}{0pt}{1}{\alpha,\beta}{\gamma};q;z\big] = \sum_{n=0}^{+\infty} \frac{(\alpha;q)_n (\beta;q)_n}{(\gamma;q)_n } \frac{z^n}{(q;q)_n}\, ,
\end{equation}
where the q-Pochhammer symbol is defined as
\begin{equation}
	(\alpha;q)_0 = 1\, , \qquad (\alpha;q)_n = \prod_{k=0}^{n-1} (1-\alpha q^k)\, , \qquad n \geqslant 1\, .
\end{equation}
For $\abs{q}<1$ we can also set $n=\infty$. Then the formula
\begin{equation}
	(\alpha;q)_n = \frac{(\alpha;q)_\infty}{(\alpha q^n;q)_\infty}
\end{equation}
is used to define $(\alpha;q)_n$ for negative $n$. Note that for all $n$, we have the classical limit
\begin{equation}
	\lim_{q\to 1}\frac{(q^a;q)_n }{(1-q)^n } = (a)_n\, .
\end{equation}
Alternatively, we can also write
\begin{equation}
(q^a;q)_n
=
(1-q)^n \frac{\Gamma_q(a+n)}{\Gamma_q(a)}\, ,
\end{equation}
where for $\abs{q}<1$, the q-gamma function is defined as
\begin{equation}
	\Gamma_q(a) = (1-q)^{1-a} \frac{(q;q)_\infty}{(q^a;q)_\infty}\, .
\end{equation}
In complete analogy, we can q-deform other hypergeometric functions in several variables. 
For this purpose we may extend the definition of the q-Pochhammer symbol to
 include several parameters as in
\begin{equation}
	(\alpha_1,\alpha_2,\dots,\alpha_m;q)_n = (\alpha_1;q)_n (\alpha_2;q)_n \cdots (\alpha_m;q)_n\, .
\end{equation}
Note also the q-binomial theorem which states that
\begin{equation}
	{}_1\phi_0(\alpha;q,z):=\sum_{k=0}^{+\infty} \frac{(\alpha;q)_n}{(q;q)_n} z^n=\frac{(\alpha z;q)_\infty}{(z;q)_\infty}, \qquad \abs{z}<1 ,\quad \abs{q}<1\, .
\end{equation}
For the case $\alpha=q^a$ this gives
\begin{equation}\label{qbinom}
	\sum_{n=0}^{+\infty} \frac{(q^a;q)_n}{(q;q)_n}z^n = \frac{(q^a z;q)_\infty}{(z;q)_\infty}\, ,
\end{equation}
which is the q-analogue of the undeformed binomial expansion taking the form
\begin{equation}
	\sum_{n=0}^{+\infty} \frac{(a)_n}{n!}z^n = (1-z)^{-a}\, .
\end{equation}

\paragraph{q-Appell Functions.}

Similar to the above deformation of the single-variable Gauss hypergeometric function ${}_2F_1$, we can deform the two-variable Appell hypergeometric functions. The first of the four Appell functions for instance, is given by the double series
\begin{equation}
	F_1\left[\genfrac{}{}{0pt}{1}{a,b_1,b_2}{c};x,y\right] = \sum_{m,n=0}^{+\infty} \frac{(a)_{m+n}(b_1)_m(b_2)_n
}{(c)_{m+n}\,m!\,n!}\,x^m y^n\, .
\end{equation}
The analogous $q$-Appell function takes the form
\begin{equation}\label{eq:Phi1 function}
	\Phi_1\left[\genfrac{}{}{0pt}{1}{\alpha,\beta_1,\beta_2}{\gamma};q;x,y\right] = \sum_{m,n=0}^{+\infty} \frac{(\alpha;q)_{m+n}(\beta_1;q)_m(\beta_2;q)_n}{(\gamma;q)_{m+n}(q;q)_m(q;q)_n} \,x^m y^n\, .
\end{equation}
We also define a q-deformation of the Horn function $G_2$ as
\begin{equation}\label{qG2}
    \Phi_{G_2} \big[\genfrac{}{}{0pt}{1}{\alpha_1,\alpha_2}{\beta_1,\beta_2};q;x,y\big] = \sum_{m,n=0}^{+\infty}\frac{(\alpha_1;q)_m(\alpha_2;q)_n (\beta_2;q)_{m-n}}{(q/\beta_1;q)_{m-n}(q;q)_m(q;q)_n} (-x)^m (-y)^n\, .
\end{equation}
We will see that the above two q-deformed two-variable functions are building blocks for the quantum deformed three-point integral discussed in \Secref{sec:threepointint}. 

Similarly, for the $n$-point integral, the q-deformation of the Lauricella $F_D$ function enters and has the form
\begin{equation}
    \Phi_D\! \left[\genfrac{}{}{0pt}{1}{\alpha;\beta_1,\dots,\beta_n}{\gamma};q;x_1,\dots,x_n\right] = \sum_{m_1,\dots,m_n\geqslant 0}\frac{(\alpha;q)_{|m|}}{(\gamma;q)_{|m|}}\prod_{i=1}^n \frac{(\beta_i;q)_{m_i}}{(q;q)_{m_i}} x_i^{m_i}\, ,
\end{equation}
where $|m|=\sum_{i=1}^n m_i$.

\paragraph{q-theta Function.}

We will also use the concept of q-theta functions defined as
\begin{equation}
	\theta_q(z) := (z;q)_\infty (q/z;q)_\infty\, ,
\end{equation}
with the series representation
\begin{equation}
	\theta_q(z) = \frac{1}{(q;q)_\infty} \sum_{n=-\infty}^{+\infty} (-1)^n q^{n(n-1)/2} z^n\, ,
\end{equation}
and obeying the quasi-periodicity condition
\begin{equation}\label{quasi-periodicity theta}
	\theta_q(q^m z) = (-1)^m q^{-m(m-1)/2} z^{-m}\theta_q(z)\,.
\end{equation}
The q-theta function can be understood as the q-analogue of the sine function. It appears for instance in the reflection formula for the q-gamma function:
\begin{equation}
	\Gamma_q(a) \Gamma_q(1-a) = (1-q) \frac{(q;q)_{\infty}^2}{\theta_q(q^a)}\, .
\end{equation}


\paragraph{Quantum Logarithms.}

The quantum logarithm is not a uniquely defined object, it can have several different definitions. Two kinds of quantum logarithm are used in the course of this paper. One is defined as \cite{roquefeuil2019quantum}
\begin{equation}
    \ell_q(x):=-x\frac{\dd}{\dd x}\ln\theta_q(-x)\, ,
\end{equation}
and its classical limit reads $\lim_{q\to 1}\ln (q)\ell_q(x)=\ln x$; another version is given by \cite{bouzeffour2016asymptotic}
\begin{equation}
       \Li_1(x;q):=\sum_{n=1}^{+\infty}\frac{x^n}{[n]_{q^2}}\, , \qquad [n]_q=\frac{1-q^n}{1-q}\, .
\end{equation}
Its classical limit is $-\ln(1-x)$. Moreover, the latter definition can be extended to quantum polylogarithms, which can be defined as (cf.\ e.g.\ \cite{2001math.....11022S})
\begin{equation}
\label{eq:qLi}
    \Li_k(x;q):=\sum_{n=1}^{+\infty}\frac{x^n}{[n]_{q}^k}\, ,
\end{equation}
and obey the relation
\begin{equation}
    x D_q \Li_k(x;q) = \Li_{k-1}(x;q)\, .
\end{equation}


\subsection{Quantum Symmetry in One Dimension}
\label{sec:QuantAlg}

Next we want to understand what happens if we quantum deform the symmetries which characterise the classical Feynman integrals discussed in \Secref{sec:classfeynint}. In particular, we intend to understand to what extent we can still define a class of \emph{quantum deformed Feynman integrals} as symmetry invariants. Let us first review some background material to fix our conventions.

\paragraph{Quantum Deformation of the 1D Conformal Algebra.}

We want to study the algebra $\mathrm{U}_q[\mathfrak{sl}(2)]$, which has generators $\qgen{P},\qgen{K},q^{\pm2\qgen{D}}$ satisfying%
\footnote{
Often one uses the notation
\begin{equation}
	\qgen{P}\equiv \gen{E}\,, \qquad \qgen{K} \equiv \gen{F}\,, \qquad q^{\pm 2\qgen{D}}\equiv \gen{K}^{\pm 1}\,,
\end{equation}
but here we wish to make the relation to the undeformed algebra as transparent as possible.
}
\begin{equation}\label{comm rel Uq}
	q^{2\qgen{D}} \qgen{P} q^{-2\qgen{D}} = q^2\qgen{P}\,, \qquad q^{2\qgen{D}} \qgen{K} q^{-2\qgen{D}} = q^{-2}\qgen{K}\,, \qquad \comm{\qgen{P}}{\qgen{K}} = \frac{q^{2\qgen{D}}-q^{-2\qgen{D}}}{q-q^{-1}}\, .
\end{equation}
Here we employ the notation $\qgen{J}$ to denote the quantum deformation of the generator $\gen{J}$.
We call $\mathrm{U}_q[\mathfrak{sl}(2)]$ a deformation of $\mathrm{U}[\mathfrak{sl}(2)]$ because if we formally send $q\to 1$ and write 
\begin{equation}
	\qgen{P} = \gen{P} + \Order{\ln q}\, , \qquad \qgen{K} = \gen{K} + \Order{\ln q}\, , \qquad\qgen{D} = \gen{D}\, , 
\end{equation}
then the defining relations \eqref{comm rel Uq} become the defining commutation relations of $\mathfrak{sl}(2)$.\footnote{More precisely, one needs to first define an integral form of $\mathrm{U}_q[\mathfrak{sl}(2)]$, as explained in \cite{ChariPressley} for instance. An integral form is a $\mathbb{Z}[q,q^{-1}]$-subalgebra that generates $\mathrm{U}_q[\mathfrak{sl}(2)]$ after extension of the scalars to $\mathbb{Q}(q)$. For example, the $\mathbb{Z}[q,q^{-1}]$-subalgebra generated by $\qgen{P},\qgen{K},q^{\pm2\qgen{D}}$, and $\comm{\qgen{P}}{\qgen{K}}$, with the third relation in \eqref{comm rel Uq} replaced by $(q-q^{-1})\comm{\qgen{P}}{\qgen{K}} = q^{2\qgen{D}}-q^{-2\qgen{D}}$. The specialisation at any $q\in\mathbb{C}^*$ is now well-defined and for $q=1$, if we further quotient out by the ideal generated by $q^{2\qgen{D}}-1$, the resulting algebra is isomorphic to $\mathrm{U}[\mathfrak{sl}(2)]$.}

The $q$-deformed algebra is a Hopf algebra with coproduct 
\begin{equation}
	\Delta(\qgen{P}) = \qgen{P}\otimes q^{2\qgen{D}} + \idop\otimes \qgen{P}\, ,\qquad
	\Delta(\qgen{K}) = \qgen{K}\otimes \idop + q^{-2\qgen{D}}\otimes \qgen{K}\,  ,\qquad
	\Delta(q^{2\qgen{D}}) = q^{2\qgen{D}}\otimes q^{2\qgen{D}}\, .
\end{equation}
Note that this coproduct is non-trivial (i.e.\ nonlocal) as opposed to its primitive $q\to 1$ limit.
For completeness we also give the deformation of the quadratic Casimir operator:
\begin{equation}
	C = -\qgen{K}\qgen{P} + \frac{2-q^{1+2\qgen{D}} - q^{-1-2\qgen{D}}}{(q-q^{-1})^2}\, .
\end{equation}

\paragraph{Quantum Affine Algebra $\mathrm{U}_q[\widehat{\mathfrak{sl}(2)}]$.}

We introduce the additional generators $\qgen{p}, \qgen{k}, q^{\pm2\qgen{d}}$, satisfying the relations
\begin{equation}
	q^{2\qgen{d}} \qgen{p} q^{-2\qgen{d}} = q^{-2}\qgen{p}\,, \qquad q^{2\qgen{d}} \qgen{k} q^{-2\qgen{d}} = q^2\qgen{k}\,, \qquad \comm{\qgen{p}}{\qgen{k}} = \frac{q^{-2\qgen{d}}-q^{2\qgen{d}}}{q-q^{-1}}\,,
\end{equation}
as well as
\begin{equation}
	q^{2\qgen{D}} \qgen{p} q^{-2\qgen{D}} = q^2\qgen{p}\,, \quad q^{2\qgen{D}} \qgen{k} q^{-2\qgen{D}} = q^{-2}\qgen{k},\quad q^{2\qgen{d}} \qgen{P} q^{-2\qgen{d}} = q^{-2}\qgen{P}\,, \quad q^{2\qgen{d}} \qgen{K} q^{-2\qgen{d}} = q^2\qgen{K}\,,
\end{equation}
and the commutators
\begin{equation}
	\comm{\qgen{P}}{\qgen{p}} = \comm{\qgen{K}}{\qgen{k}} = \comm{q^{2\qgen{D}}}{q^{2\qgen{d}}} = 0\, .
\end{equation}
There are four more quartic relations that we will not need, but which we present in \Appref{app:algebra} for completeness. The coproduct for the generators reads
\begin{equation}
	\Delta(\qgen{p}) = \qgen{p} \otimes \idop + q^{-2\qgen{d}}\otimes \qgen{p}\, ,\qquad \Delta(\qgen{k}) = \qgen{k}\otimes q^{2\qgen{d}}+ \idop\otimes \qgen{k}\, ,\qquad \Delta(q^{2\qgen{d}}) = q^{2\qgen{d}}\otimes q^{2\qgen{d}}\, .
\end{equation}

\paragraph{Representation.}
The representations we consider are labeled by two complex numbers $\Delta$ and $s$, and act on functions of a single variable. They are defined by
\begin{align}\label{representation def}
	[q^{2\qgen{D}}f](x) &= q^{-2\Delta}f(x/q^2)\, ,\nonumber\\
	[\qgen{P}f](x) &= -q^{-2s-\Delta} D_{q^{-2}} f(x)\, ,\\
	[\qgen{K}f](x) &= q^{\Delta+2s} x \frac{q^{2\Delta}f(xq^2) - q^{-2\Delta}f(x)}{q-q^{-1}}\, ,\nonumber
\end{align}
and 
\begin{equation}
	q^{2\qgen{d}} f = q^{-2\qgen{D}}f\, , \qquad \qgen{p} f = q^{4s} \qgen{P}f\, , \qquad \qgen{k} f = q^{-4s} \qgen{K}f\, .
\end{equation}
We refer to $s$ as the evaluation parameter. The eigenvalue of the $\mathrm{U}_q[\mathfrak{sl}(2)]$ Casimir operator reads
\begin{equation}
	C = - \left(\frac{q^{\Delta - \frac{1}{2}} - q^{\frac{1}{2} - \Delta}}{q - q^{-1}}\right)^2\, .
\end{equation}

Let us point out that for such representations, if we formally set $\qgen{P} = \gen{P} + \Order{\ln q}$, $\qgen{K} = \gen{K} + \Order{\ln q}$, and $\qgen{D} = \gen{D}$, then we may write
\begin{align}
	\Delta(\qgen{p} - \qgen{P}) &\sim 2\ln q\left(\gen{D}\otimes\gen{P} - \gen{P}\otimes\gen{D} + 2s_1\gen{P}\otimes \mathds{1} + 2s_2\mathds{1}\otimes \gen{P}\right)\, ,\\
	\Delta(\qgen{K} - \qgen{k}) &\sim 2\ln q\left(\gen{K}\otimes\gen{D} - \gen{D}\otimes\gen{K} + 2s_1\gen{K}\otimes \mathds{1} + 2s_2\mathds{1}\otimes \gen{K}\right)\, ,
\end{align}
as $q$ goes to $1$. Comparison with the Yangian level-one generators $\levo{P}$ and $\levo{K}$, given in \eqref{Phat undef} and \eqref{Khat undef} respectively, motivates the definitions
\begin{equation}
	\levoq{P} := \frac{\qgen{p} - \qgen{P}}{2(q - q^{-1})}\,,
	\qquad\qquad
	\levoq{K} := \frac{\qgen{K} - \qgen{k}}{2(q - q^{-1})}\,.
\end{equation}

\paragraph{Inversion.}

There exists an automorphism of the quantum affine algebra that exchanges $\qgen{P} \leftrightarrow q\qgen{k}$, $\qgen{K} \leftrightarrow q^{-1}\qgen{p}$ and $q^{2\qgen{D}} \leftrightarrow q^{2\qgen{d}}$. For the representations we are considering, this automorphism is realised through conjugation by the inversion $\mathrm{I}$. The latter is the involution ($\mathrm{I}^2=1$) defined on functions of one variable by
\begin{equation}\label{inversion}
	[\mathrm{I} f](x) = \frac{1}{|x|^{2\Delta}} f\brk*{\frac{1}{x}}\, .
\end{equation}
For any representation of the type \eqref{representation def}, we have
\begin{equation}
	\mathrm{I} \qgen{P} \mathrm{I} = q\qgen{k}\, ,\qquad \mathrm{I} \qgen{K} \mathrm{I} = q^{-1}\qgen{p}\, ,\qquad \mathrm{I} q^{2\qgen{D}} \mathrm{I} = q^{2\qgen{d}}\, .
\end{equation}
This is clearly compatible with the coproduct such that for any tensor product of these representations we have
\begin{equation}\label{IPI=k}
	\mathrm{I} \Delta(\qgen{P}) \mathrm{I} = q\Delta(\qgen{k})\, ,\qquad \mathrm{I} \Delta(\qgen{K})\mathrm{I} = q^{-1}\Delta(\qgen{p})\, ,\qquad \mathrm{I} \Delta(q^{2\qgen{D}}) \mathrm{I} = \Delta(q^{-2\qgen{D}})\, .
\end{equation}

\section{Quantum Feynman Rules}
\label{sec:rulesandints}

For every vertex we use the following Jackson integration, which replaces the ordinary integral by a weighted sum over a geometric lattice, cf.\ \Secref{sec:quantcalc}:
\begin{equation}
\int_{-\infty}^{+\infty} f(x)\,\dd_qx
=
(1-q)
\sum_{n=-\infty}^{+\infty}
q^n
\brk[s]*{
f(q^n)+f(-q^n)
}.
\end{equation}
Here we have set the base point of the lattice to $\pm1$, cf.\ \eqref{eq:intinf}.
Recall that we always assume that $0<q<1$.


\subsection{Quantum Propagator}
\label{sec:prop}

In the classical case, the massless propagator is a function of two variables characterised by Poincar\'e invariance and a well-defined weight under dilatations. It is natural to require similar constraints for our quantum propagator. In one dimension, the Poincar\'{e} group has a single generator, namely $\gen{P}$ for translations. However, we saw that both $\qgen{P}$ and $\qgen{p}$ are valid candidates for q-deformations of $\gen{P}$ since they have the same classical limit. We thus require that the quantum propagator with weight $a$, which we denote $f_a$, satisfies\footnote{Here the coproduct $\Delta$ should not be confused with the scaling dimensions $\Delta_j$ carrying a label. Below we will typically not write the coproduct sign explicitly.}
\begin{equation}\label{Poincare covariance}
	f_a(c x_1, cx_2) = |c|^{-2a} f_a(x_1,x_2)\, ,\qquad \Delta(\qgen{P}) f_a = \Delta(\qgen{p}) f_a = 0\, .
\end{equation}
These three conditions are consistent provided $\Delta_1+\Delta_2 + 2(s_1-s_2)=2a+1$, and we can rewrite the last two equations as
\begin{equation}\label{qdiff eqns propagator}
	f_a(q^2 x_1,x_2) = \frac{q^{1-2a} x_1 - x_2}{q^{1+2a} x_1 - x_2}f_a(x_1,x_2)\, .
\end{equation}
A function that obeys these constraints also satisfies
\begin{equation}\label{PK invariance qprop}
	[D_{q^{-2},1} f_a](x_1,x_2) + [D_{q^{-2},2} f_a](q^{-1}x_1,qx_2) = [\widetilde{D}^{(a)}_{q^2,1} f_a](q^{-1}x_1,q x_2) + [\widetilde{D}^{(a)}_{q^2,2} f_a](x_1,x_2) = 0\, ,
\end{equation}
where 
\begin{equation}\label{Kderivative}
	\widetilde{D}^{(a)}_{q^2}f (x) = x \frac{q^{2a}f(q^2 x) - q^{-2a} f(x)}{q-q^{-1}}\, ,
\end{equation}
is the operator that enters in the action of $\qgen{K}$, see \eqref{representation def}. Moreover, if we choose
\begin{equation}
	\Delta_1 = \Delta_2 = a\,, \qquad s_1 - s_2 = \frac{1}{2}\, ,
\end{equation}
then $f_a$ is actually invariant under the full quantum affine algebra $\mathrm{U}_q[\widehat{\mathfrak{sl}(2)}]$.

\paragraph{Two-Point Symmetries.}

Note that the conditions \eqref{Poincare covariance} also imply the following important relation for a product of propagators
\begin{equation}\label{two-point sym}
	\Delta(\qgen{p} - \qgen{P}) f_{a_1}(x_0,x_1) f_{a_2}(x_0,x_2)=0\, ,
\end{equation}
where
\begin{equation}
	\Delta(\qgen{p} - \qgen{P}) = q^{-2s_1-\Delta_1} \qdmt\otimes q^{2\gen{D}} + q^{-2s_2-\Delta_2} \idop \otimes \qdmt - q^{2s_1-\Delta_1} \qdmt\otimes \idop - q^{2s_2-\Delta_2} q^{2\gen{D}} \otimes \qdmt
\end{equation}
acts only on $x_1$ and $x_2$, and the representation labels must be chosen such that
\begin{equation}\label{constraints two-point sym}
	\Delta_1-2s_2 = 2a_1\, ,\quad \Delta_2+2s_1 = 2a_2\, .
\end{equation}
In the undeformed case, the analogous symmetry reads
\begin{equation}\label{undef two-point}
	[(x_1-x_2)\p_1 \p_2 + (\Delta_1-2s_2)\p_2 - (\Delta_2+2s_1)\p_1] \frac{1}{|x_1-x_0|^{2a_1} |x_2-x_0|^{2a_2}} = 0\, ,
\end{equation}
which is also satisfied provided \eqref{constraints two-point sym} is verified. We usually choose to set $\Delta_i = a_i$, and we then rewrite \eqref{undef two-point} as
\begin{equation}
	\levo{P}_{12} \frac{1}{|x_1-x_0|^{2a_1} |x_2-x_0|^{2a_2}} = 0\, ,
\end{equation}
where the differential operator is given by
\begin{equation}
	\levo{P}_{12} = \gen{D}\otimes\gen{P} - \gen{P}\otimes\gen{D} - a_1 \idop\otimes\gen{P} + a_2 \gen{P}\otimes \idop\, .
\end{equation}

In analogy, we define the q-deformed operator
\begin{equation}
    \levoq{P}_{jk}=\frac{q^{-a_j-a_k}}{q-q^{-1}}\big(\qdmt\otimes q^{2\gen{D}} + q^{2a_j} \idop \otimes \qdmt - q^{2a_k} \qdmt\otimes \idop - q^{2\gen{D}} \otimes \qdmt\big),
\end{equation}
with $j<k$, which satisfies
\begin{equation}
    \levoq{P}_{jk}\, f_{a_j}(x_0,x_j)f_{a_k}(x_0,x_k)=0\, .
\end{equation}
In the classical limit, the two-site $\qgen{P}$ and $\qgen{p}$ can be expanded as
\begin{equation}
    \begin{aligned}
        &\qgen{P}_{ij}=\gen{P}_i+\gen{P}_j-\big[2\gen{P}_i\gen{D}_j-\sum_{k=i,j}(\Delta_k+2s_k-\gen{D}_k)\gen{P}_k\big]\hbar+\Order{\hbar^2},
        \\
        &\qgen{p}_{ij}=\gen{P}_i+\gen{P}_j-\big[2\gen{D}_i\gen{P}_j-\sum_{k=i,j}(\Delta_k-2s_k-\gen{D}_k)\gen{P}_k\big]\hbar+\Order{\hbar^2}.
    \end{aligned}
\end{equation}
This shows that their classical limits both give the same undeformed translation at leading order, and their difference is non-vanishing only from subleading order.


\paragraph{Explicit Choice of q-Propagator.}

The q-difference equations \eqref{qdiff eqns propagator} characterise the function $f$ up to multiplication by a $q^2$-periodic function. However, we will use the $q^2$-Jackson integration, which is a sum over a $q^2$-lattice, so different choices for the propagator will only change the results by overall factors.%
\footnote{If we were $q^2$-integrating over $\mathbb{R}_+$ only and all the external points were also positive, then different choices of propagators would trivially change the value of the integral. But we will be integrating over $\mathbb{R}$ and the equations \eqref{qdiff eqns propagator} cannot relate $x_1>0$ to $x_1<0$ for instance. Hence, different choices of propagator would affect the integrals over $\mathbb{R}_-$ and $\mathbb{R}_+$ differently.} We will work with the following  propagator:
\begin{equation}\label{explicit prop}
	\prop_a(x_1,x_2) = \frac{(q^{1+2a} \sfrac{x_1}{x_2};q^2)_{\infty}}{\abs{x_2}^{2a}\, (q^{1-2a} \sfrac{x_1}{x_2};q^2)_{\infty}} = \frac{1}{\abs{x_2}^{2a}}\,{}_1\phi_0(q^{4a} ;q^2,q^{1-2a} \sfrac{x_1}{x_2})\, ,
\end{equation}
which indeed obeys \eqref{qdiff eqns propagator}. Such function already appeared in \cite{Bernard:1989jq} as a two-point correlator in a q-deformed CFT, and it was also notably used in \cite{Karakhanyan:2001wr,Derkachov:2007gr} as a q-deformed propagator.

The choice \eqref{explicit prop} is smooth for $x_1/x_2< q^{2a-1}$ (and $x_2\neq 0$) and has poles for $x_1 = x_2 q^{2(a-m)-1}$ for $m\in\mathbb{N}$. For $x_1/x_2<1$, the classical limit $q\to 1$ yields the classical propagator:
\begin{equation}
	\prop_a(x_1,x_2) \longrightarrow \frac{1}{|x_2-x_1|^{2a}}\, ,\qquad \frac{x_1}{x_2}<1\, .
\end{equation}
An alternative option would have been
\begin{equation}
	\tilde{\prop}_a(x_1,x_2) = \prop_a(x_2,x_1)\, ,
\end{equation}
which satisfies the same $q$-difference equations but is smooth for $x_2/x_1< q^{2a-1}$ (and $x_1\neq 0$), and has poles for $x_1 = x_2 q^{2(m-a)+1}$ for $m\in\mathbb{N}$. It yields the classical propagator as $q\to 1$ only if $x_2/x_1<1$.

The ratio of the two functions is
\begin{equation}
	h_a\Big(\frac{x_1}{x_2}\Big) = \frac{\prop_a(x_1,x_2)}{\prop_a(x_2,x_1)} = \left|\frac{x_1}{x_2}\right|^{2a} \frac{\theta_{q^2}(q^{1+2a} \sfrac{x_1}{x_2})}{\theta_{q^2}(q^{1-2a} \sfrac{x_1}{x_2})}\, ,
\end{equation}
which is clearly invariant under simultaneous rescaling of both variables, but also $q^2$-periodic in each of them separately since
\begin{equation}
	h_a(q^2 x) = h_a(x)\, .
\end{equation}
In \Secref{sec:conformal}, we will restrict ourselves to arguments of the form $x_1 = \sigma_1 q^{2m_1}$ and $x_2= \sigma_2 q^{2m_2}$ for integers $m_1$ and $m_2$, and signs $\sigma_i \in \{-1,+1\}$. In such a situation, $h_a(\pm q^{2m}) = 1$ so the two choices coincide: on the $q^2$-lattice the propagator is symmetric,
\begin{equation}\label{symmetry qprop}
	\prop_a(\sigma_1 q^{2m_1}, \sigma_2 q^{2m_2}) = \prop_a(\sigma_2 q^{2m_2}, \sigma_1 q^{2m_1})\,.
\end{equation}
We remark for future use that the propagator has the following asymptotic behaviours:
\begin{equation}\label{asymptotic qprop}
	\prop_a(q^{-2N}x_1,x_2) \sim q^{4aN}\frac{\theta_{q^2}(q^{1+2a} \sfrac{x_1}{x_2})}{|x_2|^{2a}\, \theta_{q^2}(q^{1-2a} \sfrac{x_1}{x_2})}\, ,\qquad \prop_a(x_1,q^{-2N}x_2) \sim \frac{q^{4aN}}{|x_2|^{2a}}\, ,
\end{equation}
as $N\to+\infty$. Moreover, under inversion it transforms in a simple way:
\begin{equation}
	\prop_a\brk*{\frac{1}{x_1},\frac{1}{x_2}} = |x_1 x_2|^{2a} f_a(x_2,x_1)\, .
\end{equation}

\subsection{Summary of Symmetries}

In this subsection, the explicit forms of the introduced symmetry operators acting on a function $f(x_1,\dots,x_n)$ are collected for later use. The two $n$-site translation operators have the form
\begin{align}
        \Delta(\qgen{P}) &= - \sum_{i=1}^n q^{-2s_i-\Delta_i}D_{q^{-2},i}\prod_{j=i+1}^n q^{2\qgen{D}_j}\, ,\\
        \Delta(\qgen{p}) &= - \sum_{i=1}^n q^{2s_i-\Delta_i}\prod_{j=1}^{i-1} q^{2\qgen{D}_j}D_{q^{-2},i}\, ,
\end{align}
where the subscript $i$ of the q-derivative $D_{q^{-2},i}$ and the q-deformed dilatation density $\qgen{D}_i$ indicates that the operators act on the coordinate $x_i$. Similarly, we have for the two q-deformed dilatation operators
\begin{align}
        \Delta(q^{2\qgen{D}}) &= \prod_{i=1}^n q^{2\qgen{D}_i}\, ,\\
        \Delta(q^{2\qgen{d}}) &= \prod_{i=1}^n q^{-2\qgen{D}_i}\, ,
\end{align}
and for the special conformal generators
\begin{align}
        \Delta(\qgen{K}) &= \sum_{i=1}^n q^{2s_i+\Delta_i}\prod_{j=1}^{i-1} q^{-2\qgen{D}_j}\widetilde{D}^{(\Delta_i)}_{q^2,i}\, ,\\
        \Delta(\qgen{k}) &= \sum_{i=1}^n q^{-2s_i+\Delta_i}\widetilde{D}^{(\Delta_i)}_{q^2,i}\prod_{j=i+1}^n q^{-2\qgen{D}_j}\, ,
\end{align}
where we recall that $\widetilde{D}^{(\Delta_i)}_{q^2,i}$ is defined in \eqref{Kderivative}.

In order to show that the integrals we consider in the following are invariant under these symmetries, it is convenient to first derive some identities that follow easily from the relations~\eqref{PK invariance qprop}. They hold when $\Delta_i = a_i$ and the evaluation parameters are of the form
\begin{equation}
	s_i = c + \frac{1}{2}\left(\sum_{j>i} a_j - \sum_{j<i} a_j\right) = c + \frac{1}{2} \sum_j \operatorname{sign}(j-i) a_j\, ,
\end{equation}
where the constant $c$ is arbitrary, and we set $\operatorname{sign}(0) = 0$. These identities read
\begin{align}
	\Delta(\qgen{P}) \prod_{i=1}^n f_{a_i} &= q^{1-2c+\sum_i a_i}\, D_{q^2,0} \prod_{i=1}^n f_{a_i}\, , \label{P multi prop}\\
	\Delta(\qgen{p}) \prod_{i=1}^n f_{a_i} &= q^{1+2c+\sum_i a_i}\, D_{q^2,0} \prod_{i=1}^n f_{a_i}\, , \label{p multi prop}\\
	\Delta(\qgen{K}) \prod_{i=1}^n f_{a_i} &= q^{1+2c-\sum_i a_i}\, \widetilde{D}^{(\sum_i a_i)}_{q^{-2},0} \prod_{i=1}^n f_{a_i}\, ,\label{K multi prop}\\
	\Delta(\qgen{k}) \prod_{i=1}^n f_{a_i} &= q^{1-2c-\sum_i a_i}\, \widetilde{D}^{(\sum_i a_i)}_{q^{-2},0} \prod_{i=1}^n f_{a_i}\, ,\label{k multi prop}\
\end{align}
where the propagators are $f_{a_i}(x_0,x_i)$ and the operators on the left-hand sides only act on the $x_i$ for $i\geqslant 1$.

Note that for the q-deformation, $\qgen{P}$ invariance does not imply dependence on differences $x_{j}-x_k$ of coordinates as in the classical case. 
Rather the natural variables are ratios $x_j/x_k$, which are invariant under a common rescaling of spacetime points by $q$. 


\section{One-Loop Integrals}
\label{sec:OneLoop}

In this section we study all one-loop (or one-vertex) integrals in detail. After going through the examples of one, two and three external points, we provide the results for general $n$-point integrals.

\subsection{One-Point Integral}

In the undeformed case translation symmetry trivially implies that the one-point integral vanishes. In the q-deformed setup, however, translation plays a different role,
in particular it does not imply a dependence on the difference of coordinates. Hence, it makes sense to consider one-point integrals carefully.

We start from Ramanujan's summation formula (cf.\ Chapter 16, Entry 17 in \cite{berndt2012ramanujan})
\begin{equation}\label{Ramanujan id}
	\int_0^{+\infty} \frac{(q^{a}\sfrac{t}{x};q)_{\infty}}{(q^{-a}\sfrac{t}{x};q)_{\infty}} t^{2b-1} \dd_q t = \frac{\Gamma_q(2b)\, \Gamma_q(2a-2b)\, \theta_q(q^{1+a-2b}x)}{\Gamma_q(2a)\, \theta_q(q^{1+a}x)}\, ,
\end{equation}
provided the sum is well defined, namely if $\Re(a)>\Re(b)>0$ and $x$ is not equal to $q^{n-a}$ for some integer $n$. This immediately gives
\begin{equation}
	\int_{0}^{+\infty}\!\!\! f_a(x_0,x)\, \dd_{q^2} x_0 = \frac{x\,(1-q^2)}{|x|^{2a}(q^{2a-1}-q^{1-2a})}\, ,
	\end{equation}
and thus
\begin{equation}
	\int_{-\infty}^{+\infty}\!\!\! f_a(x_0,x)\, \dd_{q^2} x_0 = 0\, .
\end{equation}
This result could have been obtained by noting that the integral has scaling weight $a-1/2$ and that it is annihilated by the q-derivative, in view of \eqref{PK invariance qprop}. However, this argument fails if we integrate $f_a(x,x_0)$ instead. Indeed, one has
\begin{equation}\label{discontinuity}
	D_{q^{-2}} \int_{-\infty}^{+\infty}\!\!\! f_a(x,x_0)\, \dd_{q^2} x_0  = -\int_{-\infty}^{+\infty}\!\!\! D_{q^{-2},0} f_a(\sfrac{x}{q},qx_0)\, \dd_{q^2} x_0 = q^{2a+1}(f_a(x,0^+) - f_a(x,0^-)) \neq 0\, ,
\end{equation}
where the values at $0^\pm$ stand for the limits of $f(x,\pm q^{2N})$ as $N\to+ \infty$. They are not equal because the q-propagator is not continuous.
An explicit computation of the integral shows that
\begin{equation}
	\int_{-\infty}^{+\infty}\!\!\! f_a(x,x_0)\, \dd_{q^2} x_0 = \frac{2q^2(1-q^2)\, \theta_{q^4}(q^{4+4a})\, \theta_{q^4}(x^2)}{(1-q^{2-4a})\, (q^2;q^4)^2_\infty\, \theta_{q^4}(q^{2-4a} x^2)}\, ,
\end{equation}
which has the correct scaling weight.

Nonetheless, we note that when $x$ is on the lattice, i.e. $x=\pm q^{2m}$ for some integer $m$, then $\theta_{q^4}(x^2) = 0$ so that the second q-integral vanishes as well. This is consistent with the fact that the q-propagator is symmetric when both its arguments lie on the lattice, see \eqref{symmetry qprop}.

In the following we want to exclusively consider situations where the discontinuity of the q-propagator does not prevent us from integrating by parts, i.e. we want to avoid situations like \eqref{discontinuity}. To that end, we will always use integrands where the propagators connecting an integration point $x_0$ to an external one $x_i$ are of the form $f_a(x_0,x_i)$. Note that we do not need to worry about internal propagators because all integration points lie on the lattice.

\subsection{Two-Point Integral and Chain Relation}

Recall that in the undeformed case, Feynman integrals obey the following chain relation
\begin{equation}\label{chain relation}
		\int \frac{\dd x_0}{|x_{01}|^{2a_1}|x_{02}|^{2a_2}} = \sqrt{\pi}\, \frac{\Gamma\left( \frac{1}{2}-a_1\right)\Gamma\left( \frac{1}{2}-a_2\right)\Gamma\left(a_1+a_2-\frac{1}{2}\right)}{\Gamma(a_1)\Gamma(a_2)\Gamma(1-a_1-a_2)}\frac{1}{|x_{12}|^{2(a_1+a_2)-1}}\, .
\end{equation}
In this subsection we discuss the quantum deformation of this equation.

As in the previous subsection, we can compute the two-point integral through direct application of the known formula \cite{Askey:1981}
\begin{multline}\label{Askey id}
	\int_{-\infty}^{+\infty} \frac{(q^{a_1}\sfrac{x_0}{x_1},q^{a_2}\sfrac{x_0}{x_2};q)_{\infty}}{(q^{-a_1}\sfrac{x_0}{x_1},q^{-a_2}\sfrac{x_0}{x_2};q)_{\infty}} \dd_q x_0\\
	= \frac{2(1-q)\Gamma_q(2a_1+2a_2-1)\, (q^2;q^2)^2_{\infty}\, \theta_q(-q^{1+a_1+a_2}x_1x_2)\, (q^{a_1+a_2}\sfrac{x_1}{x_2},q^{a_1+a_2}\sfrac{x_2}{x_1};q)_{\infty}}{\Gamma_q(2a_1)\, \Gamma_q(2a_2)\, \theta_{q^2}(q^{2+2a_1}x^2_1)\, \theta_{q^2}(q^{2+2a_2}x^2_2)}\, .
\end{multline}
Using the q-propagator, this identity reads
\begin{equation}\label{qchain}
	\int_{-\infty}^{+\infty} \!\!\! f_{a_1}(x_0,x_1) f_{a_2}(x_0,x_2)\, \dd_{q^2} x_0 = \alpha(x_1,x_2)\, f_{a_1+a_2 - 1/2}(x_1,x_2)\, ,
\end{equation}
where
\begin{equation}\label{h final}
	\alpha(x_1,x_2) = 2(1-q^2)\frac{(q^4;q^4)^2_{\infty}\, \Gamma_{q^2}(2a_1+2a_2-1)\, \theta_{q^2}(-q^{2a_1+2a_2}x_1x_2)\, \theta_{q^2}(q^{2a_1+2a_2}\sfrac{x_2}{x_1})}{|x_1|^{2a_1}\, |x_2|^{1-2a_1}\, \Gamma_{q^2}(2a_1)\, \Gamma_{q^2}(2a_2)\, \theta_{q^4}(q^{2+4a_1}x^2_1)\, \theta_{q^4}(q^{2+4a_2}x^2_2)}\, .
\end{equation}
In order to prepare for more complicated integrals for which no exact results are known, in the following we also present  how to compute the two-point integral using its symmetries. In \Appref{app:partialtwopoint}, we also explain how to recover another known q-integral formula using its symmetries.

\paragraph{Two-Point Integral from Bootstrap.}

We are interested in the integral
\begin{equation}\label{I2}
	I_2(x_1,x_2) = \int_{-\infty}^{+\infty} \!\!\! f_{a_1}(x_0,x_1) f_{a_2}(x_0,x_2)\, \dd_{q^2} x_0\, .
\end{equation}
Using the properties of q-integration and the propagator, we immediately deduce
\begin{equation}
	q^{2\gen{D}} I_2 = q^{2(a_1+a_2-1)} I_2\, , \qquad \qgen{P} I_2 = \qgen{p} I_2 = 0\, ,
\end{equation}
when $(\Delta_1, \Delta_2) = (a_1,a_2)$ and the evaluation parameters are $(s_1,s_2)=(a_2,-a_1)/2$. This is equivalent to
\begin{equation}\label{eqs for I2}
	I_2(q^2x_1,q^2x_2) = q^{-4a} I_2(x_1,x_2)\, , \qquad I_2(q^2x_1,x_2) = \frac{q^{1-2a} x_1 - x_2}{q^{1+2a} x_1 - x_2}I_2(x_1,x_2)\, ,
\end{equation}
where $a=a_1+a_2 - 1/2$. These equations are the same as for a propagator of weight $a$ so they imply
\begin{equation}\label{I2=hf}
	I_2(x_1,x_2) = \alpha(x_1,x_2)\, f_{a_1+a_2 - 1/2}(x_1,x_2)\, ,
\end{equation}
for some function $\alpha$ such that
\begin{equation}
	\alpha(q^2 x_1, x_2) = \alpha(x_1, q^2 x_2) = \alpha(x_1, x_2)\, .
\end{equation}
In order to determine this function, we send 
$x_2\to\infty$ along a q-orbit, namely we consider
\begin{equation}
	I_2(x_1,q^{-2N} x_2) = \alpha(x_1,x_2)\, f_{a_1+a_2 - 1/2}(x_1,q^{-2N}x_2) \sim \frac{q^{2N(2a_1+2a_2-1)}}{|x_2|^{2a_1+2a_2-1}} \alpha(x_1,x_2)\, ,
\end{equation}
as $N\to+\infty$. In this limit, the integral representation behaves as
\begin{align}
	I_2(x_1,q^{-2N} x_2) &= q^{2N(2a_2-1)} \int_{-\infty}^{+\infty} \!\!\! f_{a_1}(q^{-2N}x_0,x_1) f_{a_2}(x_0,x_2)\, \dd_{q^2} x_0\\
	&\sim \frac{q^{2N(2a_1+2a_2-1)}}{|x_1|^{2a_1}} \int_{-\infty}^{+\infty} \!\! \frac{\theta_{q^2}(q^{1+2a_1} x_0/x_1)}{\theta_{q^2}(q^{1-2a_1} x_0/x_1)} f_{a_2}(x_0,x_2)\, \dd_{q^2} x_0\, .
\end{align}
Combining the previous equations, we obtain
\begin{equation}
	\alpha(x_1,x_2) = \frac{|x_2|^{2a_1+2a_2-1}}{|x_1|^{2a_1}} \int_{-\infty}^{+\infty} \!\! \frac{\theta_{q^2}(q^{1+2a_1} x_0/x_1)}{\theta_{q^2}(q^{1-2a_1} x_0/x_1)} f_{a_2}(x_0,x_2)\, \dd_{q^2} x_0\, .
\end{equation}
The $q^2$-integral over the real line is a sum of two integrals of the form \eqref{Ramanujan id}, hence we obtain
\begin{equation}
	\alpha(x_1,x_2) = \frac{\Gamma_{q^2}(1-2a_1)\, \Gamma_{q^2}(2a_1+2a_2-1)}{|x_1|^{2a_1}\, |x_2|^{1-2a_1}\, \Gamma_{q^2}(2a_2)} \sum_{\sigma = \pm 1} \frac{\theta_{q^2}(\sigma q^{1+2a_1}/x_1)\, \theta_{q^2}(\sigma q^{4a_1+2a_2-1}x_2)}{\theta_{q^2}(\sigma q^{1-2a_1}/x_1)\, \theta_{q^2}(\sigma q^{1+2a_2}x_2)}\, .
\end{equation}
The sum can be simplified using Riemann's addition formula, which in our case reads\footnote{The general formula is
\begin{equation}
	\theta_p(xy)\theta_p(x/y)\theta_p(uv)\theta_p(u/v)-\sfrac{u}{y}\theta_p(xu)\theta_p(x/u)\theta_p(yv)\theta_p(y/v)\\
	= \theta_p(xv)\theta_p(x/v)\theta_p(uy)\theta_p(u/y)\, ,
\end{equation}
and we apply it to $p=q^2$, $y=-u=q^{1-a_1-a_2}/\sqrt{x_1 x_2}$, $x=q^{3a_1+a_2}\sqrt{x_2/x_1}$, and $v=q^{a_1-a_2}\sqrt{x_1/x_2}$.}
\begin{multline}
	\sum_{\sigma = \pm 1} \theta_{q^2}(\sigma q^{1+2a_1}/x_1)\, \theta_{q^2}(\sigma q^{4a_1+2a_2-1}x_2)\, \theta_{q^2}(-\sigma q^{1-2a_1}/x_1)\, \theta_{q^2}(-\sigma q^{1+2a_2}x_2)\\
	= \theta_{q^2}(-1)\, \theta_{q^2}(q^{4a_1})\, \theta_{q^2}(-q^{2a_1+2a_2}x_1x_2)\, \theta_{q^2}(q^{2a_1+2a_2}x_2/x_1)\, .
\end{multline}
If we also use the relation
\begin{equation}
	\theta_{q^2}(x) \theta_{q^2}(-x) = \theta_{q^4}(x^2)\, ,
\end{equation}
then we arrive at
\begin{equation}
	\alpha(x_1,x_2) = \frac{\Gamma_{q^2}(2a_1+2a_2-1)\, \theta_{q^2}(-1)\,\theta_{q^2}(q^{4a_1})\, \theta_{q^2}(-q^{2a_1+2a_2}x_1x_2)\, \theta_{q^2}(q^{2a_1+2a_2}\sfrac{x_2}{x_1})}{|x_1|^{2a_1}\, |x_2|^{1-2a_1}\, \Gamma^{-1}_{q^2}(1-2a_1)\, \Gamma_{q^2}(2a_2)\, \theta_{q^4}(q^{2+4a_1}x^2_1)\, \theta_{q^4}(q^{2+4a_2}x^2_2)}\, .
\end{equation}
Finally, it is easy to check that the $q$-Gamma function satisfies
\begin{equation}
	\Gamma_{q^2}(1-2a) = (1-q^2)\frac{(q^2;q^2)^2_{\infty}}{\Gamma_{q^2}(2a)\, \theta_{q^2}(q^{4a})}\, ,
\end{equation}
and that $\theta_{q^2}(-1) = 2(-q^2;q^2)^2_{\infty}\,$, so that \eqref{h final} holds.

\subsection{Three-Point Integral}
\label{sec:threepointint}

Next we would like to understand the one-loop three-point integral 
\begin{equation}
    I_3=\int_{-\infty}^{+\infty} \prod_{i=1}^3 f_{a_i}(x_0,x_i)\, \dd_{q^2} x_0 = \includegraphicsbox{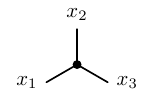}.
\end{equation}

\paragraph{Symmetries.}

The integral $I_3$ has the following symmetries that we will employ to bootstrap the result:
\begin{equation}
	q^{\qgen{2D}} I_3 = q^{2(\sum_i a_i-1)} I_3\, ,\qquad \qgen{P}I_3=\qgen{p}I_3=\levoq{P}_{ij}I_3=0\, ,
\end{equation}
where $\Delta_i = a_i$ and the evaluation parameters take the form
\begin{equation}
	s_i = \frac{1}{2} \sum_j \operatorname{sign}(j-i) a_j\, .
\end{equation}
To prove invariance under the action of $\qgen{P}$ and $\qgen{p}$, it suffices to integrate the relations \eqref{P multi prop} and \eqref{p multi prop} (when $n=3$) over $x_0$. Covariance under dilatation follows from the covariance of the propagators and the integration measure, while the two-point symmetries $\qgen{\levo{P}}_{ij}$ annihilate the integrand itself. Of course we also have the full $\levoq{P}$ symmetry:
\begin{equation}
	\levoq{P}I_3=\frac{\qgen{p}-\qgen{P}}{q-q^{-1}}I_3=0\, .
\end{equation}

\paragraph{Solution Basis.}

To be explicit, the q-translation symmetries $\qgen{P}I_3=\qgen{p}I_3=0$ read
\begin{equation}
	(q^{-a_1-a_2-a_3}D_{q^{-2}}\otimes q^{2\qgen{D}}\otimes q^{2\qgen{D}} + q^{a_1-a_2-a_3} \idop\otimes D_{q^{-2}}\otimes q^{2\qgen{D}} + q^{a_1+a_2-a_3} \idop\otimes \idop\otimes D_{q^{-2}})I_3 = 0,
\end{equation}
and 
\begin{equation}
    (q^{-a_1+a_2+a_3}D_{q^{-2}}\otimes \idop\otimes \idop +q^{-a_1-a_2+a_3}q^{2\qgen{D}}\otimes D_{q^{-2}}\otimes \idop + q^{-a_1-a_2-a_3}q^{2\qgen{D}}\otimes q^{2\qgen{D}}\otimes D_{q^{-2}})I_3 = 0\, .
\end{equation}
Applying these equations to the ansatz
\begin{equation}
    I_3=x_1^{-2a_1}x_2^{1-2a_2-2a_3}f_3(r_{21},r_{32})\, ,
\end{equation}
we get respectively
\begin{multline}
	(q^{2a_1}r_{21}r_{32}-q^{2-2a_3})f_3(r_{21},r_{32}) + (q^{2a_2}-q^{-2a_1}r_{21}) r_{32} f_3(\sfrac{r_{21}}{q^2},r_{32}) \\
    + q^{2(1-2a_3)} (q^{2a_3}-q^{-2a_2}r_{32}) f_3(r_{21},\sfrac{r_{32}}{q^2}) = 0
\end{multline}
and
\begin{multline}
	(q^{2-2a_1}r_{21}r_{32}-q^{2a_3})f_3(r_{21},r_{32}) + q^2 (q^{-2a_2}-q^{2a_1}r_{21})r_{32} f_3(q^2r_{21},r_{32}) \\
    + q^{4a_3}(q^{-2a_3}-q^{2a_2}r_{32}) f_3(r_{21},q^2r_{32}) = 0\, .
\end{multline}
We then look for solutions of the form
\begin{equation}
    f_3(r_{21},r_{32}) = r_{21}^{\rho_1}r_{32}^{\rho_2}\sum_{m,n=0}^{\infty}d_{m,n}r_{21}^mr_{32}^n\, .
\end{equation}
We find two possible values of the indicials $\rho = (\rho_1, \rho_2)$ that are given by
\begin{equation}
    \rho^{(1)} = (0,0)\, ,\qquad \rho^{(2)} = (-1+2a_2+2a_3,0)\, .
\end{equation}
The first solution reads
\begin{equation}
    F_3^{(1)}(x_1,x_2,x_3)=x_1^{-2a_1}x_2^{1-2a_2-2a_3} \sum_{m,n=0}^{\infty}d_{m,n}'\frac{\left(q^{2(1-a_1-a_2)}r_{21}\right)^m\left(q^{2(1-a_2-a_3)}r_{32}\right)^n}{(q^2;q^2)_m(q^2;q^2)_n}
\end{equation}
with
\begin{equation}
    d'_{m,n}=\frac{(q^{2(1-2a_3-n)};q^2)_m(q^{4a_1};q^2)_m(q^{2(2a_2+2a_3-1)};q^2)_n}{(q^{2(2-2a_2-2a_3-n)};q^2)_m}.
\end{equation}
Using the  identity
\begin{equation}
    \frac{(q^{2(1-2a_3-n)};q^2)_m(q^{2(2a_2+2a_3-1)};q^2)_n}{(q^{2(2-2a_2-2a_3-n)};q^2)_m}=q^{2(2a_2-1)n}\frac{(q^{2(1-2a_3)};q^2)_{m-n}(q^{4a_3};q^2)_n}{(q^{2(2-2a_2-2a_3)};q^2)_{m-n}} ,
\end{equation}
we can rewrite $F_3^{(1)}$ as
\begin{equation}{\label{eq:F3(1)}}
    F_3^{(1)}(x_1,x_2,x_3) = x_1^{-2a_1} x_2^{1-2a_2-2a_3} \Phi_{G_2}\left[\genfrac{}{}{0pt}{1}{q^{4a_1},q^{4a_3}}{q^{2(2a_2+2a_3-1)},q^{2(1-2a_3)}} ;q^2;-q^{2(1-a_1-a_2)}r_{21},-q^{2(a_2-a_3)}r_{32}\right],
\end{equation}
where $\Phi_{G_2}$ is the q-deformed Horn function defined in \eqref{qG2}.

The second solution reads
\begin{equation}{\label{eq:F3(2)}}
    F_3^{(2)}(x_1,x_2,x_3)= x_1^{1-2\sum_i a_i} \Phi_1\left[\genfrac{}{}{0pt}{1}{q^{2(2\sum_i a_i-1)},q^{4a_2},q^{4a_3}}{q^{4a_2+4a_3}};q^2;q^{2(1-a_1-a_2)}r_{21},q^{2(1-a_1-a_3)}r_{31}\right]
\end{equation}
with $\Phi_1$ denoting the q-deformation of the Appell $F_1$ hypergeometric function given in \eqref{eq:Phi1 function}. 

Hence we can write
\begin{equation}
    I_3=c_1F_3^{(1)}+c_2F_3^{(2)},
\end{equation}
where $c_1$ and $c_2$ are functions that are $q^2$-periodic in each of the $x_i$.

\paragraph{Final Result.}

Let us now fix the two remaining free functions $c_1$ and $c_2$ by taking limits along $q^2$-orbits. When $|x_1|\to +\infty$ and $\Re(a_2+a_3)>1/2$, we have $F_3^{(2)}/F_3^{(1)}\to 0$ so that, by taking the limit along an orbit, we can extract $c_1$, namely
\begin{equation}
	c_1(x_1,x_2,x_3) = \lim_{N\to\infty}\frac{I_3(q^{-2N}x_1,x_2,x_3)}{F_3^{(1)}(q^{-2N}x_1,x_2,x_3)}\, .
\end{equation}
Only the $m=0$ terms of $F_3^{(1)}$ survive in that limit, and the series reduces to ${}_1\phi_0$, which is the q-propagator \eqref{explicit prop}; we have
\begin{equation}
    F_3^{(1)}(q^{-2N}x_1,x_2,x_3) \sim q^{4a_1 N} x_1^{-2a_1} f_{a_2+a_3-\frac{1}{2}}(x_3,x_2)\, .
\end{equation}
From the integral representation, it is clear that
\begin{equation}
	I_3(q^{-2N}x_1,x_2,x_3) \sim q^{4a_1 N} x_1^{-2a_1} I_2(x_2,x_3)\, .
\end{equation}
Using the two-point integral $I_2$ computed previously, see \eqref{qchain} and \eqref{h final}, we thus get
\begin{equation}\label{eq:c1_Generic_OneLoopThreePoint}
	c_1(x_1,x_2,x_3) = \alpha(x_3,x_2)\, .
\end{equation}

Assuming now that $\Re(a_2+a_3)<1/2$, the same limit is dominated by $F_3^{(2)}$ instead and we find
\begin{equation}
	c_2(x_1,x_2,x_3) = \lim_{N\to\infty}\frac{I_3(q^{-2N}x_1,x_2,x_3)}{(q^{-2N}x_1)^{1-2a_1-2a_2-2a_3}}.
\end{equation}
After rescaling $x_0\to q^{-2N} x_0$, the second and third propagators in the integrand of $I_3$ can be replaced by their asymptotic behaviour \eqref{asymptotic qprop}, so we get
\begin{equation}
	c_2(x_1,x_2,x_3) = \frac{x_1^{2(a_1+a_2+a_3)-1}}{x_2^{2a_2} x_3^{2a_3}} \int_{-\infty}^{+\infty} \frac{\theta_{q^2}(q^{1+2a_2}\sfrac{x_0}{x_2}) \theta_{q^2}(q^{1+2a_3}\sfrac{x_0}{x_3})}{\theta_{q^2}(q^{1-2a_2}\sfrac{x_0}{x_2}) \theta_{q^2}(q^{1-2a_3}\sfrac{x_0}{x_3})} f_{a_1}(x_0,x_1)\, \dd_{q^2} x_0\, .
\end{equation}
We then use Ramanujan's summation formula \eqref{Ramanujan id} to arrive at
\begin{multline}\label{eq:c2_Generic_OneLoopThreePoint}
	c_2(x_1,x_2,x_3) = \frac{\Gamma_{q^2}(1-2(a_2+a_3)) \, \Gamma_{q^2}(2(a_1+a_2+a_3)-1)}{x_1^{1-2(a_2+a_3)} x_2^{2a_2} x_3^{2a_3} \, \Gamma_{q^2}(2a_1)}\\
	\times \sum_{\sigma = \pm 1} \frac{\theta_{q^2}\big(\frac{\sigma}{x_2}q^{1+2a_2}\big)\, \theta_{q^2}\big(\frac{\sigma}{x_3}q^{1+2a_3}\big)\, \theta_{q^2}\big(\frac{\sigma}{x_1}q^{3-2(a_1+2a_2+2a_3)}\big)}
    {\theta_{q^2}\big(\frac{\sigma}{x_2}q^{1-2a_2}\big)\, \theta_{q^2}\big(\frac{\sigma}{x_3}q^{1-2a_3}\big)\, \theta_{q^2}\big(\frac{\sigma}{x_1}q^{1-2a_1}\big)}\, .
\end{multline}

\paragraph{Conformal Symmetry and Star-Triangle Identity?}

In the undeformed case, conformal symmetry of the three-point integral implies the well-known star-triangle relation (up to the scalar prefactor):
\begin{align}\label{star-triangle}
\includegraphicsbox{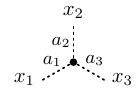}&=\int  \frac{\dd x_0}{x_{10}^{2a_1}x_{20}^{2a_2}x_{30}^{2a_3}} 
\nonumber\\
&= \sqrt{\pi}\,\frac{\Gamma(\tilde a_1)\Gamma(\tilde a_2)\Gamma(\tilde a_3)}{\Gamma(a_1)\Gamma(a_2)\Gamma(a_3)} \frac{1}{x_{12}^{2\tilde a_3}x_{23}^{2\tilde a_1}x_{31}^{2\tilde a_2}}\propto
\includegraphicsbox{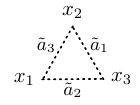}
,
\end{align}
which holds when $a_1+a_2+a_3=1$ for invariance under the full conformal algebra and where $\tilde a_j=1/2-a_j$. 
We note that in the q-deformed case, this condition on the propagator powers is not sufficient to imply invariance under the q-deformed special conformal generator $\qgen{K}$. Consider the first of the above solutions $F_3^{(1)}$ for $a_1+a_2+a_3=1$. We can use
\begin{equation}\label{prop qPoc}
    \frac{(a; q^2)_{m-n}}{(b; q^2)_{m-n}} = \frac{(a; q^2)_m (q^{2(1-m)}/b; q^2)_n}{(b; q^2)_m (q^{2(1-m)}/a; q^2)_n} \left( \frac{b}{a} \right)^n\,,
\end{equation}
for $a=q^{2-4a_3}$ and $b=q^{4a_1}$ to write
\begin{multline}
	F_3^{(1)}(x_1,x_2,x_3)= \frac{x_2^{2a_1-1}}{x_1^{2a_1}} \sum_{m=0}^{\infty}\frac{(q^{2(1-2a_3)};q^2)_m}{(q^2;q^2)_m}(q^{2a_3}r_{21})^m {}_2\phi_1\big[\genfrac{}{}{0pt}{1}{q^{2(1-m-2a_1)},q^{4a_3}}{q^{2(2a_3-m)}};q^2;q^{2a_1}r_{32}\big]\\
	= \frac{x_2^{2a_1-1} (q^{2(1-a_1)}r_{32};q^2)_{\infty}}{x_1^{2a_1} (q^{2a_1}r_{32};q^2)_{\infty}} \sum_{m=0}^{\infty}\frac{(q^{2(1-2a_3)};q^2)_m}{(q^2;q^2)_m}(q^{2a_3}r_{21})^m{}_2\phi_1\big[\genfrac{}{}{0pt}{1}{q^{2(1-2a_2)},q^{-2m}}{q^{2(2a_3-m)}};q^2;q^{2(1-a_1)}r_{32}\big]\, ,
\end{multline}
where we employed the relation
\begin{equation}
	{}_2\phi_1\big[\genfrac{}{}{0pt}{1}{\alpha,\beta}{\gamma};q;z\big] = \frac{(\alpha\beta z/\gamma;q)_{\infty}}{(z;q)_{\infty}}{}_2\phi_1\big[\genfrac{}{}{0pt}{1}{\gamma/\alpha,\gamma/\beta}{\gamma};q;\alpha\beta z/\gamma\big]\,.
\end{equation}
Using again the property \eqref{prop qPoc} but for $a=q^{2-4a_3}$ and $b=q^2$, we arrive at
\begin{multline}
    F_3^{(1)}(x_1,x_2,x_3) = \frac{x_2^{2a_1-1} (q^{2(1-a_1)}r_{32};q^2)_{\infty}}{x_1^{2a_1} (q^{2a_1}r_{32};q^2)_{\infty}}\sum_{m,n=0}^{+\infty} \frac{(q^{2(1-2a_3)};q^2)_{m-n}}{(q^2;q^2)_{m-n}} (q^{2a_3}r_{21})^{m-n}\\
    \times\frac{(q^{2(1-2a_2)};q^2)_{n}}{(q^2;q^2)_{n}}(q^{2a_2}r_{31})^n\, .
\end{multline}
Note that the coefficients vanish unless $m\geqslant n$, so the sums over $k=m-n$ and $n$ factorise. They can be computed using the q-binomial theorem \eqref{qbinom}. Thus, one finds
\begin{equation}{\label{eq:Triangle}}
	F_3^{(1)}(x_1,x_2,x_3) = f_{\tilde{a}_1}(x_3,x_2) f_{\tilde{a}_2}(x_3,x_1) f_{\tilde{a}_3}(x_2,x_1)\, .
\end{equation}
This is exactly the q-analogue of the product of propagators on the right-hand side of \eqref{star-triangle}. However, neither the second solution $F_3^{(2)}$ nor its coefficient $c_2$ vanish, i.e.\ a priori we do not have a full-fledged star-triangle relation; this is consistent with the absence of the q-deformed special conformal symmetry~$\qgen{K}$. In \Secref{sec:StarTriangle} we will improve this point by going to external kinematics on a $q^2$-lattice, which will lead us to a proper version of a q-deformed star-triangle identity.


\subsection{Generic Star Integrals}
\label{sec:GenericStars}

In this section we consider the generalisation of the above three-point integral to a generic number of points $n$. In particular, we derive the system of q-difference equations following from the integrals' symmetries as well as its solutions given in terms of q-hypergeometric functions. 
Note that these integrals were evaluated by other means in the mathematics literature, leading however to different representations \cite{Mimachi_1989}.

\paragraph{Symmetries.}

The integral $I_n$ has the following symmetries that we will employ to bootstrap the result:
\begin{equation}
	q^{\qgen{2D}} I_n = q^{2(\sum_i a_i-1)} I_n\, ,\quad \qgen{P}I_n=\qgen{p}I_n=\levoq{P}_{ij}I_n=0\, ,
\end{equation}
where $\Delta_i = a_i$ and the evaluation parameters are
\begin{equation}
	s_i = \frac{1}{2} \sum_j \operatorname{sign}(j-i) a_j\, .
\end{equation}
To prove invariance under the action of $\qgen{P}$ and $\qgen{p}$, it suffices to integrate the relations \eqref{P multi prop} and \eqref{p multi prop} over $x_0$. Covariance under dilatation follows from the covariance of the propagators and the integration measure, while the two-point symmetries annihilate the integrand itself.

We now show that dilatation covariance and the two-point symmetries are equivalent to a q-Lauricella system. We first write the integral as
\begin{equation}
    I_n
    = x_1^{1-2a_1} \prod_{i=2}^{n} x_i^{-2a_i} f_n(r_{12},\dots,r_{1n})\, ,\qquad r_{jk}=\frac{x_j}{x_k}\, .
\end{equation}
Then, we introduce the shift operator $T_i$ on $r_{1i}$, i.e.\
\begin{equation}
	T_i f(r_{1i})=f(q^2r_{1i})\, ,
\end{equation}
and define $T=T_2T_3\dots T_n$ such that the equations $\levoq{P}_{ij}I_n = 0$ read
\begin{equation}
    [(1 - T_{j})(1 - q^{2-4a_1}T) - R_j(1 - q^{4a_j} T_{j})(1 - q^2 T)]f_n = 0\, ,\quad \text{for } i=1<j\leqslant n\, ,
\end{equation}
and
\begin{equation}
    [R_i(1 - T_{j})(1 - q^{4a_i} T_{i}) - R_j(1 - T_{i})(1 - q^{4a_j} T_{j})]f_n = 0,\quad \text{for }2\leqslant i<j\leqslant n\, ,
\end{equation}
where $R_i=q^{2-2a_1-2a_i}r_{1i}$. These q-difference equations form an $(n-1)$-variable q-Lauricella D system \cite{2024arXiv240214358N}.

\paragraph{Classical Limit.}

In the $q\rightarrow 1$ limit, we have
\begin{equation}
	T_i-1 \sim 2(\ln q)\, \theta_i\, , \qquad \theta_i = r_{1i} \frac{\p}{\p r_{1i}}\, .
\end{equation}
Hence, the 
q-Lauricella D system becomes
\begin{align}
    [\theta_j(\theta+1-2a_1)-r_{1j}\,(\theta_j+2a_j)(\theta+1)]f_n &= 0\, , \quad\text{for }2\leqslant j\leqslant n\, ,\\
	[r_{1i}\, \theta_j(\theta_i+2a_i) - r_{1j}\, \theta_i(\theta_j+2a_j)]f_n &= 0\, , \quad\text{for }2\leqslant i< j\leqslant n\, ,
\end{align}
where $\theta = \sum_{j\geqslant 2} \theta_j$. This is exactly the classical Lauricella D system \cite{mimachi2012irreducibility},
which was identified to underly the building blocks of undeformed one-loop star integrals in two dimensions \cite{Duhr:2023bku}.


\paragraph{Solution Basis.}

For the bootstrap, we will work in the region $x_1>x_2>\dots>x_n>0$ and use the following ansatz:
\begin{equation}
    I_n=x_1^{1-2\sum_{i=1}^n a_i}f_n(r_{21},r_{32},\dots,r_{n,n-1})\, ,
\end{equation}
with
\begin{equation}
    f_n(r_{21},r_{32},\dots,r_{n,n-1})
    =\prod_{j=1}^{n-1}r_{j+1,j}^{\rho_j}
    \sum_{m_1,\dots,m_{n-1}\geqslant 0}d_{m_1,\dots,m_{n-1}}
    \prod_{j=1}^{n-1}r_{j+1,j}^{m_j}\,.
\end{equation}
The $n-1$ symmetries $\levoq{P}_{i,i+1}$ for $1\leqslant i\leqslant n-1$ already constrain the indicials to take one of the following $n$ values:
\begin{equation}
    \rho_j^{(l)}=
    \begin{cases}
        1-2\sum_{p=j+1}^n a_p,&1\leqslant j\leqslant l-1\,,\\
        0,&l\leqslant j\leqslant n-1\,,
    \end{cases}
    \qquad l=1,2,\dots,n\, .
\end{equation}
The $n$ corresponding solutions read, with $Q=q^2$, $a_{i:j}=\sum_{p=i}^j a_p$,
\begin{equation}
    \begin{aligned}
    F_n^{(1)}={}&x_1^{1-2a_{1:n}}
    \phi_D\left[
    \begin{matrix}
    Q^{2S-1};Q^{2a_2},\ldots,Q^{2a_n}\\
    Q^{2a_{2:n}}
    \end{matrix};Y_1^{(1)},\ldots,Y_{n-1}^{(1)}\right],
    \end{aligned}
\end{equation}
\begin{equation}
    \begin{aligned}
    F_n^{(l)}=&
    \left(\prod_{j=1}^{l-1}x_j^{-2a_j}\right)x_l^{1-2a_{l:n}} P_{l}\left[
    \begin{matrix}
    Q^{2a_1},\ldots,Q^{2a_{l-1}};
    Q^{2a_{l+1}},\ldots,Q^{2a_n}\\
    Q^{1-2a_{l+1:n}},\ Q^{2-2a_{l:n}}
    \end{matrix};Y_1^{(l)},\ldots,Y_{n-1}^{(l)}\right],
    \end{aligned}
    \end{equation}
    for $l=2,\dots,n-1$, as well as
\begin{equation}
    \begin{aligned}
    F_n^{(n)}={}&
    \left(\prod_{j=1}^{n-1}x_j^{-2a_j}\right)x_n^{1-2a_n}
    \phi_D\left[
    \begin{matrix}
    Q;Q^{2a_1},\ldots,Q^{2a_{n-1}}\\
    Q^{2-2a_n}
    \end{matrix};Y_1^{(n)},\ldots,Y_{n-1}^{(n)}\right],
    \end{aligned}
\end{equation}
where
\begin{equation}
    \begin{aligned}
        Y_j^{(1)}&=Q^{1-a_1-a_{j+1}}\frac{x_{j+1}}{x_1},\\
        Y_j^{(l)}&=
        \begin{cases}
        Q^{1-a_j-a_l}\,x_l/x_j,&1\leqslant j\leqslant l-1,\\[1mm]
        Q^{a_l-a_{j+1}}\,x_{j+1}/x_l,&l\leqslant j\leqslant n-1,
        \end{cases}\\
        Y_j^{(n)}&=Q^{1-a_j-a_n}\frac{x_n}{x_j},
    \end{aligned}
\end{equation}
and 
\begin{multline}
    P_{l}\left[
    \begin{matrix}
    A_1,\ldots,A_{l-1};A_{l+1},\ldots,A_n\\
    B_1,B_2
    \end{matrix};y_1,\ldots,y_{n-1}\right]\\
    =\sum_{s_1,\ldots,s_{n-1}\geqslant 0}
    \left[\prod_{j=1}^{l-1}\frac{(A_j;Q)_{s_j}}{(Q;Q)_{s_j}}\right]
    \left[\prod_{j=l}^{n-1}\frac{(A_{j+1};Q)_{s_j}}{(Q;Q)_{s_j}}\right]
    \frac{(B_1;Q)_{L_l}}{(B_2;Q)_{L_l}}
    \prod_{j=1}^{n-1}y_j^{s_j},
\end{multline}
with $L_l=\sum_{j=1}^{l-1}s_j-\sum_{j=l}^{n-1}s_j$.
After imposing $\qgen{P}$ symmetry, the last solution $F_n^{(n)}$ is excluded; when $\sum_i a_i=1$ and the external points are put on the lattice, the integral also acquires $\qgen{K}$ symmetry, which excludes the first solution $F_n^{(1)}$. We note that the structure of the above solution  matches that for the undeformed star (or polygon) integrals as given in \cite{Ferrando:2025duw}.


\paragraph{Final Result.}
We can derive the coefficient $c_l$ for $F_n^{(l)}$ by assuming 
\begin{equation}
    \Re(a_{l+1:n})<\frac{1}{2}<\Re(a_{l:n}),
\end{equation}
and taking
\begin{equation}
    x_1,\dots,x_{l-1}\to \infty,\qquad x_l \text{ fixed},\qquad x_{l+1},\dots, x_n\to 0
\end{equation}
along the $q^2$-lattice. The result reads
\begin{equation}
    I_n=\sum_{l=1}^{n-1}c_l F_n^{(l)},
\end{equation}
with 
\begin{equation}\label{eq:n point star_coef}
    \begin{aligned}
        c_l=\frac{(1-q^2)}{x_l}\sum_{\sigma=\pm 1}
        \left[\frac{\big(Q,Q^{2a_l},\sfrac{q\sigma}{x_l}Q^{1-a_l-2a_{l+1:n}},\sfrac{x_l}{q\sigma}Q^{a_l+2a_{l+1:n}};Q\big)_{\infty}}{\big(Q^{1-2a_{l+1:n}},Q^{2a_{l:n}-1},\sfrac{q\sigma}{x_l}Q^{-a_l},\sfrac{x_l}{q\sigma}Q^{1+a_l};Q\big)_{\infty}}
        \prod_{i=l+1}^n \Big(\frac{x_l}{x_i}\Big)^{2a_i}\frac{\theta_{Q}\big(Q^{a_i}\sfrac{q\sigma}{x_i}\big)}{\theta_{Q}\big(Q^{-a_i}\sfrac{q\sigma}{x_i}\big)}\right].
    \end{aligned}
\end{equation}


\section{Two-Loop Triangle Track: H-Integral}
\label{sec:TwoLoops}

Next, consider the simplest non-trivial two-loop integral%
\footnote{Note that we do not display the Feynman graph in its H-form in order to emphasise its embedding into the family of triangle track graphs given by a line of $\ell$ three-point vertices (for the H integral $\ell=2$).}
\begin{equation}
    I_H=\int_{-\infty}^{+\infty}\dd_{q^2} X\int_{-\infty}^{+\infty}\dd_{q^2} Y \prod_{i=1}^2 f_{a_i}(X,x_i) f_b(X,Y)\prod_{j=3}^4 f_{a_j}(Y,x_j)
    =\includegraphicsbox{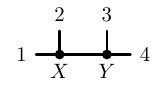}.
\end{equation}

\subsection{Symmetries}

The integral $I_H$ has the following symmetries that we will employ to bootstrap the result:
\begin{equation}
	q^{\qgen{2D}} I_H = q^{2(\sum_i a_i+2b-2)} I_H\, ,\qquad \qgen{P}I_H=\qgen{p}I_H=\levoq{P}_{12}I_H=\levoq{P}_{34}I_H=0\, ,
\end{equation}
where $\Delta_i = a_i$ and the evaluation parameters are
\begin{equation}
	s_i = \sfrac{1}{2} \sum_j \operatorname{sign}(j-i) a_j + \sfrac{1}{2}(\delta_{i,3}+\delta_{i,4})(1-2b)\, .
\end{equation}
As usual, covariance under dilatation follows from the covariance of the propagators and the integration measure, while the two-point symmetries annihilate the integrand itself. Let us prove invariance under the action of
\begin{multline}
	\qgen{P} = -q^{-a_2-a_3-a_4}\left[q^{-a_1} D_{q^{-2}}\otimes q^{2\qgen{D}} + q^{a_1} \idop\otimes D_{q^{-2}}\right]\otimes q^{2\qgen{D}}\otimes q^{2\qgen{D}}\\
	- q^{a_1+a_2-a_4+2b-1}\idop\otimes \idop\otimes \left[q^{-a_3} D_{q^{-2}}\otimes q^{2\qgen{D}} + q^{a_3} \idop\otimes D_{q^{-2}}\right]\, .
\end{multline}
We begin by  applying relation \eqref{P multi prop} twice---once for the first two terms in $\qgen{P}$ and once for the last two terms---to get
\begin{multline}\label{proof PH=0}
	\qgen{P}I_H = q^{\sum_i a_i+2b}\int_{-\infty}^{+\infty}\!\!\!\!\dd_{q^2} X \int_{-\infty}^{+\infty}\!\!\!\!\dd_{q^2} Y \bigg[ q^{1-2b}\bigg(D_{q^2,X}\prod_{i=1}^2 f_{a_i}(X,x_i)\bigg) f_b(X,Y)\prod_{j=3}^4 f_{a_j}(q^2Y,x_j)\\
	+ \prod_{i=1}^2 f_{a_i}(X,x_i) f_b(X,Y) \bigg(D_{q^2,Y}\prod_{j=3}^4 f_{a_j}(Y,x_j)\bigg) \bigg]\, .
\end{multline}
We now want to rewrite the integrand as a sum of $q$-derivatives with respect to $X$ and $Y$. We first notice that for an arbitrary function $F$, one has
\begin{align}\label{IbP}
	[D_{q^2,X}F(X)] f_b(X,Y) &= [D_{q^2,X}F(X) f_b(X,Y)] - F(q^2X) [D_{q^2,X}f_b(X,Y)] \nonumber\\
	&= [D_{q^2,X} F(X) f_b(X,Y)] + q^{2b+1} F(q^2X) [D_{q^2,Y}f_b(q^2 X,Y)]\, ,
\end{align}
where in the second line we use the properties of the q-propagator. Introducing a second arbitrary function $G$, we thus obtain
\begin{align}
	q^{1-2b} &[D_{q^2,X}F(X)] f_b(X,Y) G(q^2Y) + F(X) f_b(X,Y) [D_{q^2,Y}G(Y)]\nonumber\\
	&= q^{1-2b} [D_{q^2,X} F(X) f_b(X,Y)]G(q^2Y) + (q^2-1)[D_{q^2,X} X F(X) [D_{q^2,Y}f_b(X,Y)]] G(q^2 Y)\nonumber\\
	&\qquad\qquad\qquad\qquad\qquad\qquad\qquad\qquad\quad+ F(X) [D_{q^2,Y}f_b(X,Y) G(Y)]\, .
\end{align}
Such a representation makes it obvious that the integral of this expression with respect to both $X$ and $Y$ vanishes. Here we apply it to $F= f_{a_1} f_{a_2}$ and $G= f_{a_3} f_{a_4}$ in \eqref{proof PH=0} to arrive at $\qgen{P}I_H =0$. One can prove that $\qgen{p}I_H =0$ in a similar manner.


\subsection{Solution}

We work in the kinematic region $x_1>x_2>x_3>x_4>0$ and define the ratios
\begin{equation}
	r_1=\frac{x_2}{x_1}\, , \qquad r_2=\frac{x_3}{x_2}\, , \qquad r_3=\frac{x_4}{x_3}\, .
\end{equation}
We start with the following ansatz:
\begin{equation}
    I_H=x_1^{-2a_1}x_2^{2-2b-2a_{2:4}}f_H(r_1,r_2,r_3)\, .
\end{equation}
Introducing the shift operators $T_if(r_i) = f(q^2 r_i)$, the two-point symmetries $\levoq{P}_{12} I_H = 0$ and $\levoq{P}_{34} I_H = 0$ imply respectively
\begin{multline}
	\big[q^{2a_1} - q^{2a_2} r_1 + q^{2a_1}(q^{2(a_1+a_2)}r_1 - 1)T_1\! + q^{4A}(q^{-2a_1} - q^{-2a_2}r_1) T_2\\
	+ q^{4A-2a_1}(q^{-2(a_1+a_2)} r_1 - 1) T_1^{-1} T_2\big]\! f_H = 0\, ,
\end{multline}
and
\begin{equation}
	\left[q^{2a_3} - q^{2a_4} r_3 + (q^{-2a_3} - q^{-2a_4} r_3)T_2^{-1}\! + (q^{-2a_4} r_3 - q^{2a_3})T_3^{-1}\! + (q^{2a_4} r_3 - q^{-2a_3}) T_2^{-1} T_3\right]\! f_H = 0\, ,
\end{equation}
with $A=\sum_i a_i + b -1$. The q-translation symmetry $\qgen{p} I_H = 0$ reads
\begin{multline}\label{qtranslation H}
	\big[q r_1 r_2 r_3 - q^{2(a_1+a_4+b-1)} + q^{1+2a_1} r_2 r_3 (q^{-2a_2} - q^{2a_1}r_1)T_1\! + q^{4A-2(a_1+a_2)} r_3 (q^{2(1-a_2-a_3-b)} - qr_2) T_2\\
	+ q^{2(a_1+a_4+b-1)}(1-q^{2(a_3+a_4)} r_3) T_3\big]\! f_H = 0\, .
\end{multline}
As usual, we look for series solutions to these q-difference equations, namely
\begin{equation}
	f_H(r_1,r_2,r_3) = r_1^{\rho_1}r_2^{\rho_2}r_3^{\rho_3} \sum_{m,n,p\geqslant 0} d_{m,n,p}\, r_1^m r_2^n r_3^p\, ,
\end{equation}
with $c_{0,0,0}=1$. Evaluating \eqref{qtranslation H} at the origin, we find that necessarily $\rho_3 = 0$. Then, the two-point symmetries give, for $m\geqslant 1$,
\begin{equation}
	\frac{d_{m,n,p}}{d_{m-1,n,p}} = q^{2-2a_1-2a_2} \frac{(1-q^{2(1-2b-2a_3-2a_4+\rho_1-\rho_2+m-n)})(1-q^{2(\rho_1+2a_1+m-1)})}{(1-q^{2(2a_1-2A+\rho_1-\rho_2+m-n)})(1-q^{2(\rho_1+m)})}\, ,
\end{equation}
and, for $p\geqslant 1$,
\begin{equation}
    \frac{d_{m,n,p}}{d_{m,n,p-1}} = q^{2-2a_3-2a_4}\frac{(1-q^{2(2a_4+p-1)})(1-q^{2(-\rho_2+p-n-1)})}{(1-q^{2p})(1-q^{2(-\rho_2-2a_3+p-n)})}\, .
\end{equation}
Equation \eqref{qtranslation H} is more complicated: it yields
\begin{multline}
	q^{-2a_3} (q^{2p}-1) d_{m,n,p} +q(q^{2(a_1-A+\rho_1+m)}-q^{2(A-a_1+\rho_2+n-1)}) d_{m,n-1,p-1}\\
	 + q^{2a_4} (q^{2(\rho_2+n)}-q^{2(p-1)}) d_{m,n,p-1}+ q^{1+2(a_2-A)} (1-q^{2(2a_1+\rho_1+m-1)}) d_{m-1,n-1,p-1}=0\, .
\end{multline}
Solving first for the indicials, we obtain the following four possibilities:
\begin{align}
	\rho^{(1)} &= (0,0,0)\, ,\\
	\rho^{(2)} &= (0,1-2a_3-2a_4,0)\, ,\\
	\rho^{(3)} &= (2A-2a_1,0,0)\, ,\\
	\rho^{(4)} &= (2a_2+2b-1,1-2a_3-2a_4,0)\, .
\end{align}
When $\rho_2=0$, the coefficients vanish unless $n\geqslant p$, so we introduce $k=n-p$. And in the last two cases, the coefficients vanish unless $m\geqslant n$, so we introduce $j=m-n$. Eventually, we arrive at
\begin{multline}
	F_H^{(1)} = x_1^{-2a_1}x_2^{2-2b-2a_{2:4}}\sum_{m,k,p=0}^{+\infty} \frac{(q^{2(2-2b-2a_3-2a_4-p-k)};q^2)_m (q^{4a_1};q^2)_m (q^{4a_3};q^2)_k (q^{4a_4};q^2)_p}{(q^{2(1+2a_1-2A-p-k)};q^2)_m (q^2;q^2)_m (q^{2};q^2)_{k} (q^2;q^2)_p}\\
	\times \frac{(q^{4(A-a_1)};q^2)_{p+k}}{(q^{4(a_3+a_4)};q^2)_{p+k}}(q^{2(1-a_1-a_2)}r_1)^m (q^{1+2(1-a_2-a_3-b)}r_2)^k (q^{1+2(1-a_2-a_4-b)}r_2 r_3)^p\, ,
\end{multline}
\begin{multline}
	F_H^{(2)} = x_1^{-2a_1}x_2^{2-2b-2a_{2}}x_3^{1-2a_{3:4}} \!\!\!\! \sum_{m,n,p=0}^{+\infty}\!\!\! \frac{(q^{2(1-2b-n)};q^2)_m (q^{4a_1};q^2)_m (q^{2(2b+2a_2-1)};q^2)_n (q^{4a_4};q^2)_p}{(q^{2(2-2b-2a_2-n)};q^2)_m (q^2;q^2)_m (q^{2};q^2)_n (q^2;q^2)_p}\\
	\times \frac{(q^{2(1-2a_4)};q^2)_{n-p}}{(q^{4(1-a_3-a_4)};q^2)_{n-p}}(q^{2(1-a_1-a_2)}r_1)^m (q^{1+2(1-a_2-a_3-b)}r_2)^n (q^{2(a_3-a_4)}r_3)^p\, ,
\end{multline}
\begin{multline}
	F_H^{(3)} = x_1^{-2A} \!\!\!\! \sum_{j,k,p=0}^{+\infty}\!\!\! \frac{(q^{4a_2};q^2)_j (q^{4a_3};q^2)_k (q^{4a_4};q^2)_p (q^{4(a_3+a_4+b)-2};q^2)_{k+p} (q^{4A};q^2)_{j+k+p} }{(q^{4(A-a_1)+2};q^2)_{j+k+p} (q^{4(a_3+a_4)};q^2)_{k+p} (q^2;q^2)_j (q^{2};q^2)_k (q^2;q^2)_p}\\
	\times (q^{2(1-a_1-a_2)}r_1)^j (q^{1+2(1-a_1-a_3-b)} r_1 r_2)^k (q^{1+2(1-a_1-a_4-b)} r_1 r_2 r_3)^p\, ,
\end{multline}
\begin{multline}
	F_H^{(4)} = x_1^{1-2b-2a_{1:2}}x_3^{1-2a_{3:4}} \!\!\!\! \sum_{j,n,p=0}^{+\infty}\!\!\! \frac{(q^{4a_2};q^2)_j (q^{4b};q^2)_n (q^{4a_4};q^2)_p (q^{4(a_1+a_2+b)-2};q^2)_m}{(q^{4(a_2+b)};q^2)_m (q^2;q^2)_j (q^{2};q^2)_n (q^2;q^2)_p}\\
	\times \frac{(q^{2(1-2a_4)};q^2)_{n-p}}{(q^{4(1-a_3-a_4)};q^2)_{n-p}}(q^{2(1-a_1-a_2)}r_1)^j (q^{1+2(1-a_1-a_3-b)} r_1 r_2)^n (q^{2(a_3-a_4)} r_3)^p\, .
\end{multline}

We can expand the integral in the basis constructed above as
\begin{equation}
    I_H=\sum_{i=1}^4 c_i F_H^{(i)}\, ,
\end{equation}
where the coefficients $c_i$ are $q^2$-periodic functions. To simplify the expressions, we define
\begin{equation}
     B_a(z;X)=\sum_{k\in\mathbb Z}X^k\frac{(q^{2a+2k}z;q^2)_\infty}{(q^{-2a+2k}z;q^2)_\infty}=\frac{(q^2,q^{4a},q^{-2a}zX,q^{2+2a}/(zX);q^2)_\infty}{(q^{-2a}z,q^{2+2a}/z,X,q^{4a}/X;q^2)_\infty}\, .
\end{equation}

\paragraph{The Coefficient $c_1$.}
We work in the parameter region with $(a_3+a_4)<1/2$ and $(a_2+a_3+a_4+b)>1$ to obtain
\begin{multline}
c_1=(1-q^2)^2x_2^{2b-2}
\left(\frac{x_2}{x_3}\right)^{2a_3}
\left(\frac{x_2}{x_4}\right)^{2a_4}
\sum_{\sigma_A,\sigma_B=\pm1}
\frac{\theta_{q^2}\big(\sfrac{q\sigma_B}{x_3}q^{2a_3}\big)}
{\theta_{q^2}\big(\sfrac{q\sigma_B}{x_3}q^{-2a_3}\big)}
\frac{\theta_{q^2}\big(\sfrac{q\sigma_B}{x_4}q^{2a_4}\big)}
{\theta_{q^2}\big(\sfrac{q\sigma_B}{x_4}q^{-2a_4}\big)}\\
\times
B_{a_2}\left(\sfrac{q\sigma_A}{x_2};q^{4(1-b-a_3-a_4)}\right)
B_b\left(\sfrac{q\sigma_A}{\sigma_B};q^{2(2b+2a_3+2a_4-1)}\right).    
\end{multline}

\paragraph{The Coefficient $c_2$.}
Next, assuming $(a_3+a_4)>1/2$ and $(a_2+b)>1/2$, we compute
\begin{multline}
c_2=(1-q^2)^2x_2^{2b-2}
\frac{x_2}{x_3}
\left(\frac{x_3}{x_4}\right)^{2a_4}
\sum_{\sigma_A,\sigma_B=\pm1}
\frac{\theta_{q^2}\big(\sfrac{q\sigma_A}{\sigma_B}q^{2b}\big)}
{\theta_{q^2}\big(\sfrac{q\sigma_A}{\sigma_B}q^{-2b}\big)}
\frac{\theta_{q^2}\big(\sfrac{q\sigma_B}{x_4}q^{2a_4}\big)}
{\theta_{q^2}\big(\sfrac{q\sigma_B}{x_4}q^{-2a_4}\big)}\\
\times
B_{a_2}\left(\sfrac{q\sigma_A}{x_2};q^{2(1-2b)}\right)
B_{a_3}\left(\sfrac{q\sigma_B}{x_3};q^{2(1-2a_4)}\right).
\end{multline}

\paragraph{The Coefficient $c_3$.}
For $(a_3+a_4)<1/2$ and $(a_2+a_3+a_4+b)<1$, we find
\begin{multline}
c_3=(1-q^2)^2x_1^{2b-2}
\left(\frac{x_1}{x_2}\right)^{2a_2}
\left(\frac{x_1}{x_3}\right)^{2a_3}
\left(\frac{x_1}{x_4}\right)^{2a_4}
\sum_{\sigma_A,\sigma_B=\pm1}
\frac{\theta_{q^2}\big(\sfrac{q\sigma_A}{x_2}q^{2a_2}\big)}
{\theta_{q^2}\big(\sfrac{q\sigma_A}{x_2}q^{-2a_2}\big)}
\frac{\theta_{q^2}\big(\sfrac{q\sigma_B}{x_3}q^{2a_3}\big)}
{\theta_{q^2}\big(\sfrac{q\sigma_B}{x_3}q^{-2a_3}\big)}
\\
\times
\frac{\theta_{q^2}\big(\sfrac{q\sigma_B}{x_4}q^{2a_4}\big)}
{\theta_{q^2}\big(\sfrac{q\sigma_B}{x_4}q^{-2a_4}\big)}
B_{a_1}\left(\sfrac{q\sigma_A}{x_1};q^{4(1-a_2-a_3-a_4-b)}\right)
B_b\left(\sfrac{q\sigma_A}{\sigma_B};q^{2(2b+2a_3+2a_4-1)}\right).
\end{multline}

\paragraph{The Coefficient $c_4$.}
Finally, $(a_3+a_4)>1/2$ and $(a_2+b)<1/2$ gives access to
\begin{multline}
c_4=(1-q^2)^2x_1^{2b-2}
\left(\frac{x_1}{x_2}\right)^{2a_2}
\frac{x_1}{x_3}
\left(\frac{x_3}{x_4}\right)^{2a_4}
\sum_{\sigma_A,\sigma_B=\pm1}
\frac{\theta_{q^2}\big(\sfrac{q\sigma_A}{x_2}q^{2a_2}\big)}
{\theta_{q^2}\big(\sfrac{q\sigma_A}{x_2}q^{-2a_2}\big)}
\frac{\theta_{q^2}\big(\sfrac{q\sigma_A}{\sigma_B}q^{2b}\big)}
{\theta_{q^2}\big(\sfrac{q\sigma_A}{\sigma_B}q^{-2b}\big)}
\frac{\theta_{q^2}\big(\sfrac{q\sigma_B}{x_4}q^{2a_4}\big)}
{\theta_{q^2}\big(\sfrac{q\sigma_B}{x_4}q^{-2a_4}\big)}\\
\times
B_{a_1}\left(\sfrac{q\sigma_A}{x_1};q^{2(1-2a_2-2b)}\right)
B_{a_3}\left(\sfrac{q\sigma_B}{x_3};q^{2(1-2a_4)}\right).
\end{multline}

\section{Three-Loop Track Integrals and Bridge-Vertex Symmetry}
\label{sec:ThreeLoops}

Next, we consider the three-loop track integral for generic number of external points:
\begin{align}
	&I_{3\text{-loop}} 
		=\includegraphicsbox{FigThreeLoopGeneralTrackAllUp.pdf}
		 \nonumber \\
	&= \int_{-\infty}^{+\infty}\! \prod_{i=1}^{n_X}f_{a_i}(X,x_i)\,f_b(X,Y) \!\! \prod_{i=n_X+1}^{n_X+n_Y}\!\! f_{a_i}(Y,x_i)\,f_{b'}(Z,Y) \!\!\! \prod_{i=n_X+n_Y+1}^{n_X+n_Y+n_Z}\!\!\! f_{a_i}(Z,x_i)\,\dd_{q^2}X\, \dd_{q^2}Y\, \dd_{q^2}Z.
\end{align}

\subsection{Symmetries}

The integral $I_{3\text{-loop}}$ has the following symmetries:
\begin{equation}
	q^{\qgen{2D}} I = q^{2(\sum_i a_i+2b+2b'-3)} I\, ,\qquad \qgen{P}I=\qgen{p}I=\levoq{P}_{ij}I=0\, ,
\end{equation}
where $i< j$ must both be connected to the same vertex. Morevover, we have $\Delta_i = a_i$, and  the evaluation parameters read
\begin{equation}
	s_i = \sfrac{1}{2} \sum_j \operatorname{sign}(j-i) a_j + \delta_{i,Y}(\sfrac{1}{2}-b) + \delta_{i,Z}(1-b-b')\, ,
\end{equation}
where $\delta_{i,Y} = 1$ if $x_i$ is connected to $Y$, and $0$ otherwise. In this three-loop example, we have an additional bridge-vertex symmetry, cf.\ \eqref{eq:figbridge}, that we will now describe. For $A\in\{X,Y,Z\}$, we introduce
\begin{equation}
	\qgen{P}_A = -\sum_{i\in A} q^{-2s_i-a_i} D_{q^{-2},i} \prod_{\substack{j\in A \\ j>i}}q^{2\qgen{D}_j}\, ,\qquad q^{2\qgen{D}_A} = \prod_{i\in A} q^{2\qgen{D}_i}\, ,
\end{equation}
where $i\in A$ is shorthand to indicate that the external point $x_i$ is connected to the vertex~$A$. Using these operators, we have for instance
\begin{equation}
	\qgen{P} = \qgen{P}_X\, q^{2(\qgen{D}_Y+\qgen{D}_Z)} + \qgen{P}_Y\, q^{2\qgen{D}_Z} + \qgen{P}_Z\, .
\end{equation}
We will now show that
\begin{equation}\label{bridge-vertex sym}
	\left[\frac{1-q^{2(\qgen{D}_X-a_X+1-2b)}}{1-q^2} \qgen{P}_Z - q^{2(a_Y+a_Z+2b'-1)} \frac{1-q^{2(\qgen{D}_Z-a_Z+1-2b')}}{1-q^2} \qgen{P}_X\right] I_{3\text{-loop}} = 0\, .
\end{equation}

First, notice that
\begin{equation}
	\frac{1-q^{2(\qgen{D}_X-a_X+1-2b)}}{1-q^2} \int \prod_{i\in X}f_{a_i}(X,x_i)\,f_b(X,Y)\, \dd_{q^2} X = \! \int \prod_{i\in X}f_{a_i}(X,x_i)YD_{q^2,Y}f_b(X,Y)\, \dd_{q^2} X\, ,
\end{equation}
where we simply rescaled $X\to X/q^2$ in the term coming from the action of $q^{2\qgen{D}_X}$. Then, recall that \eqref{P multi prop} and \eqref{IbP} imply
\begin{equation}
	\qgen{P}_Z \int f_{b'}(Z,Y)\prod_{i\in Z}f_{a_i}(Z,x_i)\, \dd_{q^2} Z = q^{a_X+a_Y+a_Z + 2(b+2b'-1)}\!\! \int D_{q^2,Y}f_{b'}(Z,Y) \prod_{i\in Z}f_{a_i}(Z,x_i)\, \dd_{q^2} Z\, .
\end{equation}
Similarly,
\begin{equation}
	\qgen{P}_X \int \prod_{i\in X}f_{a_i}(X,x_i)\,f_b(X,Y)\, \dd_{q^2} X  = q^{a_X-a_Y-a_Z+2b}\!\! \int \prod_{i\in X}f_{a_i}(X,x_i) D_{q^2,Y}f_b(X,Y)\, \dd_{q^2} X \, .
\end{equation}
Combining these equations, we immediately arrive at \eqref{bridge-vertex sym}. In particular, notice that the proof never uses the fact that we are ultimately integrating over $Y$, i.e. we never integrated by parts with respect to $Y$. This means that the same proof holds even when the vertex $Y$ is connected to other internal vertices: the q-deformed bridge-vertex symmetry holds as generally as in the undeformed case. We will show in \Secref{sec:generaltrees} that similar symmetries hold for general tree graphs, when $X$ and $Z$ are themselves replaced by arbitrary trees.

\subsection{Solution}
 
For solving the above equations, let us focus on the three-loop triangle track integral:
\begin{align}
	I_{2,1,2} &=\includegraphicsbox{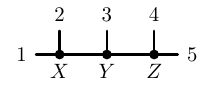} \nonumber\\
	&=\int_{-\infty}^{+\infty} \prod_{i=1,2}f_{a_i}(X,x_i)\, f_b(X,Y)\, f_{a_3}(Y,x_3)\, f_{b'}(Y,Z) \prod_{j=4,5}f_{a_k}(Z,x_j)\, \dd_{q^2}X \dd_{q^2}Y \dd_{q^2}Z\, .
\end{align}
We use $\levoq{P}_{12}$, $\levoq{P}_{45}$, $\qgen{P}$ and the bridge-vertex symmetry for the bootstrap, with the ansatz
\begin{equation}
\label{eq:ansatz3loop}
    I_{2,1,2}=x_1^{3-2b-2b'-2a_{1:5}}\prod_{i=1}^4r_i^{\rho_i} \sum_{m,n,p,k=0}^{+\infty} d_{m,n,p,k}(\rho)r_1^m r_2^n r_3^p r_4^k\, ,
\end{equation}
where $r_i=x_{i+1}/x_i$ and $d_{0,0,0,0}(\rho)=1$. We work in the kinematic region $x_1>x_2>x_3>x_4>x_5>0$. By solving the q-difference equations that result from the four symmetries above, we obtain eight possible indicials:
\begin{equation}{\label{eq:Three_loop indicial}}
    \begin{aligned}
        \rho^{(1)}&=(0,0,0,0),\\
        \rho^{(2)}&=(3-2b-2b'-2a_{2:5},2-2b'-2a_{3:5},1-2a_{4:5},0),\\
        \rho^{(3)}&=(3-2b-2b'-2a_{2:5},0,0,0),\\
        \rho^{(4)}&=(3-2b-2b'-2a_{2:5},2-2b'-2a_{3:5},0,0),\\
        \rho^{(5)}&=(1-2a_4-2a_5,1-2a_{4:5},1-2a_{4:5},0),\\
        \rho^{(6)}&=(2-2b'-2a_{3:5},2-2b'-2a_{3:5},1-2a_{4:5}],0),\\
        \rho^{(7)}&=(3-2b-2b'-2a_{2:5},1-2a_{4:5},1-2a_{4:5},0),\\
        \rho^{(8)}&=(2-2b'-2a_{3:5},2-2b'-2a_{3:5},0,0).
    \end{aligned}
\end{equation}
Moreover, the coefficients in the ansatz \eqref{eq:ansatz3loop} are found to be
\begin{equation}\label{eq:Three_loop Sol}
    \begin{aligned}
    d_{m,n,p,k}(\rho)={}&q^{2(1-a_1-a_2)m+(1+2a_2-2a_3-2b)n+(1+2a_3-2a_4-2b')p+2(a_4-a_5)k}\frac{(q^{2(2a_4+2a_5+2b'-1+\rho_3)};q^2)_p}
    {(q^{2(2a_4+2a_5+\rho_3)};q^2)_p}\\
    &\times\frac{(q^{2(2a_{1:5}+2b+2b'-3+\rho_1)};q^2)_m}{(q^{2(2a_{2:5}+2b+2b'-2+\rho_1)};q^2)_m}
    \frac{(q^{2(2a_3+2a_4+2a_5+2b+2b'-2+\rho_2)};q^2)_n}
    {(q^{2(2a_3+2a_4+2a_5+2b'-1+\rho_2)};q^2)_n}
    \frac{(q^{4a_5};q^2)_k}{(q^2;q^2)_k}\\
    &\times\frac{(q^{2(2a_2+\rho_1-\rho_2)};q^2)_{m-n}}
    {(q^{2(1+\rho_1-\rho_2)};q^2)_{m-n}}\frac{(q^{2(2a_3+\rho_2-\rho_3)};q^2)_{n-p}}
    {(q^{2(1+\rho_2-\rho_3)};q^2)_{n-p}}
    \frac{(q^{2(2a_4+\rho_3)};q^2)_{p-k}}
    {(q^{2(1+\rho_3)};q^2)_{p-k}},
    \end{aligned}
\end{equation}
and one can write the solution basis as
\begin{equation}
    F_{2,1,2}^{(i)}=x_1^{3-2b-2b'-2a_{1:5}}\prod_{j=1}^4r_j^{\rho_j^{(i)}} \sum_{m,n,p,k=0}^{+\infty} d_{m,n,p,k}(\rho^{(i)})r_1^m r_2^n r_3^p r_4^k\,\qquad i=1,\dots,8.
\end{equation}

 After obtaining the solution basis, one can write the integral as linear combination of its elements
 \begin{equation}
     I_{2,1,2}=\sum_{l=1}^8 c_l F_{2,1,2}^{(l)},
 \end{equation}
 where the coefficients $c_l$ can be given in a closed form:
 \begin{equation}
     c_l=\frac{(1-q^2)^3\prod_{i=1}^5x_i^{-2a_i}}
     {x_1^{3-2a_{1:5}-2b-2b'}\prod_{j=1}^4r_j^{\rho_j^{(l)}}}
     \sum_{\sigma_A,\sigma_B,\sigma_C=\pm1}L_lM_lR_l,
 \end{equation}
with
 \begin{align}
     L_l&=
     \begin{cases}
         B_{a_1}\big(\sfrac{q\sigma_A}{x_1};q^{2(3-2a_{2:5}-2b-2b'-\rho_2^{(l)})}\big)
         \dfrac{\theta_{q^2}\big(q^{2a_2}\sfrac{q\sigma_A}{x_2}\big)}
         {\theta_{q^2}\big(q^{-2a_2}\sfrac{q\sigma_A}{x_2}\big)},&l=1,5,6,8,\\
         B_{a_2}\big(\sfrac{q\sigma_A}{x_2};q^{2(3-2a_{3:5}-2b-2b'-\rho_2^{(l)})}\big),&l=2,3,4,7,
     \end{cases}
\\
     M_l&=
     \begin{cases}
         B_b\big(\sfrac{q\sigma_A}{\sigma_B};q^{2(2a_{3:5}+2b+2b'+\rho_2^{(l)}-2)}\big)
         \dfrac{\theta_{q^2}\big(q^{2a_3}\sfrac{q\sigma_B}{x_3}\big)}
         {\theta_{q^2}\big(q^{-2a_3}\sfrac{q\sigma_B}{x_3}\big)},&l=1,3,5,7,\\
         B_{a_3}\big(\sfrac{q\sigma_B}{x_3};q^{2(1-2b')}\big),&l=2,6,\\
         B_{a_3}\big(\sfrac{q\sigma_B}{x_3};q^{2(2-2a_{4:5}-2b')}\big),&l=4,8,
     \end{cases}
\\
     R_l&=
     \begin{cases}
         B_{b'}\big(\sfrac{q\sigma_B}{\sigma_C};q^{2(2a_{4:5}+2b'-1)}\big)
         \displaystyle\prod_{i=4}^5
         \dfrac{\theta_{q^2}\big(q^{2a_i}\sfrac{q\sigma_C}{x_i}\big)}
         {\theta_{q^2}\big(q^{-2a_i}\sfrac{q\sigma_C}{x_i}\big)},&l=1,3,4,8,\\
         B_{a_4}\big(\sfrac{q\sigma_C}{x_4};q^{2(1-2a_5)}\big)
         \dfrac{\theta_{q^2}\big(q^{2a_5}\sfrac{q\sigma_C}{x_5}\big)}
         {\theta_{q^2}\big(q^{-2a_5}\sfrac{q\sigma_C}{x_5}\big)},&l=2,5,6,7.
     \end{cases}
 \end{align}


\section{Integrable Symmetries of General Tree Graphs}
\label{sec:generaltrees}

Extending the symmetries shown in the previous sections for one-, two-, and three-loop graphs, we prove here that all q-deformed, tree graphs are invariant under $\qgen{P}$, $\qgen{p}$, as well as the q-analogues of the (generalised) end-vertex and bridge-vertex symmetries of \cite{Loebbert:2024qbw}.

The evaluation parameters take the same values as in \cite{Loebbert:2024qbw}. In order to describe them, we first label the internal vertices and, separately, the external ones as follows. For a given tree graph, we view it as a rooted tree by choosing any internal vertex as the root, which will be the vertex labeled by $1$. We also choose the second internal vertex to be any of the vertices connected by an internal edge to the root. Then, we go through the graph edge by edge by taking the first edge on the left every time we arrive at a vertex, and we label the vertices in the order we first encounter them. An example would be
\begin{equation}
	\includegraphicsbox{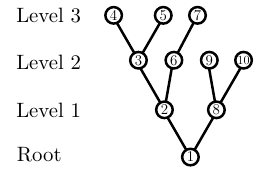}
\end{equation}
where for clarity we only represent the internal vertices of the graph: each of them can be connected to any number of external vertices (or legs) that we order such that if $i$ and $j$ are connected to the internal vertices $k$ and $l$ respectively, then $k<l\Leftrightarrow i<j$. With this convention, the evaluation parameters are
\begin{equation}\label{general eval param}
	s_i = \frac{1}{2} \sum_{j=1}^{N} \operatorname{sign}(j-i) a_i + \sum_{j=1}^{\ell} \delta_{i,X_j}c_j\, ,
\end{equation}
where $N$ and $\ell$ are the total numbers of external and internal vertices respectively, $\delta_{i,X_j}$ equals $1$ if the (external) vertex $i$ is connected to the (internal) vertex $j$, and $0$ otherwise. The numbers $c_j$ are defined by
\begin{equation}\label{def cj}
	c_{j+1} - c_j = \frac{1}{2}\sum_{e\in \{j \to j+1\}} (1-2b_e)\, ,\qquad c_1 \text{ arbitrary}\, ,
\end{equation}
where $\{X_j \to X_{j+1}\}$ is the set of edges that form the shortest path from vertex $j$ to vertex $j+1$. Different choices of the root and of the second vertex are equivalent because one can shift all the evaluation parameters by the same constant without affecting the symmetries, i.e.\ $c_1$ is arbitrary.

\paragraph{Intermediate Result.}
For a given tree graph $\mathcal{T}$, consider the $q$-integral $I_{\mathcal{T},X_1}$ obtained by integrating over all internal vertices save for the root. The following property holds
\begin{equation}\label{lemma}
	\qgen{P} I_{\mathcal{T},X_1} = q^{3-2c_1 + a_{\mathcal{T}}+4b_{\mathcal{T}}-2\ell} D_{q^2,X_1} I_{\mathcal{T},X_1}\, ,
\end{equation}
where $a_{\mathcal{T}}$ and $b_{\mathcal{T}}$ are respectively the sums of the external and internal propagator powers.

We give a proof of \eqref{lemma} by induction on the height of the tree graph. For a graph of height $0$, i.e.\ with a single, root vertex, this is simply \eqref{P multi prop}. We now assume the identity holds for all tree graphs of a given height $H$ and consider a rooted tree of height $H+1$. Let $r$ be the number of internal vertices at level one, and let $\{n_1=2,\dots,n_r\}$ be their labels. Each of them is viewed as the root of a tree $\mathcal{T}_i$ consisting of this vertex and all of its descendants (internal and external). The tree $\mathcal{T}_i$ has $\ell_i = n_{i+1} - n_i$ internal vertices and height at most~$H$. Now the full $\qgen{P}$ operator can be decomposed as
\begin{equation}\label{decomposition P tree}
	\qgen{P} = \qgen{P}_{X_1}\, q^{2\sum_{i=1}^r \qgen{D}_{\mathcal{T}_i}} + \sum_{i=1}^r \qgen{P}_{\mathcal{T}_i}\,  q^{2\sum_{j>i} \qgen{D}_{\mathcal{T}_j}}\, ,
\end{equation}
where $\qgen{P}_{X_1}$ acts only on the external vertices connected to the root of $\mathcal{T}$, and $\qgen{P}_{\mathcal{T}_i}$, $\qgen{D}_{\mathcal{T}_i}$ only on the external vertices belonging to $\mathcal{T}_i$. Consider the action of the first term in the previous decomposition. The dilatation operators act on all the external points not connected to the root of $\mathcal{T}$, hence, making the change of variables $X_i\to X_i/q^{2}$ for all $i>1$ and using the dilatation covariance of the propagators, we arrive at
\begin{equation}\label{Pcirc Itree}
	\qgen{P}_{X_1}\! q^{2\sum_{i=1}^r \qgen{D}_{\mathcal{T}_i}} I_{\mathcal{T},X_1}\! = q^{2\sum_{i=1}^r (a_{\mathcal{T}_i} + 2b_{\mathcal{T}_i} - \ell_{i})}\! \left[\qgen{P}_{X_1}\! \prod_{i=1}^{N_1} f_{a_i}(X_1,x_i)\right]\!\! \int\!\! \prod_{i=1}^r f_{b_{1n_i}}(X_1,\sfrac{X_{n_i}}{q^2})\, I_{\mathcal{T}_i,X_{n_i}}\, \dd_{q^2} X_{n_i}\, ,
\end{equation}
where $N_1$ is the number of external vertices connected to the root of $\mathcal{T}$.
For the $i$-th term of the sum in \eqref{decomposition P tree}, we use the induction hypothesis, the relation \eqref{IbP} and a rescaling $X\to X/q^{2}$ for all the vertices that belong to the trees $\mathcal{T}_j$ for $j>i$, as well as for the root of $\mathcal{T}_i$, to arrive at
\begin{multline}\label{PT Itree}
	\qgen{P}_{\mathcal{T}_i} q^{2\sum_{j>i} \qgen{D}_{\mathcal{T}_j}}\, I_{\mathcal{T},X_1} = q^{1-2c_{n_i}+a_{\mathcal{T}}+2\sum_{j\geqslant i}^r (2b_{\mathcal{T}_j} - \ell_j)} \prod_{i=1}^{N_1} f_{a_i}(X_1,x_i)  \\
	\times \int \prod_{j<i} f_{b_{1n_j}}(X_1,X_{n_j}) D_{q^{-2},X_{n_i}} f_{b_{1n_i}}(X_1,X_{n_i}) \prod_{j>i} f_{b_{1n_j}}(X_1,\sfrac{X_{n_i}}{q^2})\, I_{\mathcal{T}_i,X_{n_i}}\, \dd_{q^2} X_{n_i}\, ,
\end{multline}
where we used the fact that the constant $-2c_{1}$ that appears in \eqref{lemma} was here equal to $-2c_{n_i} - \sum_{j} \operatorname{sign}(j-n_i) a_j$ because the evaluation parameters are those associated with the tree $\mathcal{T}$. Denoting by $d_i$ the exponent of $q$ on the right-hand side of the last formula, we compute
\begin{equation}
	d_i - d_{i+1} = 2(c_{{n_{i+1}}}-c_{n_i} + 2b_{\mathcal{T}_i} - \ell_i) = -2(b_{1n_i} + b_{1n_{i+1}})\, ,
\end{equation}
where the second equality holds because of the definition \eqref{def cj} of the constants $c_j$. One can also compute the  difference between the exponent of $q$ in the last term of $\qgen{P}_{X_1}$ in \eqref{Pcirc Itree} and $d_1$ to see that it is equal to $-2(a_{N_1}+b_{12})$. This means that we can apply \eqref{P multi prop} to rewrite the sum of \eqref{Pcirc Itree} and \eqref{PT Itree} as \eqref{lemma}.

\paragraph{q-Translation Symmetries.}
All q-deformed, tree integrals are invariant under the q-translations: for any tree $\mathcal{T}$, one has
\begin{equation}
	\qgen{P} I_\mathcal{T} = \qgen{p} I_\mathcal{T} = 0\, ,
\end{equation}
provided the evaluation parameters are chosen as in \eqref{general eval param}. The proof for $\qgen{P}$ is an immediate consequence of \eqref{lemma} since $I_\mathcal{T} = \int I_{\mathcal{T},X_1}(X_1)\, \dd_{q^2} X_1$. Similarly for $\qgen{p}$, one can derive the analogue of \eqref{lemma} which then implies invariance of the full integral.

\paragraph{Generalised End-Vertex Symmetries.}
Let $Y$ be an internal vertex of the tree $\mathcal{T}$, and let $e$ be an internal edge ending on $Y$. Removing the edge $e$ splits $\mathcal{T}$ into two sub-trees: we denote by $\mathcal{T}_{Y,e}\subset \mathcal{T}$ the sub-tree that does not contain $Y$. Then, let us introduce $\qgen{P}_{Y,e}$, the q-translation generator acting only on the vertices of the sub-tree with evaluation parameters given by \eqref{general eval param} and \eqref{def cj} for the sub-tree alone,%
\footnote{These evaluation parameters differ from those for the bigger tree $\mathcal{T}$ by a constant.}
i.e.\ the sums in \eqref{general eval param} contain respectively $N_{Y,e}$ and $\ell_{Y,e}$ terms, with the additional choice $c_1 = 0$. We have
\begin{equation}
	\left[q^{a_Y}\frac{1-q^{2(\qgen{D}_Y-a_Y)}}{1-q^2}\qgen{P}_{Y,e} - q^{1+2b_e+a_{Y,e}}\frac{q^{4b_{Y,e}-2\ell_{Y,e}}-q^{2(\qgen{D}_{Y,e}-a_{Y,e}-2b_e)}}{1-q^2} \qgen{P}_Y \right] I_\mathcal{T} = 0\, .
\end{equation}
To prove this it suffices to notice that this symmetry is independent of the rest of the tree and that it actually holds for
\begin{equation}
	F(Y) = \prod_{j\in Y}f_{a_j}(Y,x_j) \int f_{b_e}(Y,X_1) I_{Y,e,X_1}(X_1)\, \dd_{q^2} X_1\, ,
\end{equation}
which is a part of the full integral $I_\mathcal{T}$. On the one hand, from \eqref{lemma} and \eqref{IbP}, we immediately derive
\begin{multline}
	\frac{1-q^{2(\qgen{D}_Y-a_Y)}}{1-q^2}\qgen{P}_{Y,e} F(Y) = q^{2+2b_e+a_{Y,e}+4b_{Y,e}-2\ell_{Y,e}}\\
	\times Y D_{q^2,Y}\bigg[\prod_{j\in Y}f_{a_j}(Y,x_j)\bigg] \int [D_{q^2,Y}f_{b_e}(Y,X_1)] I_{Y,e,X_1}(X_1)\,  \dd_{q^2} X_1\, .
\end{multline}
On the other hand, rescaling all the integration vertices in the sub-tree according to $X\to X/q^{2}$ for the term involving $q^{2\qgen{D}_{Y,e}}$ and using the simple property \eqref{P multi prop} for the action of $\qgen{P}_Y$ gives
\begin{multline}
	\frac{1-q^{2(\qgen{D}_{Y,e}-a_{Y,e}+\ell_{Y,e}-2b_{Y,e}-2b_e)}}{1-q^2} \qgen{P}_Y F(Y) = q^{1+a_Y}\\
	\times Y D_{q^2,Y}\bigg[\prod_{j\in Y}f_{a_j}(Y,x_j)\bigg] \int [D_{q^2,Y}f_{b_e}(Y,X_1)] I_{Y,e,X_1}(X_1)\,  \dd_{q^2} X_1\, .
\end{multline}

\paragraph{Generalised Bridge-Vertex Symmetries.}
Let $Y$ be an internal vertex of the tree $\mathcal{T}$. Assume that there are two internal edges $e$ and $e'$ ending on $Y$ and define the sub-trees $\mathcal{T}_{Y,e}$ and $\mathcal{T}_{Y,e'}$ as above. The following example can help clarify the notation:
\begin{equation}
\includegraphicsbox{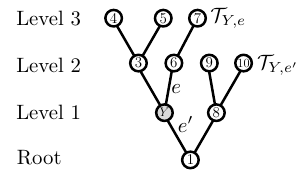}\, .
\end{equation}
Then, the integral $I_\mathcal{T}$ satisfies the following non-trivial difference equation:
\begin{multline}
	\bigg[q^{2b_{e'}+a_{Y,e'}}\frac{q^{4b_{Y,e'}-2\ell_{Y,e'}}-q^{2(\qgen{D}_{Y,e'}-a_{Y,e'}-2b_{e'})}}{1-q^2}  \qgen{P}_{Y,e}\\
	- q^{2b_e+a_{Y,e}}\frac{q^{4b_{Y,e}-2\ell_{Y,e}}-q^{2(\qgen{D}_{Y,e}-a_{Y,e}-2b_e)}}{1-q^2}  \qgen{P}_{Y,e'} \bigg] I_\mathcal{T} = 0\, ,
\end{multline}
where for simplicity the evaluation parameters for each sub-tree are given by \eqref{general eval param} and \eqref{def cj} for the sub-tree alone, with the additional choice $c_{1} = c_{1'} = 0$. This explains why the equation looks slightly different from the bridge-vertex symmetry \eqref{bridge-vertex sym} for the three-loop track integral. As for the end-vertex symmetry, it suffices to realise that this new symmetry holds for the simpler function
\begin{equation}
	F(Y) = \int f_{b_e}(Y,X_1) I_{Y,e,X_1}(X_1)\, \dd_{q^2} X_1 \int f_{b_{e'}}(Y,X_{1'}) I_{Y,e',X_{1'}}(X_{1'})\, \dd_{q^2} X_{1'}\, .
\end{equation}
Indeed, we have simply
\begin{multline}
	q^{2b_{e'}+a_{Y,e'}}\frac{q^{4b_{Y,e'}-2\ell_{Y,e'}}-q^{2(\qgen{D}_{Y,e'}-a_{Y,e'}-2b_{e'})}}{1-q^2}  \qgen{P}_{Y,e} F(Y) = q^{2+\sum_{f=e,e'} 2b_f+a_{Y,f}+4b_{Y,f}-2\ell_{Y,f}}\\
	\times Y\int [D_{q^2,Y}f_{b_e}(Y,X_1)] I_{Y,e,X_1}(X_1)\, \dd_{q^2} X_1 \int [D_{q^2,Y}f_{b_{e'}}(Y,X_{1'})] I_{Y,e',X_{1'}}(X_{1'})\, \dd_{q^2} X_{1'}\, ,
\end{multline}
which is clearly symmetric under the exchange $e\leftrightarrow e'$.


\section{Conformal Symmetry and Quantum Kinematics}
\label{sec:conformal}

In the previous sections, we considered Feynman integrals with generic external points, as in the undeformed case. In the q-deformed setting, however, there is an interesting special case: discrete external points on the $q^2$-lattice, namely $x = \sigma q^{2m}$ for integer $m$ and a sign $\sigma\in\{-1,+1\}$. Importantly, this leads to direct generalisations of important relations known in the undeformed case, in particular a new quantum version of the star-triangle identity.

\paragraph{Propagator as a Green's Function.}

A first motivation for putting the external points on the lattice comes from the Green's function identity for the classical propagator, with generic propagator power, see e.g.\ \cite{Kazakov:2018qbr}:
\begin{equation}
(-\partial_\mu\partial^\mu)^\alpha D(x)=\delta^{D}(x), \qquad
D(x-y)=\frac{\Gamma\brk*{\frac{D}{2}-\alpha}}{4^\alpha \pi^{D/2}\Gamma(\alpha)\abs{x-y}^{D-2\alpha}}\,.
\end{equation}
Here the fractional Laplacian is defined by
\begin{equation}
(-\partial_\mu\partial^\mu)^\alpha g(x)=\frac{(-4)^\alpha \Gamma\brk*{\frac{D}{2}+\alpha}}{\pi^{D/2}\Gamma(-\alpha)}\int  \frac{g(y)}{\abs{x-y}^{D+2\alpha}} \dd^D y\,.
\end{equation}
In the q-deformed case, if $a\to \sfrac{1}{2} + n$ with $n\in\mathbb{N}$, then the analogue of the right-hand side of the above equation gives
\begin{equation}
	\frac{(1+q^2)^{2n+1}\Gamma_{q^4}(a)}{\Gamma_{q^4}(\frac{1}{2})\Gamma_{q^4}(\frac{1}{2}-a)}\int_{-\infty}^{+\infty} \!\!\! f_a(x_0,x) g(x_0) \dd_{q^2}x_0 \sim q^{-2n(n+1)} (-D^{2}_{q^2})^n g(xq^{-2n})\, .
\end{equation}
Note that the similarity of the result to the undeformed case is based on the assumption that $x\in q^{2\mathbb{Z}}$.


\subsection{Chain Relation and Star-Triangle Relation}
\label{sec:StarTriangle}

In this section we present the quantum analogues of the well-known chain and star-triangle relations for external kinematics on the quantum lattice.

\paragraph{Chain Relation.}

The two-point integral computed in \Secref{sec:rulesandints} reduces on the lattice to
\begin{equation}
	I_2(\sigma_1 q^{2m_1}, \sigma_2 q^{2m_2}) = \alpha(1,1) f_{a_1+a_2-1/2}(\sigma_1 q^{2m_1}, \sigma_2q^{2m_2})\, ,
\end{equation}
where we used the periodicity properties of $h$ and the observation that $\alpha(1,1) = \alpha(-1,1) = \alpha(1,-1) = \alpha(-1,-1)$. We now want to rewrite the constant prefactor $\alpha(1,1)$, given by \eqref{h final}, in a way that ressembles the undeformed case \eqref{chain relation}. It is easy to check that
\begin{equation}
	\Gamma_{q^2}(2a) = (1+q^2)^{2a-\frac{1}{2}}\sqrt{1-q^2} \frac{(q^2;q^2)_{\infty}\,\Gamma_{q^4}(a)}{\theta_{q^4}(q^{2+4a})\,\Gamma_{q^4}(\sfrac{1}{2}-a)}\, .
\end{equation}
Using this relation and \eqref{h final}, we obtain
\begin{equation}
	\alpha(1,1) = 2 \sqrt{\frac{1-q^2}{1+q^2}} \frac{(q^4;q^4)^2_\infty\, \Gamma_{q^4}(\sfrac{1}{2}-a_1)\, \Gamma_{q^4}(\sfrac{1}{2}-a_2)\, \Gamma_{q^4}(a_1+a_2-\sfrac{1}{2})}{(q^2;q^2)_\infty\, \Gamma_{q^4}(a_1)\, \Gamma_{q^4}(a_2)\, \Gamma_{q^4}(1-a_1-a_2)}\, .
\end{equation}
We now notice that
\begin{equation}
	\frac{(q^4;q^4)^2_\infty}{(q^2;q^2)_\infty} = \frac{(q^4;q^4)_\infty}{(q^2;q^4)_\infty} = \frac{\Gamma_{q^4}(\sfrac{1}{2})}{\sqrt{1-q^4}}\, .
\end{equation}
Putting everything together, we have thus shown that
\begin{multline}
	\int_{-\infty}^{+\infty} f_{a_1}(x_0,x_1) f_{a_2}(x_0,x_2)\, \dd_{q^2} x_0\\
	= \frac{2\, \Gamma_{q^4}(\sfrac{1}{2})\, \Gamma_{q^4}(\sfrac{1}{2}-a_1)\, \Gamma_{q^4}(\sfrac{1}{2}-a_2)\, \Gamma_{q^4}(a_1+a_2-\sfrac{1}{2})}{(1+q^2)\, \Gamma_{q^4}(a_1)\, \Gamma_{q^4}(a_2)\, \Gamma_{q^4}(1-a_1-a_2)} f_{a_1+a_2-1/2}(x_1,x_2)\, ,
\end{multline}
when $x_1$ and $x_2$ are both on the $q^2$-lattice. This relation is particularly close to the undeformed chain relation \eqref{chain relation}.

Taking the limit $a_2\to 1-a_1$ we arrive at the conformal version of the chain relation:
\begin{equation}
	\int_{-\infty}^{+\infty} f_{a}(x_0,x_1) f_{1-a}(x_0,x_2)\, \dd_{q^2} x_0 = \frac{4\, \Gamma^2_{q^4}(\sfrac{1}{2})\, \Gamma_{q^4}(\sfrac{1}{2}-a)\, \Gamma_{q^4}(a-\sfrac{1}{2})}{(1+q^2)^2\, \Gamma_{q^4}(a)\, \Gamma_{q^4}(1-a)} \frac{\delta_{x_1,x_2}}{|x_1|(1-q^2)}\, ,
\end{equation}
where $\delta_{x_1,x_2} = \delta_{\sigma_1,\sigma_2}\delta_{m_1,m_2}$ is the discrete delta function on the lattice. Note that the denominator 
$|x_1|(1-q^2)$ is exactly the integration measure and thus belongs with the delta-function. Hence, we really have the q-deformed version of the undeformed relation  given by
\begin{equation}
	\int_{-\infty}^{+\infty} \frac{\dd x_0}{|x_1-x_0|^{2a} |x_0-x_2|^{2-2a}} = \pi\frac{\Gamma(\sfrac{1}{2}-a)\, \Gamma(a-\sfrac{1}{2})}{\Gamma(a)\, \Gamma(1-a)} \delta(x_1-x_2)\, .
\end{equation}


\paragraph{Star-Triangle Relation.}

For the three-point integral discussed in \Secref{sec:threepointint} with $a_1+a_2+a_3=1$ and for all external points on the quantum lattice, the coefficients \eqref{eq:c1_Generic_OneLoopThreePoint} and \eqref{eq:c2_Generic_OneLoopThreePoint} simplify to
\begin{equation}
    c_1 = \frac{2\Gamma_{q^4}(1/2)}{1+q^2}\prod_{i=1}^3\frac{\Gamma_{q^4}(\tilde{a_i})}{\Gamma_{q^4}(a_i)}.
\end{equation}
and
\begin{equation}
    c_2= \frac{2\Gamma_{q^4}(1/2)}{1+q^2}\frac{\Gamma_{q^4}(\tilde{a_1})}{\Gamma_{q^4}(a_1)}\frac{\Gamma_{q^4}(a_1-1/2)}{\Gamma_{q^4}(1-a_1)}\frac{\Gamma_{q^4}(1/2)}{\Gamma_{q^4}(0)}=0.
\end{equation}
Therefore, with \eqref{eq:Triangle}, we find the star-triangle relation:
\begin{align}\label{q-star triangle}
	\includegraphicsbox{FigStarPropWeights.pdf}\!\!\!\! &=   \int_{-\infty}^{+\infty} \prod_{i=1}^3 f_{a_i}(x_0,x_i)\, \dd_{q^2}x_0 \nonumber\\
    &= \frac{2\, \Gamma_{q^4}(\sfrac{1}{2})}{1+q^2} \prod_{i=1}^3 \frac{\Gamma_{q^4}(\tilde{a}_i)}{\Gamma_{q^4}(a_i)} f_{\tilde{a}_3}(x_1,x_2)f_{\tilde{a}_1}(x_2,x_3)f_{\tilde{a}_2}(x_3,x_1)\, 
    \propto \!\!\!\!  \includegraphicsbox{FigTrianglePropWeights.pdf} \!\!\! ,
\end{align}
where $\tilde{a}_i=1/2-a_i$, which we have not found elsewhere in the literature.
We elaborate on this relation in the companion paper \cite{StarTriangleLetter}.

\subsection{Inversion Symmetry}

We show in this subsection that if the external points are on the $q^2$-lattice, i.e. $x_i\in \pm q^{2\mathbb{Z}}$, and if at each vertex the sum of the powers of the propagators connected to this vertex is equal to one, then the integral is invariant under inversion. The proof holds for all graphs, not just trees. As in the undeformed case, for a given external point $x_i$, the conformal dimension $\Delta_i$ entering the definition \eqref{inversion} of the inversion $\mathrm{I}$ is the sum of the powers of the propagators connected to this point.

We first show it for the one-loop star integrals: let us prove that the $n$-point star integral
\begin{equation}
     I_n=\int_{-\infty}^{+\infty} \prod_{i=1}^n f_{a_i}(x_0,x_i)\,  \dd_{q^2}x_0\, ,
\end{equation}
is invariant under inversion provided the propagator powers satisfy $\sum_j a_j = 1$ and the external points are on the lattice.

We write $I_n = I^{(+1)}_n - I^{(-1)}_n$, where
\begin{equation}
	I^{(t)}_n = \int_0^{t\infty} \prod_{i=1}^n f_{a_i}(x_0,x_i)\, \dd_{q^2}z_0
\end{equation}
is (almost) invariant under inversion provided the propagator powers satisfy $\sum_j a_j = 1$. Indeed, we first show
\begin{equation}\label{inversion star}
	[\mathrm{I}I^{(t)}_n](x_1,\dots,x_n) = t^2 \prod_{j=1}^{n}\frac{\theta_{q^2}(q^{1+2a_j}t)}{\theta_{q^2}(q^{1-2a_j}t)}\, I^{(1/t)}_n(x_1,\dots,x_n)\, ,
\end{equation}
if the relevant representation labels are $\Delta_i = a_i$. Note that the Jackson integral satisfies
\begin{equation}
	\int_0^{t\infty}\!\! g(z_0)\, \dd_{q^2}z_0 = t(1-q^2)\sum_{i\in\mathbb{Z}} q^{2i}f(tq^{2i}) = \int_0^{\infty/t}\!\!\! g(1/z_0) \frac{\dd_{q^2}z_0}{z_0^2}\, ,
\end{equation}
and that the propagator transforms as
\begin{equation}
	f_a\brk*{\frac{1}{x_0},\frac{1}{x_1}} = |tx_0x_1|^{2a} \frac{\theta_{q^2}(q^{1+2a}t)}{\theta_{q^2}(q^{1-2a}t)} f_a( x_0,x_1)\, ,
\end{equation}
when $t x_0$ and $x_1$ are on the $q^2$-lattice.
Thus, the star integral satisfies
\begin{align}\label{inversion details}
	\left[\prod_{j=1}^n |x_j|^{-2a_j}\right] I^{(t)}_n(\sfrac{1}{x_1},\dots,\sfrac{1}{x_n}) &= \int_0^{\infty/t}\!\! \prod_{j=1}^n |x_j|^{-2a_j} f_{a_j}(\sfrac{1}{x_0},\sfrac{1}{x_j})\, \frac{\dd_{q^2}x_0}{x_0^2}\\
	&= \prod_{j=1}^{n}\frac{\theta_{q^2}(q^{1+2a_j}t)}{\theta_{q^2}(q^{1-2a_j}t)} \int_0^{\infty/t}\!\! \frac{\prod_{j=1}^n f_{a_j}(x_0,x_j)\, \dd_{q^2}x_0}{|t|^{-2\sum_j a_j} |x_0|^{2(1-\sum_j a_j)}}\, ,
\end{align}
so that \eqref{inversion star} holds provided $\sum_j a_j=1$. Finally, note that if $t\in \pm q^{2\mathbb{Z}}$, then the identity~\eqref{inversion star} becomes simply
\begin{equation}
	[\mathrm{I}I^{(\pm 1)}_n](x_1,\dots,x_n) = I^{(\pm 1)}_n(x_1,\dots,x_n)\, .
\end{equation}

For a generic integral with external points on the lattice, it is now clear that inverting all the external points $x_i\to 1/x_i$ and integration variables returns the exact same integral up to an overall factor $\prod_i |x_i|^{2\Delta_i}$, provided the sum of the propagator powers at each vertex is one. This is exactly saying that the integral is invariant under inversion.

Finally, recall that conjugation by inversion relates $\qgen{P}$ and $\qgen{p}$ to $\qgen{k}$ and $\qgen{K}$ respectively, see~\eqref{IPI=k}. Thus, it is enough to show invariance under q-translations to have invariance under the full quantum affine algebra $\mathrm{U}_q[\widehat{\mathfrak{sl}(2)}]$. For example, this applies to general tree graphs, as shown in \Secref{sec:generaltrees}.

\subsection{One-, Two- and Three-Loop Integrals}
\label{sec:123}

In this section we evaluate the integrals considered in \Secref{sec:OneLoop}, \Secref{sec:TwoLoops} and \Secref{sec:ThreeLoops} for external kinematics on the quantum lattice, which leads to significant simplifications.


\paragraph{Generic Star Integrals.}

Let us return to the $n$-point star integral $I_n$ computed in \Secref{sec:GenericStars}. Restricting the external points to the $q^2$-lattice, the coefficients \eqref{eq:n point star_coef} become constants and their expression can be greatly simplified. Using the quasi-periodicity \eqref{quasi-periodicity theta} of the q-theta function as well as the identity
\begin{equation}
    \theta_q(z)\theta_q(-w)+\theta_q(-z)\theta_q(w) = \frac{2}{(q;q^2)_{\infty}^2}\theta_{q^2}(zw)\theta_{q^2}(qz/w)\, ,
\end{equation}
one first arrives at
\begin{equation}
    c_l = 2(1-q^2) \frac{(q^4,q^{4a_l},q^{4a_{l+1:n}},q^{4(1-a_{l:n})};q^4)_{\infty}}{(q^2,q^{2-4a_l},q^{2-4a_{l+1:n}},q^{4a_{l:n}-1};q^4)_{\infty}},\qquad l=1,\dots,n-1\, .
\end{equation}
Introducing
\begin{equation}
    A_q(a) = \frac{\Gamma_q(1/2-a)}{\Gamma_q(a)}\, ,
\end{equation}
one rewrites $c_l$ as
\begin{equation}{\label{eq:OneLoop_Coef_OnLattice}}
    c_l = \frac{2\Gamma_{q^4}(1/2)}{1+q^2}A_{q^4}(a_l)A_{q^4}(a_{l+1:n})A_{q^4}(1-a_{l:n})\, .
\end{equation}
If in addition $\sum_{i=1}^n a_i = 1$, then the integral has the special conformal symmetry
\begin{equation}
    \qgen{K}I_n=\qgen{k}I_n=0  \, .
\end{equation}
with the same $\Delta_i=a_i$ and $s_i$ as before. Note that in that case $c_1 = 0$.


\paragraph{Two-Loop Triangle Track: H-Integral.}
The H integral is defined as, cf.\ \Secref{sec:TwoLoops},
\begin{equation}{\label{eq:H integral on lattice}}
    I_H=\int_{-\infty}^{+\infty}f_{a_1}(X,x_1)f_{a_2}(X,x_2)f_b(X,Y)f_{a_3}(Y,x_3)f_{a_4}(Y,x_4)\, \dd_{q^2}X\, \dd_{q^2}Y\, ,
\end{equation}
where
\begin{equation}
    x_i\in \{\pm q^{2k}|k\in\mathbb{Z}\}\, ,
    \qquad i=1,2,3,4\, .
\end{equation}
The integral acquires special conformal symmetry 
\begin{equation}
    \qgen{K}I_H=\qgen{k}I_H=0\, ,
\end{equation}
when $a_1+a_2+b=a_3+a_4+b=1$, again with the same $\Delta_i$ and $s_i$ as before.

When the external points are on the lattice, the coefficients read
\begin{equation}{\label{eq:Coef_Lattice_H_Integral}}
    \begin{aligned}
        c_1&=C_q^2
        A_{q^4}(a_2)A_{q^4}(b)A_{q^4}(a_{3:4})A_{q^4}(\sfrac32-a_{2:4}-b)\, ,\\
        c_2&=C_q^2
        A_{q^4}(a_2)A_{q^4}(b)A_{q^4}(1-a_2-b)
        A_{q^4}(a_3)A_{q^4}(a_4)A_{q^4}(1-a_{3:4})\, ,\\
        c_3&=C_q^2
        A_{q^4}(a_1)A_{q^4}(b)A_{q^4}(a_{3:4})
        A_{q^4}(a_{2:4}+b-\sfrac12)A_{q^4}(1-a_{3:4}-b)A_{q^4}(\sfrac32-a_{1:4}-b)\, ,\\
        c_4&=C_q^2
        A_{q^4}(a_1)A_{q^4}(a_2+b)A_{q^4}(1-a_{1:2}-b)
        A_{q^4}(a_3)A_{q^4}(a_4)A_{q^4}(1-a_{3:4})\, ,
    \end{aligned}
\end{equation}
where
\begin{equation}
    C_q = \frac{2\Gamma_{q^4}(\sfrac12)}{1+q^2}\, .
\end{equation}


\paragraph{Three-Loop Triangle Track.}

Consider the three-loop triangle track
\begin{equation}
    I=\int_{-\infty}^{+\infty} \prod_{i=1,2}f_{a_i}(X,x_i) f_b(X,Y) f_{a_3}(Y,x_3) f_{b'}(Y,Z) \prod_{j=4,5}f_{a_k}(Z,x_j) \dd_{q^2}X\, \dd_{q^2}Y\, \dd_{q^2}Z\, ,
\end{equation}
where $x_i\in\{\pm q^{2k}|k\in\mathbb{Z}\}$ for $i=1,\dots,5$.

With the same solution basis as given in \eqref{eq:Three_loop indicial} and \eqref{eq:Three_loop Sol}, the coefficients simplify to
   \begin{equation}
    \begin{aligned}
        c_1={}&C_q^3
        A_{q^4}(a_1)A_{q^4}(a_{2:5}+b+b'-1)A_{q^4}(2-a_1:5-b-b')A_{q^4}(b)\\
        &\times A_{q^4}(3/2-a_{3:5}-b-b')A_{q^4}(a_{3:5}+b'-1/2)
        A_{q^4}(b')A_{q^4}(1-a_{4:5}-b')A_{q^4}(a_{4:5})\,,\\
        c_2={}&C_q^3
        A_{q^4}(a_2)A_{q^4}(b)A_{q^4}(1-a_2-b)\\
        &\times A_{q^4}(a_3)A_{q^4}(b')A_{q^4}(1-a_3-b')
        A_{q^4}(a_4)A_{q^4}(a_5)A_{q^4}(1-a_{4:5})\,,\\
        c_3={}&C_q^3
        A_{q^4}(a_2)A_{q^4}(b)A_{q^4}(b')A_{q^4}(a_{4:5})\\
        &\times A_{q^4}(2-a_{2:5}-b-b')A_{q^4}(a_{3:5}+b'-1/2)
        A_{q^4}(1-a_{4:5}-b')\,,\\
        c_4={}&C_q^3
        A_{q^4}(a_2)A_{q^4}(b)A_{q^4}(1-a_2-b) A_{q^4}(a_3)A_{q^4}(b')A_{q^4}(a_{4:5})A_{q^4}(3/2-a_{3:5}-b')\,,\\
        c_5={}&C_q^3
        A_{q^4}(a_1)A_{q^4}(a_{2:3}+b+b'-1/2)A_{q^4}(3/2-a_{1:3}-b-b')\\
        &\times A_{q^4}(b)A_{q^4}(1-a_3-b-b')A_{q^4}(a_3+b')
        A_{q^4}(a_4)A_{q^4}(a_5)A_{q^4}(1-a_{4:5})\,,\\
        c_6={}&C_q^3
        A_{q^4}(a_1)A_{q^4}(a_2+b)A_{q^4}(1-a_{1:2}-b)\\
        &\times A_{q^4}(a_3)A_{q^4}(b')A_{q^4}(1-a_3-b')
        A_{q^4}(a_4)A_{q^4}(a_5)A_{q^4}(1-a_{4:5})\,,\\
        c_7={}&C_q^3
        A_{q^4}(a_2)A_{q^4}(b)A_{q^4}(a_3+b')A_{q^4}(3/2-a_{2:3}-b-b') A_{q^4}(a_4)A_{q^4}(a_5)A_{q^4}(1-a_{4:5})\,,\\
        c_8={}&C_q^3
        A_{q^4}(a_1)A_{q^4}(a_2+b)A_{q^4}(1-a_{1:2}-b) A_{q^4}(a_3)A_{q^4}(b')A_{q^4}(a_{4:5})A_{q^4}(3/2-a_{3:5}-b')\,.
    \end{aligned}
\end{equation}
\section{Quantum Geometry}
\label{sec:geometry}


In this section we consider special cases of the q-hypergeometric examples discussed above and thereby explore the quantum deformations of  integrals that evaluate to geometric periods. In particular, we identify a quantum deformation of a (di-)logarithmic Feynman integral as well as the q-deformations of the elliptic and K3 examples (Calabi--Yau one- and two-fold)  of the one- and two-loop ladder integrals, respectively:
\begin{equation}
\includegraphicsbox{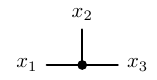}
\qquad
\includegraphicsbox{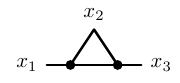}.
\end{equation}
In particular, the elliptic and K3 examples relate to integrals with propagator parameters~$1/4$.
Similar (undeformed) integrals, but with powers $1/2$ and in two spacetime dimensions, were considered in \cite{Duhr:2022pch,Duhr:2023eld,Duhr:2024hjf} as members of the familiy of fishnet integrals related to Calabi--Yau geometries.%
\footnote{The one-dimensional (undeformed) elliptic and K3 periods for propagator powers~$1/4$ that we deform below, can be identified with the periods of the holomorphic factors of the two-dimensional integrals.}
 The quantum deformations of these integrals considered in the following are hence the simplest members in an infinite family of q-deformations of integrals built from Calabi--Yau periods.
 
 The final example of an integral involving a quantum dilog on the other hand, serves as a toy model for a quantum deformation of polylogarithmic integrals as they appear in many physical applications in higher dimensions.


\subsection{Quantum Elliptic Curve and One-Loop Star Integral}

In this section we intend to understand the q-deformation of the one-loop three-point integral already discussed in \Secref{sec:SymBoot}, see  \eqref{eq:EllipticKUndef}:
\begin{equation}
	I_{3,\text{classical}}^{1/4} =\int \frac{\dd x_0}{\sqrt{|x_{01}||x_{02}||x_{03}|}} = \frac{4}{\sqrt{|x_{13}|}}\brk[s]*{K(z)+K(1-z)}\, .
\end{equation}
This three-point integral can alternatively be understood as a conformal four-point (or conformal box) integral with propagator powers $1/4$, where one of the external points was sent to infinity via a conformal transformation. The above result can be found by the described symmetry bootstrap, or by using the scaling and translation symmetry to send two of the three external points to $0$ and $1$ and integrating the resulting function of the last point denoted by $z$.

For the quantum deformed integral, we do not have the same freedom to fix two points by symmetry arguments. Still we can choose special kinematics $x_3\rightarrow 0$ (though we will not be able to obtain the expression for generic $x_j$ from the result by symmetry arguments):
\begin{equation}
	I_3^{1/4} = \includegraphicsbox{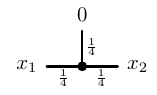}
=\int_{-\infty}^{+\infty} f_{1/4}(X,x_1)f_{1/4}(X,x_2)f_{1/4}(Y,0)\, \dd_{q^2}X\, .
\end{equation}
In the limit $q\to 1$, this reduces to the classical integral.  Below we compute the integral for $q<1$.

Consider the results \eqref{eq:F3(1)},\eqref{eq:F3(2)},\eqref{eq:OneLoop_Coef_OnLattice} for the three-point one-loop integral with external points $x_1,x_2,x_3$ on the $q^2$-lattice,
for which we obtain
\begin{equation}
	I_3 = \frac{2\Gamma_{q^4}(\sfrac{1}{2})}{1+q^2}\bigg[A_{q^4}(a_2) A_{q^4}(a_3) A_{q^4}(1-a_2-a_3) F_3^{(1)} + \frac{A_{q^4}(a_1) A_{q^4}(a_2+a_3)}{A_{q^4}(\sum_{i} a_i-\frac{1}{2})} F_3^{(2)} \bigg]\, .
\end{equation}
In the $x_3\rightarrow 0$ limit, the two basis solutions become
\begin{equation}
    F_3^{(1)}(x_1,x_2,0) = x_1^{-2a_1}x_2^{1-2(a_2+a_3)}{}_2\phi_1\big[\genfrac{}{}{0pt}{1}{q^{4a_1},q^{2-4a_3}}{q^{4(1-a_2-a_3)}};q^2;q^{2(1-a_1-a_2)}r\big]\, ,
\end{equation}
and
\begin{equation}
    F_3^{(2)}(x_1,x_2,0)  = x_1^{1-2\sum_i a_i}{}_2\phi_1\big[\genfrac{}{}{0pt}{1}{q^{4a_2},q^{4\sum_i a_i-2}} {q^{4(a_2+a_3)}};q^2;q^{2(1-a_1-a_2)}r\big]\, ,
\end{equation}
where we have introduced 
\begin{equation}
	r=\frac{x_2}{x_1}\, .
\end{equation}
In the limit of all propagator powers going to $1/4$, these two functions coincide, while their coefficients diverge. Hence, we introduce a regulator $\epsilon$ by setting
\begin{equation}
	a_1=\frac{1+2\epsilon}{4}\, ,\qquad a_2=\frac{1-2\epsilon}{4}\, ,\qquad a_3=\frac{1}{4}\, ,
\end{equation}
for which we are interested in the limit $\epsilon\to 0$. Then the functions $F_3^{(i)}$ can be expanded as
\begin{equation}
    F_3^{(i)}(x_1,x_2,0) = \frac{1}{\sqrt{x_1}}\;{}_2\phi_1\big[\genfrac{}{}{0pt}{1}{q,q}{q^2};q^2;qr\big] +\order{\epsilon}\, ,
\end{equation}
for $i=1,2$ and
\begin{multline}
	\sfrac{1}{\epsilon}\big(F_3^{(2)}(x_1,x_2,0) -F_3^{(1)}(x_1,x_2,0) \big) \sim - \frac{1}{\sqrt{x_1}}\ln\Big(\frac{x_2}{x_1}\Big){}_2\phi_1\big[\genfrac{}{}{0pt}{1}{q,q}{q^2};q^2;qr\big]\\
    + \frac{4}{\sqrt{x_1}}\ln q\sum_{m=0}^{\infty}\frac{(q;q^2)_{m}^2}{(q^2;q^2)_{m}^2}(qr)^m\sum_{n=0}^{m-1}\Big(\frac{q^{1+2n}}{1-q^{1+2n}}-\frac{q^{2+2n}}{1-q^{2+2n}}\Big)\, .
\end{multline}
Similarly, the expansion of the coefficients reads
\begin{equation}
    c_i = \frac{1-q^2}{\epsilon \ln q} \Big[(-1)^{i+1} + \frac{\epsilon}{2} \Big(2\ln q + 2\psi_{q^4}(\sfrac{1}{4}) - \psi_{q^4}(\sfrac{1}{2}) - \psi_{q^4}(1)\Big) + \order{\epsilon^2} \Big] \, ,
\end{equation}
where we use the q-digamma function $\psi_q$ in the form (see \cite{salem2013some})
\begin{equation}
    \psi_q(x)=\frac{\dd}{\dd x}\ln \Gamma_q(x)\, .
\end{equation}
Then, with the expansion
\begin{equation}
    \psi_q(x)=-\ln(1-q)+\ln q\sum_{n=0}^{\infty}\frac{q^{n+x}}{1-q^{n+x}},
\end{equation}
and the identity
\begin{equation}
    \psi_q(x)=\frac{1}{2}\big[\psi_{q^2}(\sfrac{x}{2})+\psi_{q^2}(\sfrac{x+1}{2})\big]+\ln(1+q)\, ,
\end{equation}
we can combine all terms to find the q-deformed result for propagator powers $1/4$:
\begin{equation}
    I_3^{1/4}(x_1,x_2,0) =\frac{1}{\sqrt{x_1}}\frac{2(q^2-1)}{\ln q}\Big[K_q^\circ\big(qr\big) + \frac{\psi_{q^4}(\sfrac{3}{4}) - \psi_{q^4}(\sfrac{1}{4}) - \ln q}{\pi}K_q(qr)\Big].
\end{equation}
Here we have introduced a q-deformed elliptic $K$ function given by%
\footnote{ We note that the paper \cite{2020arXiv200612310S} also discusses this q-deformation of elliptic $K$. }
\begin{equation}
    K_q(r) = \frac{\pi}{2}\,{}_2\phi_1\big[\genfrac{}{}{0pt}{1}{q,q}{q^2};q^2;r\big] \quad \xrightarrow[q\to1]{} \quad K(r) = \frac{\pi}{2}\,{}_2F_1\big[\genfrac{}{}{0pt}{1}{1/2,1/2}{1};r\big]\, ,
\end{equation}
as well as
\begin{equation}
    K_q^\circ(r) = \sum_{m=0}^{\infty}\frac{(q;q^2)_{m}^2}{(q^2;q^2)_{m}^2}r^m\big[-\sfrac{1}{2}\ln r+\psi_{q^2}(1+m)-\psi_{q^2}(m+\sfrac{1}{2})\big] \quad \xrightarrow[q\to1]{} \quad K(1-r)\, .
\end{equation}

In the classical limit, one finds
 \begin{equation}
     \lim_{q\to 1}\frac{\psi_{q^4}(\sfrac{3}{4})-\psi_{q^4}(\sfrac{1}{4}) -\ln q}{\pi} = 1\, ,
 \end{equation}
such that, for lattice sequences approaching fixed external positions with $0<r<1$, we get the result expected from \eqref{eq:EllipticKUndef}:
\begin{equation}
\label{eq:qtooneellipticK}
	I_3^{1/4}\quad \xrightarrow[q\to1]{} \quad I_{3,\text{classical}}^{1/4} =\frac{4}{\sqrt{x_1}} \, \brk[s]*{K(1-r) + K(r)}\,, \qquad r=\frac{x_2}{x_1}\, .
\end{equation}


\subsection{Quantum K3 Surface and Two-Loop Ladder Integral}
In this subsection we consider the two-loop ladder integral which can be obtained by taking the $x_2=x_3$ limit of the H-integral given in \eqref{eq:H integral on lattice}. We work in the region $x_1>x_4>x_2=x_3>0$ and manually send the coinciding points $x_2=x_3$ to $0$ along the $q^2$-lattice. We start from the bootstrap result for the H integral in the $x_1>x_2>x_3>x_4>0$ region, i.e.\ with
\begin{equation}
     I_H=\sum_{i=1}^4 c_i F_H^{(i)}\,.
\end{equation}
After taking coincident limits of H integral, sending $x_2=x_3\to 0$ and applying the connection formulae for $_2\phi_1$ and $_3\phi_2$, i.e.\
 \begin{multline}
     {}_2\phi_1\big[\genfrac{}{}{0pt}{1}{\alpha,\beta}{\gamma};q^2,r\big]
     =\frac{(\beta,\gamma/\alpha;q^2)_\infty}{(\gamma,\beta/\alpha;q^2)_\infty}\frac{\theta_{q^2}(\alpha r)}{\theta_{q^2}(r)}
     {}_2\phi_1\big[\genfrac{}{}{0pt}{1}{\alpha,\alpha q^2/\gamma}{\alpha q^2/\beta};q^2,\sfrac{\gamma q^2}{\alpha\beta r}\big]\\
     +\frac{(\alpha,\gamma/\beta;q^2)_\infty}{(\gamma,\alpha/\beta;q^2)_\infty}\frac{\theta_{q^2}(\beta r)}{\theta_{q^2}(r)}
     {}_2\phi_1\big[\genfrac{}{}{0pt}{1}{\beta,\beta q^2/\gamma}{\beta q^2/\alpha};q^2,\sfrac{\gamma q^2}{\alpha\beta r}\big]\,,
\end{multline}
and
\begin{multline}
     {}_3\phi_2\big[\genfrac{}{}{0pt}{1}{\alpha,\beta,\gamma}{\delta,\eta};q^2,r\big]
     =\frac{(\beta,\gamma,\delta/\alpha,\eta/\alpha;q^2)_\infty}{(\delta,\eta,\beta/\alpha,\gamma/\alpha;q^2)_\infty}\frac{\theta_{q^2}(\alpha r)}{\theta_{q^2}(r)}
     {}_3\phi_2\big[\genfrac{}{}{0pt}{1}{\alpha,\alpha q^2/\delta,\alpha q^2/\eta}{\alpha q^2/\beta,\alpha q^2/\gamma};q^2,\sfrac{\delta\eta q^2}{\alpha\beta\gamma r}\big]\\
     +\frac{(\alpha,\gamma,\delta/\beta,\eta/\beta;q^2)_\infty}{(\delta,\eta,\alpha/\beta,\gamma/\beta;q^2)_\infty}\frac{\theta_{q^2}(\beta r)}{\theta_{q^2}(r)}
     {}_3\phi_2\big[\genfrac{}{}{0pt}{1}{\beta,\beta q^2/\delta,\beta q^2/\eta}{\beta q^2/\alpha,\beta q^2/\gamma};q^2,\sfrac{\delta\eta q^2}{\alpha\beta\gamma r}\big]\\
     +\frac{(\alpha,\beta,\delta/\gamma,\eta/\gamma;q^2)_\infty}{(\delta,\eta,\alpha/\gamma,\beta/\gamma;q^2)_\infty}\frac{\theta_{q^2}(\gamma r)}{\theta_{q^2}(r)}
     {}_3\phi_2\big[\genfrac{}{}{0pt}{1}{\gamma,\gamma q^2/\delta,\gamma q^2/\eta}{\gamma q^2/\alpha,\gamma q^2/\beta};q^2,\sfrac{\delta\eta q^2}{\alpha\beta\gamma r}\big]\, ,
\end{multline}
with $r=x_4/x_1$, we get
\begin{equation}\label{eq:Bootstrap_TwoLoop_Ladder}
    I_{\mathrm{Lad}}=(c_1S_1+c_2S_2)F_{\mathrm{Lad}}^{(1)}+c_3F_{\mathrm{Lad}}^{(2)}+c_4F_{\mathrm{Lad}}^{(3)}\, ,
\end{equation}
where
\begin{align}
    S_1&=\frac{(q^{4a_4},q^{4-4a_2-4b};q^2)_\infty}{(q^{4(a_3+a_4)},q^{4a_4-4(A-a_1)};q^2)_\infty}\frac{\theta_{q^2}\big(q^{4(A-a_1)+3-2a_2-2a_4-2b}\big)}{\theta_{q^2}\big(q^{3-2a_2-2a_4-2b}\big)} \nonumber\,,
\\
    S_2&=\frac{(q^{2-4a_3},q^{2-4(A-a_1)};q^2)_\infty}{(q^{4-4a_3-4a_4},q^{4a_4-4(A-a_1)};q^2)_\infty}\frac{\theta_{q^2}\big(q^{1+2a_2-2a_4+2b}\big)}{\theta_{q^2}\big(q^{3-2a_2-2a_4-2b}\big)}\,,
\end{align}
and 
\begin{align}
   &F_{\mathrm{Lad}}^{(1)}=x_1^{-2a_1}x_4^{-2(A-a_1)}{}_3\phi_2\big[\genfrac{}{}{0pt}{1}{q^{4a_1},q^{2-4a_2},q^{4a_4-4(A-a_1)}}{q^{2-4(A-a_1)},q^{4-4a_2-4b}};q^2,q^{3-2a_1-2a_4-2b}r\big]\,, \nonumber\\
   &F_{\mathrm{Lad}}^{(2)}=x_1^{-2A}{}_3\phi_2\big[\genfrac{}{}{0pt}{1}{q^{4a_4},q^{4(a_3+a_4+b)-2},q^{4A}}{q^{2+4(A-a_1)},q^{4(a_3+a_4)}};q^2,q^{3-2a_1-2a_4-2b}r\big]\, , \\
   &F_{\mathrm{Lad}}^{(3)}=x_1^{-2A}\big(\sfrac{x_4}{x_1}\big)^{1-2a_3-2a_4}{}_3\phi_2\big[\genfrac{}{}{0pt}{1}{q^{2-4a_3},q^{4b},q^{4(a_1+a_2+b)-2}}{q^{4-4a_3-4a_4},q^{4(a_2+b)}};q^2,q^{3-2a_1-2a_4-2b}r\big]\,. \nonumber
\end{align}

\paragraph{Quantum K3 Period.} 
To study the quantum deformed K3 period, we consider the case $a_i=b=1/4$ for $i=1,2,3,4$. However, the coefficients $c_i$ in \eqref{eq:Coef_Lattice_H_Integral} diverge if we set the propagator power directly to $1/4$, so again we need to introduce a regularisation, for which we choose 
\begin{equation}
    a_1=a_3=\frac{1}{4}+\frac{\epsilon}{2}\,, \qquad a_2=b=\frac{1}{4}-\frac{\epsilon}{2}\,, \qquad a_4=\frac{1}{4}\,,
\end{equation}
and expand the solutions to order $\epsilon^2$. The result is (here we rename $x_4\to x_2$)
\begin{align}\label{eq:quanumK3}
        I_{\mathrm{Lad}}^{1/4}&=\includegraphicsbox{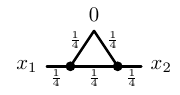}=\int_{-\infty}^{+\infty}\dd_{q^2}X\int_{-\infty}^{+\infty}\dd_{q^2}Y f_{1/4}(X,x_1)f_{1/4}(X,0)f_{1/4}(Y,0)f_{1/4}(Y,x_2)\nonumber\\
        &=\sum_{i=1}^3 C_i \,F_{\mathrm{log}}^{(i)}\,,
\end{align}
where 
 we introduce the quantum K3 period%
\begin{equation}
    F_{\mathrm{log}}^{(1)}=x_1^{-1/2} {}_3\phi_2\big[\genfrac{}{}{0pt}{1}{q,q,q}{q^2,q^2};q^2,q^{3/2}r\big]\quad \xrightarrow[q\to1]{} \quad 
    \frac{4x_1^{-1/2}}{\pi^2}K_-^2(r)\,,
    \qquad
        r=\frac{x_2}{x_1}\,,
\end{equation}
and we employ the shorthands
\begin{equation}
    K_+(r)=K\brk*{\sfrac{1+\sqrt{1-r}}{2}}\,, \qquad K_-(r)=K\brk*{\sfrac{1-\sqrt{1-r}}{2}}\,.
\end{equation}
Note that on more general grounds, the paper \cite{Garoufalidis:2025alq} discusses the 
q-hypergeometric function named $_{n+1}\phi_n(\alpha;\beta;z,q)$ with rational $\alpha,\beta$ in relation to the Habiro cohomology, where our quantum deformed K3 period corresponds to the following choice of that paper's parameters:%
\footnote{See also \cite{zagier2010quantum,garoufalidis2024habiro,garoufalidis2025explicit,wagner2025q} for interesting related results in the mathematics literature.}
\begin{equation}
	\alpha=(\sfrac{1}{2},\sfrac{1}{2},\sfrac{1}{2})\,, \qquad \beta=(1,1)\, .
\end{equation}
For the remaining functions in \eqref{eq:quanumK3} we have
\begin{align}
    F_{\mathrm{log}}^{(2)}=&x_1^{-1/2}\sum_{n=0}^{\infty}\frac{(q;q^2)_n^3}{(q^2;q^2)_n^3}\big(q^{3/2}r\big)^n\Big[\ln z+6\ln q\sum_{k=0}^{n-1}\big(\sfrac{q^{2k+2}}{1-q^{2k+2}}-\sfrac{q^{2k+1}}{1-q^{2k+1}}\big)\Big]
    \nonumber \\
   &\qquad \xrightarrow[q\to1]{} \quad \frac{4 x_1^{-1/2}}{\pi}K_-(r)\big(\sfrac{6\ln 2}{\pi}K_{-}(r)-K_{+}(r)\big)\,,
\end{align}
and
\begin{equation}
    \begin{aligned}
        F_{\mathrm{log}}^{(3)}&=\frac{x_1^{-1/2}}{2}\sum_{n=0}^{\infty}\frac{(q;q^2)_n^3}{(q^2;q^2)_n^3}\big(q^{3/2}r\big)^n\Big[\Big(\ln r +6\ln q\sum_{k=0}^{n-1}\big(\sfrac{q^{2k+2}}{1-q^{2k+2}}-\sfrac{q^{2k+1}}{1-q^{2k+1}}\big)\Big)^2\\
        &\qquad\qquad\qquad\qquad\qquad\qquad\qquad\qquad +12(\ln q)^2\sum_{k=0}^{n-1}\big(\sfrac{q^{2k+2}}{(1-q^{2k+2})^2}-\sfrac{q^{2k+1}}{(1-q^{2k+1})^2}\big)\Big]\\
        &\qquad\xrightarrow[q\to1]{} \quad 2x_1^{-1/2}\big(\sfrac{6\ln 2}{\pi}K_{-}(r)-K_{+}(r)\big)^2.
    \end{aligned}
\end{equation}
The coefficients in \eqref{eq:quanumK3} read
\begin{align}
        &c_1=\frac{3(1-q^2)^2}{(\ln q)^2}\Big[\frac{3}{2}\Big(\frac{1}{2}\psi_{q^4}(1)+\frac{1}{2}\psi_{q^4}(\sfrac12)-\psi_{q^4}(\sfrac14)-\ln q\Big)^2+\frac{1}{8}\big(\psi_{q^4}'(1)-\psi_{q^4}'(\sfrac{1}{2})\big)-\frac{1}{6}(\ln q)^2\Big]\nonumber\\
        &\qquad\qquad\qquad\qquad\qquad\qquad\qquad\qquad\qquad\qquad\qquad\qquad\qquad\xrightarrow[q\to1]{} 4\pi^2+36\pi\ln 2+72(\ln 2)^2\,, \nonumber\\
        &c_2=-\frac{3(1-q^2)^2}{(\ln q)^2}\Big[\frac{1}{2}\psi_{q^4}(1)+\frac{1}{2}\psi_{q^4}(\sfrac12)-\psi_{q^4}(\sfrac14)-\ln q\Big]\xrightarrow[q\to1]{}-6\pi-24\ln2\,, \nonumber\\
        &c_3=\frac{(1-q^2)^2}{(\ln q)^2}\xrightarrow[q\to1]{} 4\,,
\end{align}
where $\psi_{q}'(x)=\frac{\dd^2}{\dd x^2}\ln\Gamma_q(x)$. 

In the classical limit, the integral simplifies to
\begin{equation}
    I_{\mathrm{Lad, classical}}^{1/4}=\frac{8}{\sqrt{x_1}}\brk[s]*{K_{-}(r)+K_+(r)}\brk[s]*{2K_{-}(r)+K_+(r)}\,.
\end{equation}
Note that the fact that the solution space for the classical (undeformed)  integral is spanned by the three functions $K_-^2,K_-K_+,K_+^2$ follows from the observation in \cite{Duhr:2022pch} that the corresponding two-loop integral is characterised by a K3 surface and the statement that the periods of a K3 factorise into elliptic periods \cite{Bogner:2013kvr,Doran:1999iu}. The given linear combination for $I_{\mathrm{Lad}}^{1/4}$ then follows from our bootstrap of the q-deformed integral.

\subsection{Quantum Dilogarithm and Two-Loop Ladder Integral} 

Regarding the fact that many undeformed Feynman integrals evaluate to (multiple) polylogarithms, another interesting case is the two-loop ladder integral \eqref{eq:Bootstrap_TwoLoop_Ladder} with the following choice of propagator powers:
\begin{equation}
    a_i=\frac{1}{2}-\epsilon\quad \text{for }i=1,2,3,4,\qquad b=\frac{1}{2}+2\epsilon.
\end{equation}
For this choice, the integral evaluates to an expression including the quantum dilogarithm as follows.

Consider the two-loop ladder integral with the above choice of propagator parameters. In this case the integral diverges as $\epsilon^{-2}$ for $\epsilon\to 0$, the result takes the form
\begin{equation}
    I_{\mathrm{Lad}}^{1/2}=\includegraphicsbox{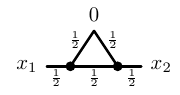}=x_1^{-3+4\epsilon}\brk[s]*{\frac{I_{-2}}{\epsilon^2}+\frac{I_{-1}}{\epsilon}+I_0+O(\epsilon)},
\end{equation}
Introducing
\begin{equation}
    R_q=\frac{q^2-1}{\ln q},\qquad \Delta_q=\frac{4\ln^2 q}{3}+\psi'_{q^4}\brk*{\sfrac{1}{2}}-\psi'_{q^4}(1),\qquad r=\frac{x_2}{x_1},
\end{equation}
we can write
\begin{align}
    I_{-2}&=\frac{R_q^2(1+3r)}{8r^2}& &\xrightarrow[q\to1]{}
    \quad \frac{1+3r}{2r^2},
\\
    I_{-1}&=-\frac{R_q(1+q^2)(1+3r)}{4r^2}+\frac{R_q^2(1+6r-3r^2)}{4r^2(1-r)}\ln r
   &&\xrightarrow[q\to1]{}
   \quad -\frac{1+3r}{r^2}+\frac{1+6r-3r^2}{r^2(1-r)}\ln r,
\end{align}
and
\begin{equation}
    \begin{aligned}
        I_0=&\frac{(1-q^2)^2(1+r)}{3r^2}+\frac{R_q^2\Delta_q(7r-3)}{8r^2}-\frac{R_q[(1+q^2)+(7q^2-1)r]}{2r^2}\ln r\\
    &+\frac{R_q^2(1+14r-7r^2)}{4r^2(1-r)}\ln^2 r-\frac{4R_q(1-r)}{r^2}\ln r\,\Li_1(r;q^2)+\frac{8(1-r)}{r^2}\Li_2(q^2r;q^2),
    \end{aligned}
\end{equation}
which in the classical limit $q\to 1$ becomes
\begin{equation}
   I_0^\text{classical}
   =\frac{\pi^2(5-r)}{6r^2}-\frac{2(1+3r)}{r^2}\ln r+\frac{1+14r-7r^2}{r^2(1-r)}\ln^2 r
    -\frac{8(1-r)}{r^2}\Li_2(1-r).
\end{equation}
For the definition of the employed quantum polylogs, see \eqref{eq:qLi}. 


\section{Conclusions}
\label{sec:outlook}

In this paper we have introduced the concept of quantum deformed Feynman integrals. Similar to approaches in conformal field theory or string theory, this deformation employs the q-deformation $\mathrm{U}_q[\alg{sl}(2)]$ of the one-dimensional conformal algebra. Here we have extended this symmetry even further to comprise the full quantum affine algebra $\mathrm{U}_q[\widehat{\alg{sl}(2)}]$, thus generalising the observed Yangian-type symmetries of ordinary Feynman integrals. Notably, as in the undeformed case, this extended symmetry allows us to bootstrap Feynman integrals from scratch, as we have demonstrated for examples up to three-loop order. We observe that requiring full conformal symmetry, i.e.\ the inclusion of the quantum special conformal generator $\qgen{K}$, requires also the external kinematics to be quantised (in addition to the integration variables). In particular for three external points, imposing this conformal symmetry leads to a new quantum variant of the star-triangle relation as given in \eqref{sec:StarTriangle}; see \cite{StarTriangleLetter} for more details in the context of statistical systems. In \Secref{sec:geometry}, we have explicitly presented examples of quantum deformations of geometric Feynman integrals, i.e.\ the one-dimensional ladder integrals evaluating to Calabi--Yau one- and two-folds as well as a quantum-polylogarithmic expression for a two-loop ladder. These examples suggest that also the geometric story behind Feynman integrals has a counterpart in the quantum world.

Considering the growing number of results on the structure and mathematical foundations of ordinary Feynman integrals, there are many immediate follow-up questions concerning their quantum counterparts. In particular, these include the extension to higher dimensional integrals for which we stress that the starting point for the paper at hand, i.e.\ the Yangian-type symmetry $\levo{P}$, is also present. Moreover, we emphasise the interesting relations to pure mathematics that should be further explored. Finally, a quantum deformation of related observables such as the S-matrix of $\superN=4$ super Yang--Mills Theory is a natural goal in this context.
%

\paragraph{Acknowledgements.}
We would like to thank Vladimir Bazhanov and Sergey Derkachov for helpful comments concerning our star-triangle relation. Moreover, we thank Albrecht Klemm and Hartmut Monien for pointing out interesting mathematics literature related to this work. The work of GF and FL is funded by the Deutsche Forschungsgemeinschaft (DFG, German Research Foundation) -- Projektnummer 508889767.

\paragraph{AI Use Disclosure.}
We have employed ChatGPT 6.3 Astra as well as KIWIS NRW based on ChatGPT 5.6 Sol for verification and assistance in some derivations, for learning about the bibliography and different concepts of q-calculus.

\appendix

\section{Appendix}

In this appendix we collect some interesting details concerning the constructions of this paper.
\subsection{Algebraic Details}
\label{app:algebra}

\paragraph{Additional Relations for $\mathrm{U}_q[\widehat{\mathfrak{sl}(2)}]$.}

The defining relations of the quantum affine algebra $\mathrm{U}_q[\widehat{ \mathfrak{sl}(2)}]$ include quartic relations, which in our conventions read
\begin{align}
	\qgen{k}^3 \qgen{P} - \frac{q^3-q^{-3}}{q-q^{-1}} \qgen{k}^2 \qgen{P} \qgen{k} + \frac{q^3-q^{-3}}{q-q^{-1}} \qgen{k} \qgen{P} \qgen{k}^2 - \qgen{P} \qgen{k}^3 &= 0\, ,
\nonumber\\
	\qgen{p}^3 \qgen{K} - \frac{q^3-q^{-3}}{q-q^{-1}} \qgen{p}^2 \qgen{K} \qgen{p} + \frac{q^3-q^{-3}}{q-q^{-1}} \qgen{p} \qgen{K} \qgen{p}^2 - \qgen{p} \qgen{K}^3 &= 0\, ,
\nonumber\\
	\qgen{K}^3 \qgen{p} - \frac{q^3-q^{-3}}{q-q^{-1}} \qgen{K}^2 \qgen{p} \qgen{K} + \frac{q^3-q^{-3}}{q-q^{-1}} \qgen{K} \qgen{p} \qgen{K}^2 - \qgen{p} \qgen{K}^3 &= 0\, ,
\nonumber\\
	\qgen{P}^3 \qgen{k} - \frac{q^3-q^{-3}}{q-q^{-1}} \qgen{P}^2 \qgen{k} \qgen{P} + \frac{q^3-q^{-3}}{q-q^{-1}} \qgen{P} \qgen{k} \qgen{P}^2 - \qgen{k} \qgen{P}^3 &= 0\, .
\end{align}


\paragraph{Evaluation Representations of $\mathrm{U}_q[\widehat{\mathfrak{sl}(2)}]$.}

Representations of $\mathrm{U}_q[\widehat{\mathfrak{sl}(2)}]$ can be constructed \cite{Chari1991quantum} from representations of $\mathrm{U}_q[\mathfrak{sl}(2)]$ using the evaluation homomorphism $\mathrm{ev}_a:\mathrm{U}_q[\widehat{\mathfrak{sl}(2)}]\rightarrow \mathrm{U}_q[\mathfrak{sl}(2)]$, first introduced in \cite{Jimbo1986q} and defined for $a\in\mathbb{C}^*$ by
\begin{align}
     \mathrm{ev}_a(\qgen{P}) = \qgen{P}\, , \qquad \mathrm{ev}_a(\qgen{K}) &= \qgen{K}\, , \qquad \mathrm{ev}_a(q^{2\qgen{D}}) = q^{2\qgen{D}}\, ,\nonumber\\
     \mathrm{ev}_a(\qgen{p}) = a^{-1}\,\qgen{P}\, , \qquad \mathrm{ev}_a(\qgen{k})&= a\,\qgen{K},\qquad \mathrm{ev}_a(q^{2\qgen{d}}) = q^{-2\qgen{D}}\, .
\end{align}
Further, one can combine it with a twist automorphism $\tau_{\zeta}$ of $\mathrm{U}_q[\widehat{\mathfrak{sl}(2)}]$, defined for $\zeta\in\mathbb{C}^*$~by
\begin{align}
	\tau_\zeta(\qgen{P}) = \zeta^{s_0} \qgen{P}\,, \qquad \tau_\zeta(\qgen{K}) &= \zeta^{-s_0}\qgen{K}\,, \qquad \tau_\zeta(q^{2\qgen{D}}) = q^{2\qgen{D}}\, ,\nonumber\\
	\tau_\zeta(\qgen{p}) = \zeta^{-s_1} \qgen{p}\,, \qquad \tau_\zeta(\qgen{k}) &= \zeta^{s_1}\qgen{k}\,, \qquad\quad \tau_\zeta(q^{2\qgen{d}}) = q^{2\qgen{d}}\, .
\end{align}
The value of the parameters $(s_0,s_1)$ defines the so-called \emph{gradation} \cite{2006math......7228D}. The two most important gradations are the homogeneous gradation $(s_0,s_1)=(0,1)$, and the principal gradation $(s_0,s_1)=(1,1)$.

Using the previous homomorphisms, we can define the pull-back
\begin{equation}
    \hat{\rho}_{\zeta,a} = \rho\circ \mathrm{ev}_a\circ \tau_{\zeta}
\end{equation}
of any representation $\rho$ of $\mathrm{U}_q[\mathfrak{sl}(2)]$. This provides a representation of the quantum affine algebra. In the main text, we use the principal gradation, set $(a,\zeta) = (1,q^{-2s})$, and start from the principal series representation $\rho_\Delta$ of $\mathrm{U}_q[\mathfrak{sl}(2)]$ with dimension $\Delta$.

\paragraph{Affine Kac-Moody Algebra}
In the classical limit, the algebra $\mathrm{U}_q[\widehat{\alg{sl}(2)}]$ becomes the affine Kac-Moody algebra $\widehat{\alg{sl}_2}$, whose generators are two copies of ordinary $\alg{sl}(2)$ generators $\gen{P},\gen{D},\gen{K}$ and $\gen{p},\gen{d},\gen{k}$ satisfying
\begin{equation}
    [\gen{D},\gen{P}]=\gen{P},\qquad [\gen{D},\gen{K}]=-\gen{K},\qquad [\gen{P},\gen{K}]=2\gen{D},
\end{equation}
and 
\begin{equation}
    [\gen{d},\gen{p}]=-\gen{p},\qquad [\gen{d},\gen{k}]=\gen{k},\qquad [\gen{p},\gen{k}]=-2\gen{d}.
\end{equation}
In the evaluation representation we have
\begin{equation}
    \gen{p}=z^{-1}\gen{P},\qquad \gen{k}=z\gen{K},\qquad \gen{d}=-\gen{D},
\end{equation}
where $z$ is the evaluation parameter.

\subsection{Partial Two-Point Integral}
\label{app:partialtwopoint}

It is also interesting to consider the partial two-point integral, not integrating over the whole real axis:
\begin{equation}
	I_{2;i}(x_1,x_2) = \int_{0}^{x_iq^{-2a_i}\infty} \!\!\!\!\! f_{a_1}(x_0,x_1) f_{a_2}(x_0,x_2)\, \dd_{q^2} x_0 = \int_{0}^{x_iq^{2-2a_i}} \!\!\!\! f_{a_1}(x_0,x_1) f_{a_2}(x_0,x_2)\, \dd_{q^2} x_0\, .
\end{equation}
It satisfies 
\begin{equation}
	q^{2\qgen{D}} I_{2;i} = q^{-2} I_{2;i}\, , \qquad \qgen{P} I_{2;i} = -q\int_{0}^{x_iq^{1-2a_i}\infty} \!\!\!  \qgen{P}_0(f_{a_1} f_{a_2})\, \dd_{q^2} x_0 = q^2 f_{a_1}(0,x_1) f_{a_2}(0,x_2)\, ,
\end{equation}
so that $I_{2;2} - I_{2;1}$ obeys the equations \eqref{eqs for I2} like the full integral $I_2$. Introducing $\tilde{h}$ as in \eqref{I2=hf}, we replace $x_2\to q^{-2N}x_2$ and take the limit $N\to +\infty$ to obtain
\begin{equation}
	\tilde{h}(x_1,x_2) = \frac{x_2^{2a_1+2a_2-1}}{q^{2a_1+2a_2-1}\, x_1^{2a_1}} \int_{0}^{x_2q^{2-2a_2}} \!\! \frac{\theta_{q^2}(q^{2a_1} x_0/x_1)}{\theta_{q^2}(q^{-2a_1} x_0/x_1)} f_{a_2}(x_0,x_2)\, \dd_{q^2} x_0\, ,
\end{equation}
because only $I_{2;2}$ contributes in that limit. Writing the sum explicitly, this becomes
\begin{equation}
	\tilde{h}(x_1,x_2) = \frac{(1-q^2)\, x_2^{2a_1}\, \theta_{q^2}(q^{2(1+a_1-a_2)}x_2/x_1)}{q^{2a_1+4a_2-3}\, x_1^{2a_1}\, \theta_{q^2}(q^{2(1-a_1-a_2)}x_2/x_1)} \sum_{n=0}^{+\infty} \frac{(q^{2+2n};q^2)_{\infty}}{(q^{2+2n-4a_2};q^2)_{\infty}} q^{2n(1-2a_1)}\, ,
\end{equation}
which can simply be computed by applying the $q$-binomial theorem \eqref{qbinom}. We find
\begin{equation}
	\tilde{h}(x_1,x_2) = \frac{x_2^{2a_1}\, \Gamma_{q^2}(1-2a_1)\, \Gamma_{q^2}(1-2a_2)\, \theta_{q^2}(q^{2(1+a_1-a_2)}x_2/x_1)}{q^{2a_1+4a_2-3}\, x_1^{2a_1}\, \Gamma_{q^2}(2(1-a_1-a_2))\, \theta_{q^2}(q^{2(1-a_1-a_2)}x_2/x_1)}\, .
\end{equation}
We have thus recovered the known identity \cite{AndrewsAskey}
\begin{multline}
	\int_{x_1q^{2-2a_1}}^{x_2q^{2-2a_2}} \!\!\!\! f_{a_1}(x_0,x_1) f_{a_2}(x_0,x_2)\, \dd_{q^2} x_0\\
	= \frac{x_2^{2a_1}\, \Gamma_{q^2}(1-2a_1)\, \Gamma_{q^2}(1-2a_2)\, \theta_{q^2}(q^{2(1+a_1-a_2)}x_2/x_1)}{q^{2a_1+4a_2-3}\, x_1^{2a_1}\, \Gamma_{q^2}(2(1-a_1-a_2))\, \theta_{q^2}(q^{2(1-a_1-a_2)}x_2/x_1)} \,  f_{a_1+a_2 - 1/2}(x_1,x_2/q)\,.
\end{multline}

\bibliographystyle{nb}
\bibliography{QDefFeynInts}

\end{document}